\documentclass[
    aps,
    prd,
    10pt,
    amsmath,
    amssymb,
    tightenlines,
    reprint,
    nofootinbib,
    groupedaddress,
    superscriptaddress,
]{revtex4-2}
\usepackage{enumerate}
\usepackage{graphicx}
\usepackage{bm}
\usepackage{microtype}
\usepackage{booktabs}
\usepackage{multirow}
\usepackage{xcolor}
\usepackage{cancel}
\usepackage{environ}
\usepackage{fontawesome5}
\usepackage{etaremune}
\usepackage{tikz}
\usepackage{slashed}
\usepackage[normalem]{ulem}
\usepackage{mathtools}
\usepackage{mathrsfs}

\usepackage{booktabs}

\definecolor{navyblue}{rgb}{0.0,0.0,0.5}

\definecolor{orcidlogocol}{rgb}{0.65,0.807,0.223}

\definecolor{mulberry}{rgb}{0.5,0,0.5}
\definecolor{elderberry}{rgb}{0.3,0,0.7}
\definecolor{raspberry}{RGB}{255,87,51}
\definecolor{gooseberry}{RGB}{0,171,79}
\definecolor{blueberry}{RGB}{75,134,247}
\definecolor{winterberry}{RGB}{255,135,0}

\definecolor{DarkSlateNavy}{rgb}{0.106,0.106,0.227}
\definecolor{DeepPurple}{rgb}{0.294,0.180,0.514}
\definecolor{HypotheticBlue}{rgb}{0.216,0.494,0.722}
\definecolor{HypotheticGreen}{rgb}{0.302,0.686,0.290}
\definecolor{HypotheticOrange}{rgb}{1.000,0.498,0.000}

\graphicspath{{./}{./}}

\renewcommand{\theparagraph}{\roman{paragraph}}

\makeatletter
\renewcommand{\p@paragraph}{\thesubsubsection.}

\renewcommand{\paragraph}[1]{%
  \refstepcounter{paragraph}%
  \par\vspace{1.5ex \@plus 0.5ex \@minus 0.2ex}%
  \noindent\textup{\theparagraph)}\hspace{1em}\textit{#1}\hspace{1em}\ignorespaces
}
\makeatother

\newcommand{\GeV}{\;\mathrm{GeV}}

\newcommand{\keV}{\;\mathrm{keV}}

\newcommand{\orcid}[1]{%
    $,$%
    \href{https://orcid.org/#1}{%
        \textcolor{orcidlogocol}{%
            \footnotesize\faOrcid
        }%
    }%
}

\NewEnviron{eq}{%
    \begin{align}
        \begin{split}
            \BODY
        \end{split}
    \end{align}
}



\usepackage[
    colorlinks=true,
    linktoc=all,
    linkcolor=elderberry,
    citecolor=winterberry,
    urlcolor=purple,
    pagebackref=true
]{hyperref}

\makeatletter
\renewcommand*{\backref}[1]{%
  #1%
  \@ifundefined{@bibstop}{}{%
    \csname bibitem@\@bibstop\endcsname
    \global\let\@bibstop\@undefined
  }%
}
\makeatother

\backrefparscanfalse

\makeatletter

\let\BibitemShutOriginal\BibitemShut

\renewcommand{\BibitemShut}[1]{%
    \BibitemShutOriginal{#1}%
    \backrefprint
}

\makeatother

\usepackage[capitalize]{cleveref}

\crefname{section}{App.}{Apps.}
\Crefname{section}{App.}{Apps.}

\crefname{appendix}{App.}{Apps.}
\Crefname{appendix}{App.}{Apps.}

\crefname{paragraph}{App.}{Apps.}
\Crefname{paragraph}{App.}{Apps.}
\crefname{subsubsubappendix}{App.}{Apps.}
\Crefname{subsubsubappendix}{App.}{Apps.}

\crefname{figure}{Fig.}{Figs.}
\Crefname{figure}{Fig.}{Figs.}

\creflabelformat{equation}{#2#1#3}

\begin{document}
\count\footins=1000
\raggedbottom

\title{Superradiant Reverberation Mapping}

\author{Cyril Creque-Sarbinowski}
\email{ccsb2025@pomona.edu}
\affiliation{Department of Physics and Astronomy, Pomona College, Claremont, CA 91711, USA}
\author{David Cyncynates}
\email{davidcyn@ictp.it}
\affiliation{The Abdus Salam International Centre for Theoretical Physics (ICTP), Strada Costiera 11, 34151, Trieste, Italy}
\affiliation{Istituto Nazionale di Fisica Nucleare (INFN), Sezione di Trieste, I-34127 Trieste, Italy} 
\author{Amelia Drew}
\email{adrew@ictp.it}
\affiliation{The Abdus Salam International Centre for Theoretical Physics (ICTP), Strada Costiera 11, 34151, Trieste, Italy}
\affiliation{Institute for Fundamental Physics of the Universe, Via Beirut 2, 34151 Trieste, Italy}

\date{\today}

\begin{abstract}
X-ray fluorescence lines from the inner regions of accretion discs are a powerful probe of the extreme environments around black holes. In certain extensions of the Standard Model, these environments may host dense clouds of ultralight bosons grown through black hole superradiance. In this Letter, we show that interactions between these bosons and the accretion disc drive coherent oscillations in the rest-frame energy of atomic transitions, imprinting a characteristic periodic distortion on the observed X-ray spectrum. We propose a matched-template search for this signature in black hole X-ray binaries. For representative model parameters, we find that discovery sensitivity via the Fe K$\alpha$ line is attainable with $600\,{\rm ks}$ (one week) of exposure with existing X-ray telescopes. Such exposures are available in archival data, presenting an immediate opportunity to search for ultralight bosons.
\end{abstract}

\maketitle

\textbf{Introduction---}X-ray spectroscopy serves as a powerful probe of the extreme environments around black holes. In X-ray binary systems, a stellar-mass black hole accretes gas from a companion star, forming a disc \cite{Shakura:1972te,Novikov:1973kta} that is illuminated by a hot plasma, the corona. The fraction of coronal X-rays that are reprocessed by the disc produces a reflected spectrum containing both fluorescent atomic lines and a broad continuum of Compton-scattered  emission \cite{George:1991jj,Garcia:2010iz}. The most prominent atomic feature is the Fe K$\alpha$ line, produced when photoionization creates a vacancy in the iron K shell that is subsequently filled by an electron from a higher energy level which, for neutral iron, emits at $6.4\,{\rm keV}$~\cite{Garcia:2013oma}. Emission from the inner disc undergoes relativistic effects, including orbital Doppler shift and relativistic beaming, together with gravitational redshift and light bending, producing a broad and asymmetric line profile whose shape depends on the geometry of the inner disc and the black hole spacetime~\cite{Fabian:1989ej,Laor:1991nc}. Reflection spectroscopy therefore provides a highly sensitive probe of the physics that impacts the accretion disc.

A spinning astrophysical black hole can transfer its angular momentum to a light bosonic field through superradiance~\cite{Zeldovich:1971ffh,Zeldovich:1972zqp,Press:1972zz,Starobinskii:1973vzb,Damour:1976kh,Zouros:1979iw,Detweiler:1980uk,Dolan:2007mj,Arvanitaki:2009fg,Brito:2015oca}. Repeated amplification of bound modes leads to exponential growth, which is most efficient when the Compton wavelength of the boson is comparable to the black hole Schwarzschild radius. The resulting `gravitational atom', so-called due to the similarity of the orbital structure of the boson cloud to that of a hydrogen atom~\cite{Detweiler:1980uk,Arvanitaki:2010sy,Baumann:2019eav}, reaches a quasi-equilibrium state with a large, approximately stationary occupation number. Such clouds leave observable imprints that provide a window onto properties of the boson. These include spin-down of their host black holes~\cite{Arvanitaki:2010sy,Arvanitaki:2014wva,Cardoso:2018tly,Stott:2018opm,Davoudiasl:2019nlo,Stott:2020gjj,Unal:2020jiy,Hoof:2024quk,Witte:2024drg,Ng:2019jsx,Ng:2020ruv,Aswathi:2025nxa,Caputo:2025oap,Ning:2026ebu}, emission of nearly monochromatic gravitational waves~\cite{Arvanitaki:2010sy,Arvanitaki:2014wva,Yoshino:2013ofa,Brito:2014wla,Brito:2017zvb,Siemonsen:2022yyf,Isi:2018pzk,Palomba:2019vxe,Sun:2019mqb,LIGOScientific:2021rnv} and modification of the waveforms of binary inspirals~\cite{Baumann:2018vus,Zhang:2018kib,Hannuksela:2018izj,Zhang:2019eid,Baumann:2019ztm,Baumann:2021fkf,Baumann:2022pkl,Tong:2022bbl,Tomaselli:2023ysb,Brito:2023pyl,Fan:2023jjj,Boskovic:2024fga,Tomaselli:2024bdd,Tomaselli:2024dbw,Roy:2025qaa,Boskovic:2025ixx,Xu:2026cky}.

The superradiant boson may interact non-gravitationally with Standard Model particles and with itself. Self-interactions can substantially alter the evolution of the cloud through boson emission and mode mixing~\cite{Arvanitaki:2010sy,Yoshino:2012kn,Gruzinov:2016hcq,Omiya:2020vji,Omiya:2022mwv,Omiya:2022gwu,Baryakhtar:2020gao,Foster:2026nuz,Cannizzaro:2026qgf}, and can regulate its quasi-equilibrium occupation~\cite{Baryakhtar:2020gao,Foster:2026nuz,Cannizzaro:2026qgf}. Although interactions with Standard Model particles must be weak to have so far evaded detection, their effects are enhanced by the large amplitude of the cloud~\cite{Chen:2019fsq,Chen:2021lvo}. When the same microscopic scale controls both the matter coupling and the boson self-interactions, the quasi-equilibrium cloud amplitude then grows as the interactions are weakened, precisely compensating for the weaker coupling to matter~\cite{Baryakhtar:2020gao}. The resulting fractional shifts in Standard Model parameters are therefore independent of this microscopic scale, allowing even extremely weakly coupled bosons to produce observable effects on matter~\cite{Bai:2025yxm}.

\begin{figure*}
    \centering
    \includegraphics[width=2\columnwidth]{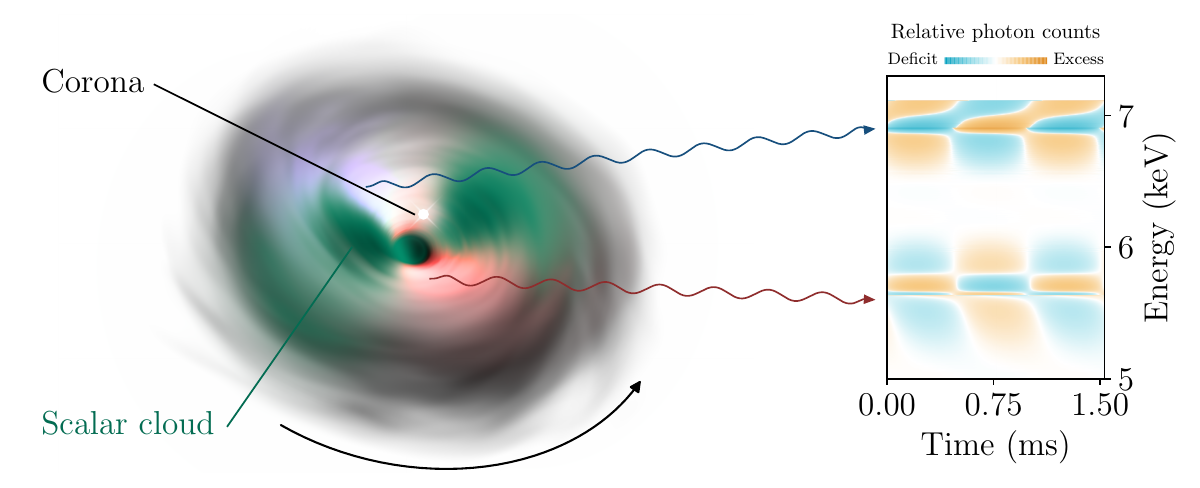}
    \caption{A superradiant scalar cloud (green) coupled to particles in the accretion disc (gray) causes the rest-frame emission energy of the iron K$\alpha$ line to oscillate, leading to a periodic modulation of the observed spectrum (right). The red and blue regions on the accretion disc illustrate Doppler and gravitational redshifting for an observer with the point of view of the reader, while the orange and cyan regions in the histogram on the right denote the relative excess (orange) or deficit (cyan) in the number of photon counts in each energy-time bin. The histogram corresponds to the signal produced by a cloud of radial extent $r_{\rm cld}\approx 44\,r_g$  around a $10 M_\odot$ black hole with spin $a_* = 0.998$ and a planar accretion disc. The accretion disc is rendered with data from the SANE simulation of Ref.~\cite{Dhruv:2024igk}. The corona is illustrated in the lamppost model~\cite{Matt:1991,Martocchia:1996}; the template is insensitive to the precise corona geometry, so long as its spatial extent is much smaller than the cloud. For clarity, we omit the feeding companion star, any microquasar jets, and the full outer extent of the accretion disc. }
    \label{fig:setup}
\end{figure*}

In this Letter, we propose a method to search for superradiant scalars in X-ray emission from black hole X-ray binaries. The rotating field configuration of a superradiant cloud periodically shifts atomic transition energies in the accretion disc, imprinting a coherent modulation on the reflected X-ray spectrum. We show how, in a model-independent fashion, the high quality factor of this signal can be exploited using a matched-template search to discriminate it from intrinsic disc and corona variability. We estimate the sensitivity of the search from photon-counting statistics, and examine the extent to which interactions between the cloud and the disc limit signal coherence. The model-independent analysis of the main text describes the cloud with two parameters: $\epsilon$, which governs the coupling of the cloud to the disc, and $\kappa$, which characterizes the backreaction of the disc onto the cloud. We map this search onto an explicit microphysical model in Appendix~\ref{app:particle_model}. For representative model parameters, we find that discovery sensitivity is attainable with an exposure of approximately one week, comparable to those already available in archival X-ray data.

\textbf{Spectral Modulation}---The photon count rate spectrum from an X-ray binary may be decomposed into the contributions of continuum and atomic line emission
\begin{equation}
\begin{aligned}\label{eqn:flux_general}
    \frac{d\dot{N}_{\rm obs}}{dE} = \frac{d \dot N_{\rm cont}}{dE} +   
    A_{\rm eff}\sum_{\ell \in {\rm lines}}\int{\rm d}\Omega\,
    \frac{d^2\Phi_\ell({\bm x},t)}{d\Omega\, dE}\,,
\end{aligned}
\end{equation}
where  $E$ is the observed photon energy, $N_\mathrm{cont}$ is the number of photons from the continuum emission, $A_{\rm eff}$ the telescope effective area, and the total incident photon flux $\Phi_\ell({\bm x},t) = d\dot{N}_\ell/dA$ from emission line $\ell$ is integrated over the apparent disc image $\Omega$. The primary continuum is generated by the hot electrons in the corona, which Comptonize disc photons into a broad X-ray spectrum, while the line emission is largely produced by the reflection of the coronal emission from the disc itself.

We focus on the Fe K$\alpha$ line, with rest-frame energy $\bar{E}_{{\rm K}\alpha}\approx
6.4\,\keV$, and denote the peak energy shift of the iron line in the boson background by $|\epsilon|\bar{E}_{{\rm K}\alpha}$. The resulting time-dependent modulation of the signal can be derived by expanding $d\Phi_{{\rm K}\alpha}/dE$ to leading order in $\epsilon$. Decomposing the observed linearized count rate into its time-average over one period of the modulated spectrum, $\langle\,\cdot\,\rangle_t$, and the residual signal (see \cref{app:signal_derivation}), we obtain
\begin{equation}\label{eqn:N_obs_main}
    \frac{d\dot{N}_{\rm obs}}{dE}\! = {\left\langle\! \frac{d \dot N_{\rm obs}}{dE} \!\right\rangle}_{\!\!\!t} + \epsilon\frac{A_{\rm eff}\Phi}{\Delta} \frac{\bar{E}}{\Delta}\mathcal{S}^{\rm cld} w^{\rm cld}(E,t)\,,
\end{equation}
where we drop the K$\alpha$ subscript for brevity.
The time-averaged spectrum contains the continuum, the iron line, and any static scalar-induced energy shift.
The shift is proportional to the energy derivative of the unmodulated spectrum, $\bar{E}/\Delta$, where $\Delta$ is the full-width half maximum of the observed line. Hence, the factor $A_{\rm eff}\Phi/\Delta$ gives the line count rate per unit energy. Finally, $\mathcal{S}^{\rm cld}$ is a normalized root-mean-square amplitude encoding geometric data, and the dimensionless template $w^{\rm cld}(E,t)$, depicted on the right-hand side of Fig.~\ref{fig:setup} and derived in \cref{app:signal_derivation}, captures the spectral and temporal structure of the sinusoidal distortion.  The normalization of $\mathcal{S}^{\rm cld}$ is chosen  so that the signal shape obeys
\begin{align}\label{eq:template_normalization}
    &\big\langle w^{\rm cld}(E,t)\big\rangle_t=0,
    &\int{\rm d}E\big\langle \big[w^{\rm cld}(E,t)\big]^2\big\rangle_t = \frac{\Delta}{2}\,.
\end{align}
\textbf{Experimental Sensitivity---}Summing the photon counts over many oscillation periods of the boson cloud allows us to detect small modulations on top of the astrophysical variability of the accretion disc. We first estimate experimental sensitivity to a perfectly coherent signal, then discuss the extent to which interactions between the cloud and the disc fluctuations limit coherence. We then identify promising target sources and detector requirements.

\begin{figure}
    \centering
    \includegraphics[width=\columnwidth]{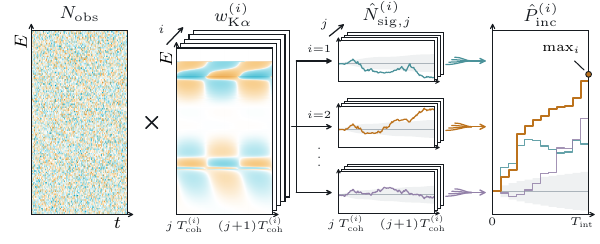}
    \caption{A schematic of the matched-filter search. The observed photon counts $N_{\rm obs}(E,t)$ are multiplied by the template $w^{(i)}(E,t)$ from the bank and accumulated within each coherent interval $T_{\rm coh}^{(i)}$ to obtain $\hat N_{\rm sig}^{(i)}$. The 1$\sigma$ noise spread is shaded in gray, while the measured signal counts are plotted in color; orange curves include a weak injected signal. The signal counts are then summed incoherently to form $\hat P_{\rm inc}^{(i)}$.}
    \label{fig:Matched_Filter}
\end{figure}

\textit{Coherent Matched Template Search---}To search for the small periodic oscillations of the iron line, we convolve the observed photon counts with a bank of templates $w^{(i)}(E,t)$, each modelling the true signal $w^{\rm cld}(E,t)$ for a choice of cloud and disc parameters and normalized identically to \cref{eq:template_normalization}. We illustrate this process schematically in \cref{fig:Matched_Filter}. The optimal matched-filter estimator is
\begin{align}
\frac{d\dot{\hat{N}}_{\rm sig}^{(i)}}{dE}\equiv w^{(i)}(E,t)\frac{d\dot{N}_{\rm obs}}{dE}\,,\quad i\in{\rm bank}\,,
\end{align}
which maximises the signal to noise ratio (SNR).\footnote{This choice of filter approximates the continuum and unmodulated line count rates as uniform in energy across the broad line emission band.}

\begin{figure}
    \centering
    \includegraphics[width=0.97\columnwidth]{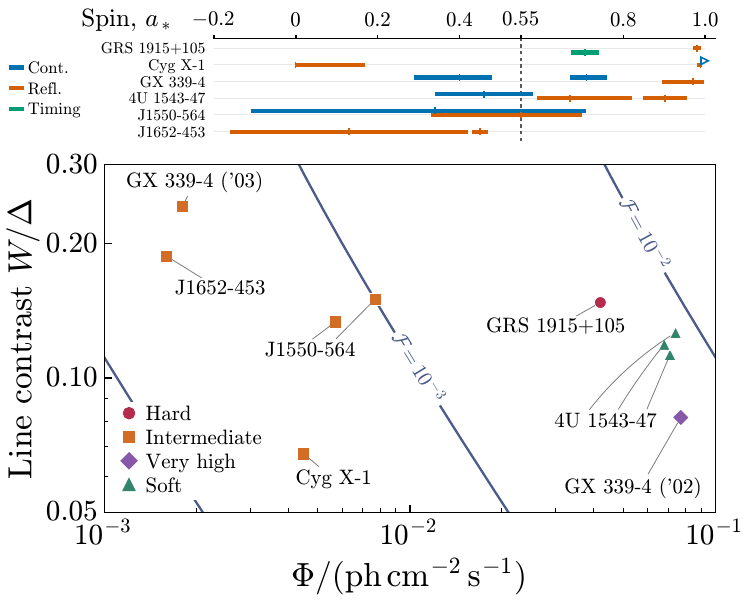}
    \caption{(Upper) Spin estimates with central values indicated by vertical lines, uncertainty intervals shown as bars at their published confidence levels, and a lower limit indicated by an arrow. The inconsistency between of some of these reported measurements reflects disagreement in the literature. The dashed line marks the superradiance threshold $a_* = 0.55$ for  $r_{\rm cld}\approx 44\,r_g$. (Lower) Broad iron-line contrast $W/\Delta$ versus line photon flux $\Phi$. Blue contours show $\mathcal{F}=\Phi/(1 + \Delta/W)$ in $\mathrm{ph\,cm^{-2}\,s^{-1}}$; point styles indicate the observation's accretion state. Widths $\Delta$ are quoted Gaussian FWHMs for GRS 1915+105~\cite{Miller:2004tvk} and XTE J1550-564~\cite{Miller:2001wf} (fixed at $1.2\,\mathrm{keV}$ for the latter), or FWHMs calculated from the published Laor~\cite{Laor:1991nc,Miller:2003xg,Miller:2003wr,Park:2003ng,Hiemstra:2010ks} and discline~\cite{Miller:2002wa} fit parameters. Spin references are GRS 1915+105~\cite{Miller:2013rca,Motta:2023hwg}, Cyg X-1~\cite{Zdziarski:2026jiq,Zhao:2021bhj}, GX 339-4~\cite{Zdziarski:2024jcp,Draghis:2023vzj}, 4U 1543-47~\cite{Yang:2024uwp,Dong:2020dur,Chen:2023jur}, XTE J1550-564~\cite{Steiner:2010bt}, and XTE J1652-453~\cite{Hiemstra:2010ks,Chiang:2012jj}.
    }
    \label{fig:Flux_FOM}
\end{figure}

The discrete photon counts of both the continuum and line emission introduce an irreducible statistical floor proportional to the number of signal photons. Thus, the SNR is controlled in part by the strength of the line emission relative to the continuum spectrum, conventionally parametrized by the line equivalent width $W$, as well as the total line flux. The total continuum count rate in the iron line band is approximately $\dot N_{\rm cont}\approx A_{\rm eff}\Phi\Delta/W$. The SNR of a cloud signal that remains coherent over the integration time $T_\mathrm{int}$ is given by (see \cref{app:SNR})
\begin{align}
    {\rm SNR}_{\rm coh}\approx|\epsilon|\frac{\bar{E}}{\Delta}\mathcal{S}^{\rm cld}\mathcal{T}\sqrt{\frac12A_{\rm eff}T_{\rm int}\mathcal{F}}\,,
\end{align}
where we have defined the contrast-normalized line flux of the X-ray binary $\mathcal{F}\equiv \Phi/(1 + \Delta/W)$. Intrinsic source variability at the modulation frequency is negligible (see \cref{app:variability_SNR} and \cref{tab:source_variabilities}). We illustrate $\mathcal{F}$ for various sources in the literature in \cref{fig:Flux_FOM}, where objects lying on the same blue contour are equivalent up to the line sharpness $\bar{E}/\Delta$. The template-match factor $\mathcal{T} \equiv (2/\Delta)\max_{i \in {\rm bank}}\int dE \langle w^{(i)} w^{\rm cld}\rangle_t\leq1$, maximized also over the unknown absolute cloud phase, accounts for unmodelled aspects of the disc geometry in the banked templates, with $1$ representing a perfect match to the true signal $w^{\rm cld}$. We find $\mathcal{T}\sim 0.54$ based on the GRMHD simulations of Ref.~\cite{Dhruv:2024igk} (see \cref{app:simulation_details}).

\textit{Disc Backreaction and Coherence Time---}Through its coupling to matter, the cloud is sensitive to fluctuations in the accretion disc density. These fluctuations have two principal effects on the cloud: they modulate its oscillation frequency $\omega$, limiting the coherence of the signal, and induce transitions between its orbitals, depleting the cloud. We summarize these effects here and discuss them in detail in \cref{app:level_changing}.

We characterize the cloud by its normalized number density $n_{\rm cld}({\bm x})$,  $\int {\rm d}^3x\,n_{\rm cld}({\bm x}) = 1$. Its radial extent $r_{\rm cld}$ is then defined by the distance over which its number density falls as ${\rm e}^{-r/r_{\rm cld}}$. In the absence of matter, the cloud completes a half-cycle\footnote{Depending on the nature of the particle physics coupling, the relevant timescale may be a half- or full-cycle. The example provided in \cref{app:particle_model} illustrates the former.} over a period set by its size,
\begin{align}\label{eqn:Tcld}
    T_{\rm cld} \simeq \frac{\pi}{c}\sqrt{r_g r_{\rm cld}}&\approx 1\,{\rm ms}\left(\frac{r_{\rm cld}}{44\,r_g}\right)^{1/2}\left(\frac{M_\bullet}{10 M_\odot}\right)\,,
\end{align}
where $r_g = G_N M_\bullet/c^2$ is the gravitational radius of the black hole. As the cloud rotates at an angular frequency $\omega_{\rm cld}$, the disc density averaged over the cloud density,
$\bar\rho_{\rm disc}(t)\equiv\int {\rm d}^3x\,\rho_{\rm disc}({\bm x},t)n_{\rm cld}({\bm x})$, induces a corresponding fractional change,
\begin{align}\label{eq:disc_frequency_shift}
    \frac{\delta\omega_{\rm cld}(t)}{\omega_{\rm cld}}&= \kappa\,\frac{\bar\rho_{\rm disc}(t)}{\rho_*}\,,&\rho_*&\equiv10^{-6}\,{\rm g\,cm^{-3}}\,,
\end{align}
where $\kappa$ parametrizes the dimensionless, model-dependent response of the cloud to matter at the reference density $\rho_*$. We estimate $\bar{\rho}_{\rm disc}(t)$ using the geometrically thick accretion disc simulations performed in Ref.~\cite{Dhruv:2024igk} with a co-rotating dimensionless spin $a_*=15/16$. In a magnetically arrested disc (MAD), magnetic flux accumulates near the black hole and intermittently obstructs inflow. The standard and normal evolution (SANE) state carries less magnetic flux and avoids this arrest, leading to lower intrinsic variability and density. We normalize the simulated disc number densities to $5\times10^{-4}\,{\rm g\,cm^{-3}}\rho_{\rm code}$, approximately consistent with midplane density estimates for stellar-mass black hole accretion discs~\cite{Garcia:2016wse}. For our benchmark cloud with $r_{\rm cld}\approx 44\,r_g$,\footnote{In the standard notation of the superradiance literature, $r_{\rm cld} = r_g/\alpha^2$ is the gravitational Bohr radius, so that the benchmark corresponds to $\alpha\approx0.15$.}  the time-averaged cloud-weighted densities are $4.4\times10^{-6}\,{\rm g\,cm^{-3}}$ and $8.1\times10^{-7}\,{\rm g\,cm^{-3}}$ for MAD and SANE, respectively, motivating our choice of $\rho_*$.

\begin{figure}
    \centering
    \includegraphics[width=\columnwidth]{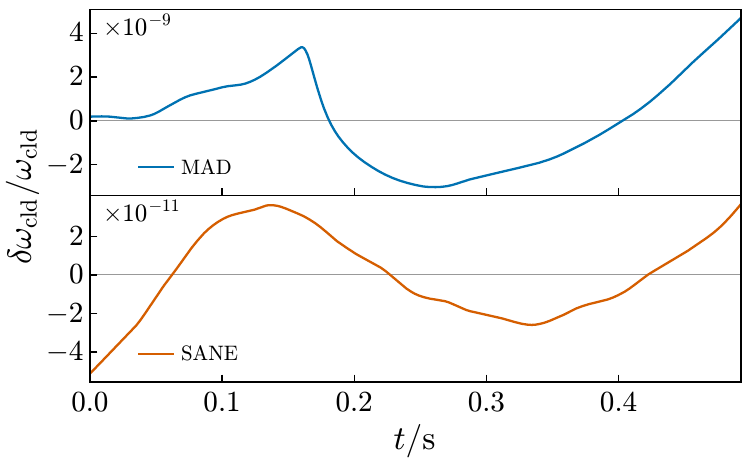}
    \caption{The evolution of the instantaneous cloud frequency in the background of the MAD and SANE discs, with the mean and linear drift subtracted. The parameters are taken to be $\kappa = 10^{-8}$, $M_\bullet = 10 M_\odot$, $r_{\rm cld} \approx 44 r_g$, $n_e = 3\times 10^{20}{\rm cm}^{-3}\rho_{\rm code}$, where $\max_{\{\bm x,t\}}\rho_{\rm code}\sim 1$ is the simulation density. We note that parts of the relevant simulation volume are not in inflow equilibrium~\cite{Dhruv:2024igk}.}
    \label{fig:time_series}
\end{figure}

\begin{figure}
    \centering
    \includegraphics[width=\columnwidth]{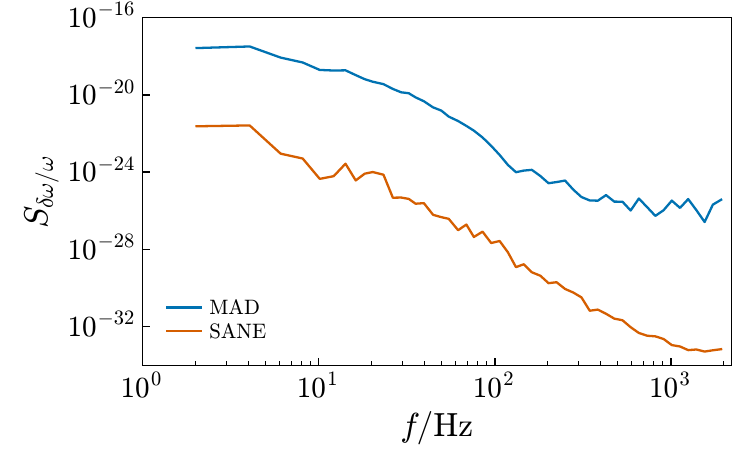}
    \caption{The dimensionless power spectral density of the cloud frequency fluctuations with mean and drift subtracted for the same parameters as in \cref{fig:time_series}. The cutoff from the duration of available simulation data is $\approx 2\,{\rm Hz}$. Because the power spectral density is red, the coherence time and depletion of the boson field are sensitive to timescales outside the simulation domain.}
    \label{fig:PSD}
\end{figure}

In \cref{fig:time_series}, we plot the fractional change in $\omega_{\rm cld}$ over time after subtracting the best linear fit over the simulated interval. For the parameter range of interest, the cloud remains coherent over the duration of the available simulations. However, much of the variation of the disc takes place on timescales comparable to the duration of the available data. This is most visible in the dimensionless power spectrum
\begin{align}\label{eq:disc_frequency_psd}
    \mathcal S_{\delta\omega/\omega}(f)=\kappa^2\mathcal S_{\bar\rho/\rho_*}(f)\,,
\end{align}
plotted in \cref{fig:PSD}. The strong red tilt visible in both curves means that longer simulations are necessary to resolve the coherence time of the signal. In the absence of simulations on sufficiently long timescales, we estimate a lower bound on the coherence time by assuming that frequency fluctuations on unresolved timescales are no larger than the mean in-medium frequency shift. For the MAD and SANE simulations, we find
\begin{align}
    \frac{T_{\rm coh}}{T_{\rm cld}}\gtrsim \frac{\omega_{\rm cld}}{2\pi|\langle\delta\omega_{\rm cld}\rangle_t|}\sim \left(\frac{\kappa}{10^{-8}}\right)^{-1}\!\!\begin{cases}
        4\times 10^6&{\!\rm MAD\,,}\\
        2\times 10^7&{\!\rm SANE\,.}
    \end{cases}
\end{align}

Measurements of the evolving disc could extend coherence by helping predict the frequency shift over long timescales. For an optically thick disc, reflection spectroscopy probes the disc density only in its outermost layers~\cite{Garcia:2016wse}, whereas $\bar\rho_{\rm disc}$ depends on the vertically-integrated density. Whether such measurements extend coherence depends on how well the fluctuations in the emitting layers trace the density variations that affect the scalar.

The variability of the disc also drives transitions between orbitals. For a red spectrum of non-axisymmetric perturbations, resonant transitions from superradiant orbitals to nearly-degenerate, rapidly absorbed orbitals may deplete the cloud most efficiently. Assuming density fluctuations at frequencies near the level splitting have amplitudes comparable to the mean cloud-averaged disc density, we estimate the depletion rate to be $\Gamma_{\rm decay}\sim[\pi^2\kappa^2/(2T_{\rm cld}^2\,\Delta f)]\,(\langle\bar\rho_{\rm disc}\rangle_t/\rho_*)^2$ (see \cref{app:level_changing}), where $\Delta f\sim[a_*/(12T_{\rm cld})](r_g/r_{\rm cld})^{5/2}$ is the relevant level spacing~\cite{Baumann:2019ztm}. The depletion rate must be smaller than the superradiant growth rate of the cloud, $\Gamma_{\rm grow}\sim[\pi a_*/(24T_{\rm cld})](r_g/r_{\rm cld})^4$. Requiring $\Gamma_{\rm decay}\ll\Gamma_{\rm grow}$ places a bound on the response coefficient:
\begin{align}
    |\kappa|\ll 2\times10^{-7}a_*\left(\frac{r_{\rm cld}}{44\,r_g}\right)^{-13/4}\frac{\rho_*}{\langle\bar\rho_{\rm disc}\rangle_t}\,.
\end{align}
For the benchmark cloud, this corresponds to $|\kappa|\ll4\times10^{-8}$ and $|\kappa|\ll2\times10^{-7}$ for MAD and SANE respectively. The relevant level splitting is of order $10\,{\rm mHz}$, well below the frequencies resolved by the available simulations, further motivating longer simulations to assess both the coherence and depletion of the cloud.

\textit{Incoherent Matched Template Search---}Because a poorly characterized disc causes the cloud phase to wander unpredictably, observations with total integration times $T_{\rm int}$ in excess of a single coherence time $T_{\rm coh}^{(i)}$ must be broken into a sequence of $N_{\rm coh}^{(i)} = \lfloor T_{\rm int}/T_{\rm coh}^{(i)}\rfloor$ coherent segments. In each segment, we project the photon counts onto both quadratures of the template and form the excess power, the squared modulus of the projection with its Poisson shot-noise contribution removed. Summing over segments gives the phase-insensitive statistic $\hat{P}^{(i)}_{\rm inc}$, whose detection significance after template maximization is (see \cref{app:SNR})
\begin{align}
    {\rm SNR}_{\rm inc}\approx \frac{\sqrt{N_{\rm coh}}}{2}\,{\rm SNR}_{\rm coh}^2(T_{\rm coh})\,.\label{eq:incoherent_snr_scaling}
\end{align}
The factor of $1/2$ arises because the excess power is quadratic in the photon counts: for each Gaussian quadrature $x$ of the projection, ${\rm Var}(x^2) = 2\langle x^2\rangle^2$, so the null standard deviation of the excess power is twice the per-quadrature noise variance.  Taking benchmark values, a detection at ${\rm SNR}_{\rm inc}\approx 8$ requires a fractional line energy modulation of about a percent:\footnote{The fiducial line flux and contrast may imply broadband count rates exceeding the pile-up or telemetry limits of EPIC-pn in Timing mode, necessitating a reduction in effective area or duty cycle (see \cref{tab:xray_detector_capabilities}).} 
\begin{align}\label{eqn:money}
    |\epsilon|\gtrsim{}&0.008\left(\frac{\mathcal{S}^{\rm cld}}{0.8}\right)^{-1}\left(\frac{\mathcal{T}}{0.54}\right)^{-1}\left(\frac{{\rm SNR}_{\rm inc}}{8}\right)^{1/2}\left(\frac{\Delta/\bar{E}}{0.3}\right)\nonumber\\
    &\times\left(\frac{\mathcal{F}}{10^{-2}\,{\rm cm}^{-2}\,{\rm s}^{-1}}\frac{A_{\rm eff}}{10^3\,{\rm cm}^2}\right)^{-1/2}\nonumber\\
    &\times\left(\frac{T_{\rm coh}}{1\,{\rm ks}}\frac{T_{\rm int}}{7\,{\rm days}}\right)^{-1/4}\,.
\end{align}
This threshold corresponds to a $5\sigma$ detection significance after factoring in $10^6$ independent search templates~\cite{Wette:2011eu}. Measurements from different years and different objects may in principle be combined, possibly extending $T_{\rm int}$ by orders of magnitude. Including other atomic lines, especially near $1\keV$ where the telescope effective area is several times larger, may also boost the signal.

\textit{Astrophysical Backgrounds---}Accretion discs are highly dynamical, turbulent environments with processes occurring over a broad range of spatial and temporal scales. This presents several distinct observational challenges. First, the optimal filter constructed for an ideal disc will generally not be a perfect match to a realistic signal, because unmodelled disc structure will induce phase offsets between energy bins. We find a template match of ${\cal T}\sim 0.22$ and $0.54$ for MAD and SANE respectively, where $\mathcal{T}$ gives the fraction of SNR recovered compared to a simple template model (see \cref{app:simulation_details}).

Second, the disc itself may possess structures that mimic the cloud signal. To test this, we produced mock iron line data using the MAD and SANE simulations, with and without a boson cloud (see \cref{app:simulation_details}). Without the injected cloud signal, we applied the coherent filter $w^{(i)}(E,t)$ corresponding to an idealized thick disc, with a smooth surface and constant height-to-radius ratio, for the duration of the simulation, corresponding to $395$ periods of the iron line oscillations. The estimated signal corresponded to $\epsilon\approx (2.1,0.62)\times 10^{-4}$ in MAD and SANE respectively, below the photon counting statistics noise represented in \cref{eqn:money}. An injected signal with $\epsilon\gtrsim(52,5.8)\times 10^{-4}$ was recovered successfully for MAD and SANE respectively. Smaller signals may be detected given longer coherent integration, and for thinner discs where the scalar amplitude is a larger fraction of its maximum at the reflecting surface. 

\begin{table*}[!tp]
    \centering
    \begin{tabular}{llcccccc}
        \toprule
        Status
        &Instrument and mode
        & \shortstack{Energy res.\ \\FWHM [eV]}
        & \shortstack{Energy-scale\\accuracy [eV]}
        & \shortstack{Time\\ res.\ [$\mu$s]}
        & \shortstack{Absolute time\\accuracy [$\mu$s]}
        & \shortstack{Effective \\area [cm$^2$]} 
        & \shortstack{Flux Limit\\{[Crab]}}
        \\
        \midrule
    
        Active
        & XMM/EPIC-pn Timing~{\cite{Struder:2001bh}}
        & $150$~{\cite{XMMUHB2026}}
        & $20$~{\cite{XMMEPICCal2025}}
        & $30$~{\cite{XMMUHB2026}}
        & $70$~{\cite{XMMEPICCal2025}}
        & $800$~{\cite{XMMUHB2026}}
        & $0.085$~{\cite{XMMUHB2026}}
        \\
        Active
        & XMM/EPIC-pn Burst~{\cite{Struder:2001bh}}
        & $150$~{\cite{XMMUHB2026}}
        & $20$~{\cite{XMMEPICCal2025}}
        & $7$~{\cite{XMMUHB2026}}
        & $70$~{\cite{XMMEPICCal2025}}
        & $800$~{\cite{XMMUHB2026}}
        & $6.3$~{\cite{XMMUHB2026}}
        \\
        Active
        & XRISM/Resolve~{\cite{XRISMPOG2026}}
        & $4.5$~{\cite{Porter:2025}}
        & $0.3$~{\cite{Eckart:2025}}
        & $20$~{\cite{XRISMPOG2026}}
        & $80$~{\cite{Sawada:2025,XRISMPOG2026}}
        & $176$~{\cite{XRISMResponses2026}} 
        & $0.5$~{\cite{2025JATIS..11d2005M,XRISMPOG2026}}
        \\
        Complete
        & NICER/XTI~{\cite{Gendreau:2016,Prigozhin:2016}}
        & $143$~{\cite{Markwardt:2023}}
        & $30$~{\cite{NICERAnalysisTips2023}}
        & $0.1$~{\cite{LaMarr:2016}}
        & $0.3$~{\cite{Gendreau:2016,NICERTechnicalDescription2020}}
        & $400$~{\cite{Wang:2021psz}} 
        & $1.0$~{\cite{NICERAnalysisTips2023}}
        \\

        Planned
        & NewAthena/X-IFU~{\cite{Cruise:2024mgo,Peille:2025mew}}
        & $4$~{\cite{Peille:2025mew}}
        & $0.65$~{\cite{Molin:2026}}
        & $10$~{\cite{Molin:2026}}
        & $50$~{\cite{Molin:2026}}
        & $ 890$~{\cite{XIFUResponses2026}} 
        & $1.0$~{\cite{Peille:2025mew}}
        \\

        Planned
        & NewAthena/WFI~{\cite{Cruise:2024mgo,WFIResponses2026}}
        & $154$
        & ---
        & $80$~{\cite{Sommer:2026}}
        & ---
        & $1390$ 
        & $1.0$~{\cite{Sommer:2026,2018CoSka..48..498M}}
        \\
    
        \bottomrule
    \end{tabular}
    \caption{Detector capabilities near the $6.4\keV$ Fe K$\alpha$ line. Energy resolution gives the measured FWHM of a monochromatic line; energy-scale accuracy gives the uncertainty in its calibrated position. Time resolution describes arrival-time precision within an observation (EPIC-pn mode resolution, Resolve/X-IFU relative timing, WFI frame duration); absolute timing accuracy describes alignment with an external clock. Effective area converts incident photon flux to detected count rate. On-axis values at $6.4\keV$ are interpolated from the responses Refs.~\cite{XRISMResponses2026,XIFUResponses2026,WFIResponses2026}, except for EPIC-pn's approximate full-frame handbook value~\cite{XMMUHB2026}. Responses assume Resolve's gate valve closed, the Resolve and X-IFU filter wheels open, and WFI's external optical blocking filter in place. Dashed quantities are unspecified in the cited sources.
    Other instruments are omitted: eROSITA's $50\,\mathrm{ms}$ CCD frame time is too long to resolve the expected modulation~\cite{eROSITA:2020emt}, while ROSAT~\cite{Voges:1999ju} and Swift/BAT~\cite{Barthelmy:2005hs} do not cover the Fe K$\alpha$ band. Swift/XRT's normally available timing modes are also insufficient~\cite{SWIFT:2005ngz}. EPIC-pn Timing and Burst modes have duty cycles of $99.5\%$ and $3\%$, respectively~\cite{XMMUHB2026}. Bright-source fluxes indicate characteristic thresholds for pile-up or event-processing limitations and depend on the source spectrum. One Crab corresponds to approximately $15\,{\rm keV\,cm^{-2}\,s^{-1}}$ in the 2--10 keV band.
}
    \label{tab:xray_detector_capabilities}
\end{table*}

Finally, astrophysical discs may exhibit additional processes that mimic the boson that are not captured by the MAD and SANE datasets. High frequency quasi-periodic oscillations in particular may contribute a background. However, at the frequencies that may contribute to the boson signal, they are expected to occupy highly redshifted regions near the horizon and could plausibly be masked by removing the lowest energy bins from the templates. Furthermore, their typical quality factors are on the order of $10$~\cite{Nowak:1996hg,2012MNRAS.426.1701B,Ingram:2019mna}, so that their contribution to the noise is suppressed by the coherent integration over many periods of the boson.

\textit{Target Sources---}The cloud in the quasi-equilibrium configuration radiates away energy into the environment in the form of bosons and gravitational waves. The duration of the quasi-equilibrium is approximately
\begin{align}
\label{eq:equilibrium_duration}
    \frac{T_{\rm eq}}{T_{\rm U}}&\approx 10^{-2}\left(\frac{r_{\rm cld}}{44\, r_g}\right)^{4}\left(\frac{M_\bullet}{10 M_\odot}\right)^2\left(\frac{M_{\rm cld}}{ 10^{-11}M_\odot}\right)^{-1}\!,
\end{align}
where $T_{\rm U} = 14\,{\rm Gyr}$ is the age of the Universe. The typical mass of the cloud depends on the strength of the boson self-interactions; in the case of interest, where the matter- and self-interactions are determined by the same physics, $M_{\rm cld}$ can be predicted as a function of the matter coupling. We illustrate this for a particular model in \cref{app:particle_model}.

In order to apply our proposed search, the target black hole should be rapidly spinning to sustain the cloud. If the equilibrium duration is shorter than the age of the X-ray binary or the spin-up time of the black hole, the presence of a boson may instead be probed statistically through its imprint on the black hole mass-spin distribution inferred from gravitational-wave observations~\cite{Arvanitaki:2016qwi,Ng:2019jsx,Ng:2020ruv,Ning:2026ebu,LIGOScientific:2026ctl,LIGOScientific:2026hex}. On the other hand, iron line measurements may be used to infer the spin independently, possibly allowing for searches that do not depend on the history of the object.

\textit{Detector Requirements---}Applying the matched template requires X-ray telescopes with sufficient time and energy resolution to resolve the period of the iron line oscillations and the associated spectral features. As illustrated in \cref{fig:setup}, the typical scale of the spectral features is ${\cal O}(0.1)\keV$, plausibly compatible with the charge-coupled device (CCD) energy resolution of XMM Newton and New Athena CCD near the $6.4\keV$ line. The timing resolution required is determined by $T_\mathrm{cld}$, \cref{eqn:Tcld}, the period over which the boson cloud completes a half-cycle. We summarize the detector capabilities of existing and planned X-ray telescopes in \cref{tab:xray_detector_capabilities}, and find that the instrumentation is broadly compatible with that required to resolve the template's spectral and temporal features.

\textbf{Outlook---}We have found that percent level oscillations of the iron line rest-frame emission energy caused by the presence of a superradiant cloud coupled to Standard Model matter may be detectable using X-ray binary emission data. This opens a new possible discovery channel for ultralight bosons. Furthermore, in the case that black hole spin statistics confirm a new boson, superradiant reverberation mapping could be used as a precision test to characterise the underlying particle physics. 

The discovery reach of this method may be improved in two main directions. First, longer GRMHD simulations of thin discs could probe the coherence of the cloud and the rate of level changing processes. Second, extending the analysis to soft X-ray line emission could substantially improve sensitivity due to the larger telescope effective area at these energies. 

The specific sensitivity of this search technique is model dependent; we demonstrate the mapping from the general phenomenological parameters onto a particular particle physics model in~\cref{app:particle_model}. X-ray polarimetry may also provide a powerful probe of axions: polarized light reflected by the accretion disc surface will experience periodic birefringence in the axion background. Unlike the iron line, which is only a subfraction of the reflection spectrum, birefringence will act on the polarized fraction of the reflected light, which may be substantially larger. The mapping from axion and dark photon couplings to the iron line energy and the extension to X-ray polarimetry is the subject of forthcoming work~\cite{CrequeSarbinowski:2026forthcoming}.

\let\savedaddcontentsline\addcontentsline
\renewcommand{\addcontentsline}[3]{}
\acknowledgements
\let\addcontentsline\savedaddcontentsline
We are grateful to Bob Wagoner, Dan Wilkins, and Masha Baryakhtar for many helpful discussions, Scott Hagen for contributing his expertise in X-ray spectroscopy, and Masha Baryakhtar and Bob Wagoner for insightful comments on the manuscript.

D.C.\ is grateful to Bob Wagoner and Dan Wilkins for the initial conversations that motivated this line of research, to Tudor Giurgica-Tiron for collaboration during the initial stages of this project, and to Mustafa Amin for encouragement to continue this line of research.
D.C.\ acknowledges the receipt of a grant from the Abdus Salam International Centre for Theoretical Physics (ICTP), Trieste, Italy, and the support of the Istituto Nazionale di Fisica Nucleare (INFN). This work was performed in part at the Aspen Center for Physics, which is supported by National Science Foundation grant PHY-2210452. For facilitating portions of this research, D.C.\ wishes to acknowledge the Center for Theoretical Underground Physics and Related Areas (CETUP*), The Institute for Underground Science at Sanford Underground Research Facility (SURF), and the South Dakota Science and Technology Authority for hospitality and financial support, as well as for providing a stimulating environment. 
A.D.\ is supported by funding from the European Union’s Horizon Europe research and innovation programme under the Marie Skłodowska-Curie grant agreement No 101151409 (GWStrings). Views and opinions expressed are however those of the authors only and do not necessarily reflect those of the European Union or the European Research Executive Agency (REA). Neither the European Union nor the granting authority can be held responsible for them. This work used the DiRAC Data Intensive service (CSD3 [*]) at the University of Cambridge, managed by the University of Cambridge University Information Services on behalf of the STFC DiRAC HPC Facility (www.dirac.ac.uk). The DiRAC component of CSD3 at Cambridge was funded by BEIS, UKRI and STFC capital funding and STFC operations grants. DiRAC is part of the UKRI Digital Research Infrastructure.

Generative AI tools, including ChatGPT and Claude, were used for language editing, code assistance, and to confirm mathematical results. The authors take full responsibility for the content of the manuscript.

\clearpage
\onecolumngrid

\makeatletter
\onecolumn@grid@setup
\let\set@footnotewidth\set@footnotewidth@one
\let\compose@footnotes\compose@footnotes@one
\count\footins=1000\relax
\makeatother
\tableofcontents

\appendix

\section{Particle Physics Model}
\label{app:particle_model}
In this appendix, we consider a model that straightforwardly exhibits the phenomena described in the main text. Consider a real scalar field $\phi$ quadratically coupled to the electron $\psi_e$,
\begin{align}\label{eq:toy_lagrangian}
    \mathcal{L}\supset -\frac{1}{2}m_\phi^2\phi^2-\frac{\lambda_\phi}{4!}\phi^4-m_e\left(1+\frac{\phi^2}{\Lambda^2}\right)\bar\psi_e\psi_e\,,
\end{align}
where $\lambda_\phi$ parametrizes the quartic self-interaction and $\Lambda$ is the UV scale that sets the strength of the $\mathbb{Z}_2$-symmetric interaction with the electron. This model specifies the modulation amplitude $\epsilon$, disc response $\kappa$, and cloud radius and mass $r_{\rm cld}$, $M_{\rm cld}$ used in the main text.

The parameter space available to this model is primarily constrained by the abundances of light elements if it constitutes the dark matter~\cite{Bouley:2022eer} and otherwise by superradiance~\cite{Baryakhtar:2020gao,Witte:2024drg}, though the BBN bounds of Ref.~\cite{Bouley:2022eer} constrain substantially stronger couplings than superradiance and therefore do not limit the parameter space we focus on.
Note that while a linear coupling to the electron would exhibit comparable superradiance phenomenology, it is considerably more constrained by fifth force experiments~\cite{Adelberger:2003zx,Long:1998dk,Merkowitz:2010kka,Brzeminski:2022sde,Bogorad:2023zmy,Fayet:2001nu,MICROSCOPE:2022doy,Schlamminger:2007ht,Lee:2020zjt,Cyncynates:2024ufu,Cyncynates:2024bxw}. Interactions weak enough to satisfy fifth force bounds would not be strong enough to leave an observable signal, even if all of the black hole angular momentum were extracted. We thus focus solely on the quadratic case.

The main physics input of this paper is that when the scalar potential and interactions emerge from the same UV physics, the oscillations of the disc properties are independent of the UV scale~\cite{Baryakhtar:2020gao}. We impose this structure on our toy model by taking the mass and quartic coupling to be comparable to those radiatively generated by the electron interaction, in which case they satisfy $|\lambda_\phi|/6=m_\phi^2/\Lambda^2$. We parametrize the strength of the (self-)interactions relative to this benchmark by
\begin{align}\label{eq:xi}
    \xi\equiv\frac{6m_\phi^2}{|\lambda_\phi|\Lambda^2}\,.
\end{align}

\paragraph{EFT Self-consistency}
In addition to the ratio of the mass and quartic, electron loops control the scalar mass itself, as well as higher order potential. A self-consistent though fine-tuned prescription is to take the scalar effective theory to have a cutoff $\Lambda_{\rm cut}$ that satisfies
\begin{align}
    m_\phi\ll \Lambda_{\rm cut}\ll m_e\ll\Lambda\,.
\end{align}
Taking $\Lambda_{\rm cut}$ to be a hard, Euclidean momentum space cutoff, the one-loop effective potential is then
\begin{align}
    V_{1\,\rm loop}(\phi) = -2\int_0^{\Lambda_{\rm cut}}\frac{{\rm d}^4k_E}{(2\pi)^4}\,\log\left[k_E^2 + m_e^2\left(1 + \frac{\phi^2}{\Lambda^2}\right)^2\right]\to - \frac{\Lambda_{\rm cut}^4}{8\pi^2}\log \left(1 + \frac{\phi^2}{\Lambda^2}\right)\,.
\end{align}
and the correction to the mass is
\begin{align}
    |\delta m_\phi| = 2.7\times 10^{-13}\ {\rm eV}\left(\frac{\Lambda_{\rm cut}}{20\,{\rm keV}}\right)^2\left(\frac{\Lambda}{2.4\times 10^{11}\,{\rm GeV}}\right)^{-1}\,.
\end{align}
The logarithmic effective potential itself satisfies the relationship $|\xi| = 1$, though the mass correction is negative, necessitating a bare mass to compensate, or to replace $\phi^2/\Lambda^2\to -\phi^2/\Lambda^2$ in the interaction.

\paragraph{Cloud Morphology}
For the purpose of computing the expected signal, we keep only the dominant $n=2$, $\ell=m=1$ mode in the spectral template. Its hydrogenic frequency is $\omega\approx m_\phi(1-\alpha^2/8)$, and its real field amplitude is
\begin{equation}\label{eq:scalar_cloud_profile}
\begin{aligned}
    \phi(r,\theta,\varphi,t)&=\phi_{\rm max}u(r,\theta)\cos(\varphi-\omega t)\,,&
    u(r,\theta)&=x {\rm e}^{1-x}\sin\theta\,,\qquad x\equiv\frac{r}{2r_{\rm cld}}\,,
\end{aligned}
\end{equation}
where the polar axis is aligned with the black-hole spin, the cloud radius is $r_{\rm cld} = r_{\rm g}/\alpha^2$, and the profile is normalized to $\max u=1$. 

In the 211/322 quasi-equilibrium, the dominant 211 mode reaches an amplitude~\cite{Baryakhtar:2020gao}
\begin{align}\label{eq:cloud_amplitude}
    \frac{\phi_{\rm max}}{\Lambda}=0.03\,\xi^{1/2}\left(\frac{\alpha}{0.15}\right)\left(\frac{a_*}{0.998}\right)^{1/4}\,,
\end{align}
where $a_*$ is the dimensionless black-hole spin. We use this leading estimate at our benchmark $\alpha=0.15$; at larger $\alpha$, additional populated levels and relativistic corrections can modify the prediction~\cite{Cannizzaro:2026qgf}.

To leading order, atomic line energies are primarily governed by the Hartree energy scale, \(\alpha _{\mathrm{EM}}^{2}m_{e}\), where \(\alpha _{\mathrm{EM}}\) is the electromagnetic fine-structure constant. Writing $\delta E_{{\rm K}\alpha}\equiv E_{{\rm K}\alpha}-\langle E_{{\rm K}\alpha}\rangle_t$, the oscillating part of the rest-frame iron-line energy is then
\begin{align}\label{eq:model_line_modulation}
    \frac{\delta E_{{\rm K}\alpha}(\bm{x},t)}{\bar{E}_{{\rm K}\alpha}}=\epsilon\,u^2(r,\theta)\cos[2(\varphi-\omega t)]\,,
\end{align}
with
\begin{equation}\label{eq:model_epsilon}
\begin{aligned}
    \epsilon&=\frac{\phi_{\rm max}^2}{2\Lambda^2}=4.5\times10^{-4}\,\xi\left(\frac{\alpha}{0.15}\right)^2\left(\frac{a_*}{0.998}\right)^{1/2}\,.
\end{aligned}
\end{equation}
The time-independent shift is included in the main text \cref{eqn:N_obs_main} as the $\langle\cdot\rangle_t$ term, while the cloud density profile $u^2(r,\theta)$ and photon propagation determine the template $w(E,t)$ and geometric factor $\mathcal{S}^{\rm cld}$. At $\alpha=0.15$ and $a_*=0.998$, the value $\xi\gtrsim24$ corresponds to $|\epsilon|\sim 0.01$, exceeding the benchmark sensitivity in \cref{eqn:money} of $|\epsilon|\gtrsim 0.008$.

\paragraph{Disc Response} For nonrelativistic electrons, \cref{eq:toy_lagrangian} induces the local mass correction $\delta m_\phi^2=2m_en_e/\Lambda^2$. To leading order in the medium perturbation,
\begin{align}\label{eq:model_frequency_shift}
    \delta\omega_{\rm disc}(t)\simeq\frac{m_e\bar n_e(t)}{m_\phi\Lambda^2}\,,
\end{align}
where $\bar n_e$ uses the same normalized cloud weight as \cref{eq:disc_frequency_shift}. For approximately uniform composition, we define $Y_e$ so that the electron number density is $n_e = Y_e \rho/m_p$, with $m_p$ the proton mass. Taking $\omega\simeq m_\phi$, comparison with \cref{eq:disc_frequency_shift} gives
\begin{equation}\label{eq:model_kappa}
\begin{aligned}
    \kappa&\approx\frac{Y_em_e\rho_*}{m_pm_\phi^2\Lambda^2}\approx 10^{-8} Y_e\left(\frac{\rho_*}{10^{-6}\,{\rm g\,cm^{-3}}}\right)
    \left(\frac{\Lambda}{2.4\times 10^{11}\,{\rm GeV}}\right)^{-2}\left(\frac{\alpha}{0.15}\right)^{-2}\left(\frac{M_\bullet}{10M_\odot}\right)^2\,.
\end{aligned}
\end{equation}
The main-text benchmark $\kappa=10^{-8}$ corresponds approximately to $\Lambda=2.4\times 10^{11}\,{\rm GeV}$ for ionized hydrogen and the stated black-hole parameters. 

\paragraph{Cloud Mass} In the dominant-mode approximation, the leading nonrelativistic cloud mass is
\begin{equation}\label{eq:model_cloud_mass}
\begin{aligned}
    M_{\rm cld}&\simeq m_\phi^2\int{\rm d}^3x\,\langle\phi^2(\bm{x},t)\rangle_t=\frac{8\pi {\rm e}^2}{\alpha^3}\left(\frac{\phi_{\rm max}}{m_\phi}\right)^2m_\phi\,.
\end{aligned}
\end{equation}
Substituting \cref{eq:cloud_amplitude} gives
\begin{equation}\label{eq:model_cloud_mass_benchmark}
\begin{aligned}
    M_{\rm cld}\simeq{}&3\times 10^{-11}M_\odot\,\left(\frac{\xi}{24}\right)\left(\frac{\Lambda}{2.4\times 10^{11}\,{\rm GeV}}\right)^2\left(\frac{M_\bullet}{10M_\odot}\right)\left(\frac{\alpha}{0.15}\right)^{-2}\left(\frac{a_*}{0.998}\right)^{1/2}\,,
\end{aligned}
\end{equation}
up to corrections from binding and other populated levels. This equation supplies the cloud mass entering the quasi-equilibrium duration in \cref{eq:equilibrium_duration}. At fixed $\xi$ and black-hole parameters, $\epsilon$ is independent of $\Lambda$, while $\kappa\propto\Lambda^{-2}$ and $M_{\rm cld}\propto\Lambda^2$. The coupling scale therefore enters the search through the coherence time and the duration of the quasi-equilibrium.

\paragraph{Signal Generalities}
The parameter $\xi$ measures the strength of the coupling to electrons relative to the scalar self-interaction, playing a role qualitatively analogous to an axion anomaly coefficient in setting the quasi-equilibrium signal amplitude. At fixed $\Lambda$ and black-hole parameters, increasing $\xi$ weakens the self-interaction and permits a more massive cloud, enhancing the signal while shortening the quasi-equilibrium lifetime. Maintaining a sufficiently long lifetime then favors smaller $\Lambda$, where disc-induced depletion is stronger. A sufficiently large $\xi$ can therefore eliminate the parameter region compatible with both the lifetime and disc-depletion constraints.

\section{Signal Derivation}
\label{app:signal_derivation}
In this appendix, we derive the signal templates for a set of given atomic lines in terms of variables at the site of emission.
\subsection{Line Emission}
We begin with the main observable: the observed photon count rate spectrum, Eq.~\eqref{eqn:flux_general},
\begin{align}
\frac{d\dot{N}_{\rm obs}}{dE} &= \frac{d\dot{N}_{\rm cont}}{dE} + A_{\rm eff}\sum_{\ell \in {\rm lines}} \int d\Omega\frac{d^2\Phi_{\ell}({\bm x}, t)}{d\Omega\,dE}\,.
\end{align}
Along a photon ray in a vacuum, the photon phase-space density $\propto \left[d^2\Phi_\ell({\bm x}, t)/(d\Omega\, dE)\right]/E^2$ is conserved from Liouville's Theorem. Hence, we convert from observed to emitted fluxes through the aforementioned energy rescaling while simultaneously introducing the travel time $\tau({\bm x})$ from photon emission at time $t_{\rm em}({\bm x}, t) = t - \tau({\bm x})$,
\begin{align}
    \frac{d^2\Phi_\ell({\bm x}, t)}{d\Omega\,dE} = g_\ell^2\left[{\bm x}, t_{\rm em}({\bm x}, t)\right] \phi_\ell\left[E, {\bm x}, t_{\rm em}({\bm x}, t)\right] \frac{d\Phi^{\rm em}_{\ell}\left[{\bm x}, t_{\rm em}({\bm x}, t)\right]}{d\Omega}\,,
\end{align}
with $g_\ell({\bm x}, t) = E/E_{\rm em}$ the (achromatic) redshift factor between the observed energy, $E$, and the emitted energy $E_{\rm em}$ caused by doppler and gravitational shifts, $\phi_\ell(E, {\bm x}, t)$ the intrinsic line profile, and $\Phi^{\rm em}_\ell({\bm x}, t)$ the emitted photon flux. The rest-frame line energy  $\bar{E}^{\rm cld}_\ell({\bm x}, t)$ and its intrinsic width $\sigma_\ell^{\rm cld}({\bm x}, t)$ are modulated by the cloud, so we decompose them as
\begin{align}
    \bar{E}^{\rm cld}_\ell({\bm x}, t) &= \bar{E}_\ell\left[1 + \epsilon s^{\rm cld}({\bm x}, t)\right],\quad \sigma^{\rm cld}_\ell({\bm x}, t) = \sigma_\ell\left[1 + \epsilon \eta_\ell s^{\rm cld}({\bm x}, t)\right]\,,
\end{align}
where $\bar{E}_\ell$ and $\sigma_\ell$  are the unmodulated rest-frame atomic line energy and intrinsic line width and $\epsilon$ is the amplitude of the line modulation so that the modulation shape satisfies ${\rm max}|s^{\rm cld}({\bm x}, t) - \left\langle s^{\rm cld}({\bm x}, t)\right\rangle_t| = 1$ with $|\epsilon|\bar{E}_\ell$ the peak energy shift about the average. The factor $\eta_\ell$ instead encapsulates the degree to which the line width is modulated relative to the line energy. The cloud dynamics operate on timescales much longer than atomic decays and do not reorganize the hierarchy of line-width contributions, so we may assume a line profile that is self-similar (e.g. a Gaussian or Lorentzian), 
\begin{align}
\phi_\ell(E, {\bm x}, t) = \frac{1}{\sigma_\ell^{\rm cld}({\bm x}, t)}\psi_\ell\left[\frac{E_{\rm em} - \bar{E}_\ell^{\rm cld}({\bm x}, t)}{\sigma_\ell^{\rm cld}({\bm x}, t)}\right]\,,
\end{align}
which has a linear expansion about $\epsilon = 0$
\begin{align}
    \phi_\ell(E, {\bm x}, t) &= \phi_\ell^{(0)}(E, {\bm x}, t) + \epsilon s^{\rm cld}({\bm x}, t)\left[\bar{E}_\ell\frac{\partial\phi_\ell(E, {\bm x}, t)}{\partial\bar{E}_\ell^{\rm cld}} + \eta_\ell \sigma_\ell \frac{\partial\phi_\ell(E, {\bm x}, t)}{\partial\sigma_\ell^{\rm cld}}\right]_{\epsilon = 0}\,,
\end{align}
where $\phi_\ell^{(0)}(E, {\bm x}, t)$ is the unmodulated rest-frame line profile.  The self-similarity allows us to convert to derivatives with respect to emitted energies, $\partial \phi_\ell/\partial\bar{E}_\ell^{\rm cld}|_{\epsilon = 0} = - \partial \phi^{(0)}_\ell/\partial E_{\rm em}$ and $\partial \phi_\ell/\partial \sigma_\ell^{\rm cld}|_{\epsilon = 0} = - \sigma_\ell^{-1}\,\partial[(E_{\rm em} - \bar{E}_\ell)\phi^{(0)}_\ell]/\partial E_{\rm em}$, so that the linear correction is a total derivative,
\begin{align}
    \phi_\ell - \phi^{(0)}_\ell = -\epsilon\, s^{\rm cld}({\bm x}, t)\, \bar{E}_\ell \frac{\partial}{\partial E_{\rm em}}\left\{\left[1 + \eta_\ell\left(\frac{E_{\rm em}}{\bar{E}_\ell} - 1\right)\right]\phi^{(0)}_\ell(E_{\rm em}, {\bm x})\right\}\,.
\end{align}
Further converting to observed energies through the achromatic redshift factor and plugging our linearization back into the observed photon count rate spectrum, we obtain
\begin{align}
    \frac{d\dot{N}_{\rm obs}}{dE} = \frac{d\dot{N}_{\rm cont}}{dE} + \sum_{\ell \in {\rm lines}} \frac{d\dot{N}_\ell^{(0)}}{dE}+{}\epsilon\sum_{\ell \in {\rm lines}}\frac{A_{\rm eff} \Phi_\ell}{\Delta_\ell}\frac{\bar{E}_\ell}{\Delta_\ell}\mathcal{W}^{\rm cld}_\ell(E, t)\,,
\end{align}
with
\begin{align}
    \mathcal{W}^{\rm cld}_\ell(E, t) &\equiv -\frac{\Delta_\ell^2}{\Phi_\ell}\frac{\partial}{\partial E}\int {\rm d}\Omega\, g_\ell^3\left[{\bm x}, t_{\rm em}({\bm x}, t)\right] \frac{d\Phi^{\rm em}_{\ell}\left[{\bm x}, t_{\rm em}({\bm x}, t)\right]}{d\Omega}\, s^{\rm cld}\left[{\bm x},t_{\rm em}({\bm x}, t)\right] \nonumber \\
    &\hspace{2.2cm}\times\left[1 + \eta_\ell \left(\frac{E}{g_\ell\left[{\bm x}, t_{\rm em}({\bm x}, t)\right]\bar{E}_\ell} - 1\right)\right]\phi^{(0)}_\ell\!\left(\frac{E}{g_\ell\left[{\bm x}, t_{\rm em}({\bm x}, t)\right]}\,, {\bm x}\right),\\
    \Phi_\ell &\equiv \int d\Omega\, g^3_\ell\left[{\bm x}, t_{\rm em}({\bm x}, t)\right]\frac{d\Phi^{\rm em}_{\ell}\left[{\bm x}, t_{\rm em}({\bm x}, t)\right]}{d\Omega}\,,
\end{align}
the line-shape modulated spectrum, where we have pulled the energy derivative outside the solid-angle integral because $g_\ell$, $s^{\rm cld}$, and $\Phi^{\rm em}_\ell$ do not depend on the observed energy. Note that the normalization condition of the intrinsic line-shape is an integral over emitted energies, thus yielding the extra factor of $g_\ell$ in the photon line count definition $\Phi_\ell$ above.

Next, we split the shape into its time average and residual modulations, $\mathcal{W}^{\rm cld}_\ell(E, t) \equiv \left\langle \mathcal{W}^{\rm cld}_\ell(E, t) \right\rangle_t + \delta \mathcal{W}^{\rm cld}_\ell(E, t)$. The residuals are further factorized into an amplitude times a unit-normalized weight that carries the temporal and spectral data of the signal, $\delta\mathcal{W}^{\rm cld}_\ell(E, t) \equiv \mathcal{S}_\ell^{\rm cld} w_\ell^{\rm cld}(E, t) $. We fix the amplitude to be the standard deviation of the weight, whose corresponding variance is integrated across all energies, 
\begin{align}\label{eqn:S_evaluate}
    \left[\mathcal{S}_{\ell}^{\rm cld}\right]^2 = \frac{2}{\Delta_\ell}\int dE \left\langle\left[\delta \mathcal{W}^{\rm cld}_\ell(E, t)\right]^2\right\rangle_t.
\end{align}
Hence, an exactly sinusoidal reference template of period $T_{\rm cld}$ on a rectangular band of width $\Delta_\ell$, $\mathcal{W}_\ell^{\rm cld}(E, t) = \cos\left(2\pi t/T_{\rm cld}\right) \Theta\left[\left(\bar{E}_\ell + \Delta_\ell/2\right) - E\right]\Theta\left[E -  \left(\bar{E}_\ell - \Delta_\ell/2\right)\right]$ will have unit variance, $\mathcal{S}_{\ell}^{\rm cld} = 1$. In general, $\mathcal{S}_{\ell}^{\rm cld}$  carries all geometric dependence (e.g. disc inclination, emissivity, overlap of the cloud profile with the emitting region, light-travel smearing, etc).

Taking the continuum and the unmodulated line emission to be stationary, the time-averaged observed spectrum is the sum of the continuum, the unmodulated line, and the time-average modulated shift,  we recover the generalized version of the equation in the main text,
\begin{align}
    \frac{d\dot{N}_{\rm obs}}{dE}\! = {\left\langle\! \frac{d \dot N_{\rm obs}}{dE} \!\right\rangle}_{\!\!\!t} + \epsilon\sum_{\ell \in {\rm lines}}\frac{A_{\rm eff}\Phi_{\ell}}{\Delta_{\ell}} \frac{\bar{E}_{\ell}}{\Delta_{\ell}}\mathcal{S}_{\ell}^{\rm cld} w_{\ell}^{\rm cld}(E,t)\,.
\end{align}

\subsection{Disc Variability Model}
In practice, neither the continuum nor the unmodulated line is stationary. We split both into time averages and residuals,
\begin{align}
    \frac{d\dot{N}_{\rm cont}}{dE} \to \left\langle \frac{d\dot{N}_{\rm cont}}{dE} \right\rangle_t + \frac{d\delta\dot{N}_{\rm cont}}{dE}, \qquad \frac{d\Phi^{\rm em}_\ell}{d\Omega} \to \left\langle \frac{d\Phi^{\rm em}_\ell}{d\Omega}\right\rangle_t + \frac{d\delta\Phi^{\rm em}_\ell}{d\Omega}\,,
\end{align}
where the emitted line flux varies as the coronal illumination of the disc changes. The latter contributes the residual line count rate
\begin{align}
    \frac{d\delta\dot{N}^{(0)}_\ell}{dE} \equiv A_{\rm eff}\int {\rm d}\Omega\, g_\ell^2\left[{\bm x}, t_{\rm em}({\bm x}, t)\right]\, \phi^{(0)}_\ell\!\left(\frac{E}{g_\ell\left[{\bm x}, t_{\rm em}({\bm x}, t)\right]}, {\bm x}\right)\, \frac{d\delta\Phi^{\rm em}_{\ell}\left[{\bm x}, t_{\rm em}({\bm x}, t)\right]}{d\Omega}\,,
\end{align}
while $\Phi_\ell$ and $\mathcal{W}^{\rm cld}_\ell$ are evaluated with the time-averaged emitted flux. Cross terms of order $\epsilon\, \delta\Phi^{\rm em}_\ell$, which modulate the signal amplitude and scatter its power into sidebands, are second order in small quantities and neglected. With the combined residual $d\delta\dot{N}/dE \equiv d\delta\dot{N}_{\rm cont}/dE + \sum_\ell d\delta\dot{N}^{(0)}_\ell/dE$, the observed spectrum is shifted as
\begin{align}
    \frac{d\dot{N}_{\rm obs}}{dE} \to \frac{d\dot{N}_{\rm obs}}{dE} + \frac{d\delta\dot{N}(t)}{dE}\,.
\end{align}

We now address this additional unmodulated residual term. While it does not contribute meaningfully in known sources, it requires explicit verification in future searches. X-ray binaries exhibit aperiodic broadband variability and quasi-periodic oscillations, which the reflected line inherits through reverberation. We model the combined residual as a zero-mean stationary stochastic process characterized by its cross-spectral density between energies,
\begin{align}
    \left\langle \frac{d\delta\dot{N}(E, t)}{dE}\frac{d\delta\dot{N}(E', t')}{dE'} \right\rangle = \int {\rm d}f\, P_\delta(E, E'; f)\, {\rm e}^{2\pi {\rm i} f (t - t')}\,,
\label{eqn:variability_psd}
\end{align}
with $P_\delta(E', E; f) = P^*_\delta(E, E'; f)$. To make this process concrete, we model the continuum near the line as a power law that fluctuates in both normalization and slope about a pivot energy $E_p$,
\begin{align}
    \frac{d\dot{N}_{\rm cont}}{dE} = K(t)\left(\frac{E}{E_p}\right)^{-\Gamma(t)}\,, \qquad K(t) = \bar{K}\left[1 + \delta_K(t)\right]\,, \qquad \Gamma(t) = \bar{\Gamma} + \delta\Gamma(t)\,,
\end{align}
and the unmodulated line as fluctuating in overall normalization with the coronal illumination, $d\delta\Phi^{\rm em}_\ell(\bm x,t)/d\Omega = \delta_\ell[t-\tau_{\rm c}(\bm x)]\,\langle d\Phi^{\rm em}_\ell/d\Omega \rangle_t$, where $\tau_{\rm c}(\bm x)$ is the light-travel time from the corona to the disc. To linear order, and writing $\delta_\alpha(t)=\int{\rm d}f\,\tilde\delta_\alpha(f)\,{\rm e}^{2\pi{\rm i}ft}$, the residual count rate is then
\begin{align}
    \frac{d\delta\dot{N}(t)}{dE} = {\left\langle \frac{d\dot{N}_{\rm cont}}{dE}\right\rangle}_{\!t}\left[\delta_K(t) - \ln\!\left(\frac{E}{E_p}\right)\delta\Gamma(t)\right] + \sum_{\ell \in {\rm lines}}\int{\rm d}f\,u_\ell(E;f)\,\tilde\delta_\ell(f)\,{\rm e}^{2\pi{\rm i}ft} \equiv \sum_\alpha \int{\rm d}f\,u_\alpha(E;f)\,\tilde\delta_\alpha(f)\,{\rm e}^{2\pi{\rm i}ft}\,,
\end{align}
with $\delta_\alpha \in \{\delta_K, \delta\Gamma, \delta_\ell\}$, frequency-independent continuum shapes $u_K = \langle d\dot{N}_{\rm cont}/dE\rangle_t$ and $u_\Gamma = -\ln(E/E_p)\langle d\dot{N}_{\rm cont}/dE\rangle_t$, and the reverberated line shape
\begin{align}
    u_\ell(E;f) \equiv A_{\rm eff}\int {\rm d}\Omega\, g_\ell^2(\bm x)\, \phi^{(0)}_\ell\!\left(\frac{E}{g_\ell(\bm x)}, {\bm x}\right)\left\langle\frac{d\Phi^{\rm em}_{\ell}}{d\Omega}\right\rangle_t{\rm e}^{-2\pi{\rm i}f[\tau_{\rm c}(\bm x)+\tau(\bm x)]}\,,
\end{align}
where $\tau(\bm x)$ is the disc-to-observer travel time introduced earlier, so that $\tau_{\rm c}+\tau$ is the total corona-to-observer delay through the disc element at $\bm x$. This shape reduces to $\langle d\dot{N}_{{\rm line},\,\ell}/dE\rangle_t$ for $f(\tau_{\rm c}+\tau)\ll1$.  At the kilohertz frequencies of interest, delays across the inner disc are comparable to the modulation period, so the line fluctuation acquires an energy-dependent phase. Specifying the auto- and cross-spectra of the fractional fluctuations,
\begin{align}
    \left\langle \delta_\alpha(t)\, \delta_\beta(t') \right\rangle = \int {\rm d}f\, P_{\alpha\beta}(f)\, {\rm e}^{2\pi {\rm i} f (t - t')},
\end{align}
with $P_{KK} \equiv P_K$ and $P_{\Gamma\Gamma} \equiv P_\Gamma$ the normalization and spectral-index power spectral densities and $P_{K\Gamma}$ their cross-spectrum, the cross-spectral density of Eq.~\eqref{eqn:variability_psd} factorizes as $P_\delta(E, E'; f) = \sum_{\alpha\beta} u_\alpha(E;f)\, P_{\alpha\beta}(f)\, u^*_\beta(E';f)$.

\section{SNR Derivations}
\label{app:SNR}
In this appendix, we derive the signal-to-noise ratio for coherent and incoherent searches. In each subsection we first neglect any disc variability and return to addressing it at the end. 
\subsection{Coherent}\label{app:coherent_SNR}
We begin with the optimal estimator for the number of counts, built from template $i$ of the bank,
\begin{align}
    \widehat{N}_{\rm sig}^{(i)} &= \int  {\rm d}E\int_{0}^{T_{\rm int}}\, {\rm d}t\, w^{(i)}_\ell(E, t) \frac{d\dot{N}_{\rm obs}}{dE}.
\end{align}
The banked template $w^{(i)}_\ell$ generally differs from the true signal template $w^{\rm cld}_\ell$, although both are normalized according to Eq.~\eqref{eq:template_normalization}. We quantify the mismatch by the template-match factor
\begin{align}
    \mathcal{T}_\ell^{(i)} \equiv \max_{\theta}\, \frac{\int {\rm d}E\, \big\langle w^{(i)}_\ell\!\left(E, t - \theta/\omega^{(i)}_{\rm cld}\right) w^{\rm cld}_\ell(E, t)\big\rangle_t}{\left[\int {\rm d}E\, \big\langle \big(w^{(i)}_\ell\big)^2\big\rangle_t \int {\rm d}E\, \big\langle \big(w^{\rm cld}_\ell\big)^2\big\rangle_t\right]^{1/2}}  = \frac{2}{\Delta_\ell} \max_{\theta}\, \int {\rm d}E\, \big\langle w^{(i)}_\ell\!\left(E, t - \theta/\omega^{(i)}_{\rm cld}\right) w^{\rm cld}_\ell(E, t)\big\rangle_t\leq 1\,,
\end{align}
where maximization over the constant phase offset $\theta$ reflects that the absolute phase of the cloud is unknown, the first equality comes from the template normalization condition, and the bound follows from the Cauchy--Schwarz inequality. For the phase-aligned template, the sample-to-sample Poisson photon expectation value is
\begin{align}
    \left\langle \widehat{N}^{(i)}_{\rm sig} \right\rangle &= \frac{1}{2}\epsilon\,\mathcal{S}^{\rm cld}_\ell\, \mathcal{T}^{(i)}_\ell \frac{\bar{E}_\ell}{\Delta_\ell} A_{\rm eff} \Phi_\ell T_{\rm int}\,.
\end{align}
Under Poisson photon statistics, $\text{Cov}\!\left[\frac{d\dot{N}_{\rm obs}(E,t)}{dE},\frac{d\dot{N}_{\rm obs}(E',t')}{dE'}\right] = \left\langle\frac{d\dot{N}_{\rm obs}(E,t)}{dE}\right\rangle\delta(E-E')\delta(t-t')$, the estimator variance under the null hypothesis ($\epsilon = 0$) is
\begin{align}
    {\rm Var}\!\left(\widehat{N}^{(i)}_{\rm sig}\right) &= \int  {\rm d}E\int_{0}^{T_{\rm int}}\, {\rm d}t\, \left[w_\ell^{(i)}(E, t)\right]^2 \left({\left\langle \frac{d\dot{N}_{\rm cont}}{dE} \right\rangle}_{\!t} + {\left\langle \frac{d\dot{N}_{{\rm line},\,\ell}}{dE} \right\rangle}_{\!t}\right)\,, \nonumber \\
    &\approx \frac{1}{2}A_{\rm eff}\Phi_\ell T_{\rm int}\left(\frac{\Delta_\ell}{W_\ell} + 1\right)\,,
\end{align}
where $W_\ell \equiv \Phi_\ell / \left\langle d\Phi_{\rm cont}/dE \right\rangle_t$ is the equivalent width of line $\ell$. Taking the ratio gives the coherent signal-to-noise ratio,
\begin{align}
    \left[{\rm SNR}^{(i)}_{\rm coh}\left(T_{\rm int}\right)\right]^2 &= \frac{\left\langle \widehat{N}^{(i)}_{\rm sig}\right\rangle^2}{{\rm Var}\left(\widehat{N}^{(i)}_{\rm sig}\right)} = \frac{\left(\frac{1}{2}|\epsilon|\mathcal{S}^{\rm cld}_\ell\, \mathcal{T}^{(i)}_\ell \frac{\bar{E}_\ell}{\Delta_\ell} A_{\rm eff} \Phi_\ell T_{\rm int}\right)^2}{\frac{1}{2}A_{\rm eff}\Phi_\ell T_{\rm int}\left(\Delta_\ell / W_\ell + 1\right)}\,, \\
    \implies {\rm SNR}^{(i)}_{\rm coh}(T_{\rm int}) &\approx |\epsilon| \mathcal{S}^{\rm cld}_\ell\, \mathcal{T}^{(i)}_\ell \frac{\bar{E}_\ell}{\Delta_\ell}\sqrt{\frac{1}{2}A_{\rm eff}T_{\rm int}\mathcal{F}_\ell}\,,
\end{align}
where $\mathcal{F}_\ell \equiv \Phi_\ell / \left(1 + \Delta_\ell / W_\ell\right)$ is the contrast-normalized line photon flux.

\subsection{Incoherent}\label{app:incoherent_SNR}
When $T_{\rm int} > T_{\rm coh}$, the cloud oscillation phase $\theta_j$ drifts randomly across timescales $\sim T_{\rm coh}$. As a result, we perform an incoherent search and partition the observation into $N_{\rm coh}^{(i)} = \lfloor T_{\rm int}/T_{\rm coh}^{(i)}\rfloor$ independent coherent segments of duration $T_{\rm coh}^{(i)}$ for each template $i$. The template bank spans the unknown cloud frequency $\omega^{(i)}_{\rm cld}$ together with the source and disc parameters that set the template's spectral shape. For each template, $T_{\rm coh}^{(i)}$ is chosen to contain an integer number of modulation periods $T^{(i)}_{\rm cld} = 2\pi/\omega^{(i)}_{\rm cld}$. At linear order in $\epsilon$, each template oscillates at a single harmonic $\omega^{(i)}_{\rm cld}$ with an energy-dependent amplitude and light-travel phase, $w_\ell^{(i)}(E, t) = {\rm Re}\!\left[c^{(i)}_\ell(E)\,{\rm e}^{{\rm i}\omega^{(i)}_{\rm cld} t}\right]$, and likewise $w_\ell^{\rm cld}(E, t) = {\rm Re}\!\left[c^{\rm cld}_\ell(E)\,{\rm e}^{{\rm i} \omega_{\rm cld} t}\right]$ for the true signal. An arbitrary phase offset $\theta_j$ corresponds to a time shift $w_\ell^{(i)}(E, t - \theta_j/\omega^{(i)}_{\rm cld}) = \cos\theta_j\, w_{\ell, c}^{(i)}(E, t) + \sin\theta_j\, w_{\ell, s}^{(i)}(E, t)$, spanned by the quadrature pair
\begin{align}
    w_{\ell, c}^{(i)}(E, t) \equiv w_\ell^{(i)}(E, t), \qquad w_{\ell, s}^{(i)}(E, t) \equiv w_\ell^{(i)}\!\left(E, t - \frac{T^{(i)}_{\rm cld}}{4}\right) = {\rm Im}\!\left[c^{(i)}_\ell(E)\,{\rm e}^{{\rm i}\omega^{(i)}_{\rm cld} t}\right].
\end{align}
For $\omega^{(i)}_{\rm cld} = \omega_{\rm cld}$, the time average in the template-match factor gives $\langle w^{(i)}_\ell(E, t - \theta/\omega_{\rm cld})\, w^{\rm cld}_\ell(E, t)\rangle_t = \frac{1}{2}{\rm Re}\big[c^{(i)*}_\ell(E)\, c^{\rm cld}_\ell(E)\, {\rm e}^{{\rm i}\theta}\big]$, so the maximization over $\theta$ is performed analytically,
\begin{align}
    \mathcal{T}^{(i)}_\ell = \frac{\left|\int {\rm d}E\, c^{(i)*}_\ell(E)\, c^{\rm cld}_\ell(E)\right|}{\left[\int {\rm d}E\, \big|c^{(i)}_\ell(E)\big|^2 \int {\rm d}E\, \big|c^{\rm cld}_\ell(E)\big|^2\right]^{1/2}}\,.
\end{align}
We combine the quadrature pair into the complex template
\begin{align}
    \widetilde{w}^{(i)}_\ell(E, t) \equiv w_{\ell, c}^{(i)}(E, t) - {\rm i}\, w_{\ell, s}^{(i)}(E, t) = c^{(i)*}_\ell(E)\,{\rm e}^{-{\rm i}\omega^{(i)}_{\rm cld} t}\,,
\end{align}
and define the complex matched-filter projection over segment $j$ in direct analogy with the coherent estimator,
\begin{align}
    z^{(i)}_j \equiv \int {\rm d}E\int_{jT_{\rm coh}^{(i)}}^{(j+1)T_{\rm coh}^{(i)}}  {\rm d}t\, \widetilde{w}^{(i)}_\ell(E, t)\, \frac{d\dot{N}_{\rm obs}}{dE}\,,
\end{align}
whose real and imaginary parts are the coherent estimators built from $w^{(i)}_{\ell,c}$ and $-w^{(i)}_{\ell,s}$, respectively. For the observed photon arrivals $(E_k, t_k)$, $d\dot{N}_{\rm obs}/dE = \sum_k \delta(E - E_k)\,\delta(t - t_k)$, so that $z^{(i)}_j = \sum_{k \in j} \widetilde{w}^{(i)}_\ell(E_k, t_k)$. Because $\theta_j$ wanders stochastically between segments, we stack the phase-agnostic excess power per segment with the Poisson shot-noise contribution removed,
\begin{align}
    P^{(i)}_j \equiv \big|z^{(i)}_j\big|^2 - \int {\rm d}E\int_{jT_{\rm coh}^{(i)}}^{(j+1)T_{\rm coh}^{(i)}}  {\rm d}t\, \big|\widetilde{w}^{(i)}_\ell(E, t)\big|^2 \frac{d\dot{N}_{\rm obs}}{dE}\,, \qquad \widehat{P}^{(i)}_{\rm inc} \equiv \sum_{j=1}^{N^{(i)}_{\rm coh}} P^{(i)}_j\,.
\end{align}
By the Poisson covariance above, $\langle |z^{(i)}_j|^2\rangle = |\langle z^{(i)}_j\rangle|^2 + \int\!\!\int {\rm d}E\, {\rm d}t\, |\widetilde{w}^{(i)}_\ell|^2 \langle d\dot{N}_{\rm obs}/dE\rangle$, so the subtracted term removes the shot noise in an exact, unbiased manner directly from the photon data, without requiring a separate continuum fit. We see that, for discrete photons, the subtracted term is diagonal in coherence bins $\sum_{k \in j} |\widetilde{w}^{(i)}_\ell(E_k, t_k)|^2$, leaving the off-diagonal coherence bin power $P^{(i)}_j = \sum_{k \neq l \in j} \widetilde{w}^{(i)}_\ell(E_k, t_k)\,\widetilde{w}^{(i)*}_\ell(E_l, t_l)$. We emphasize that $z^{(i)}_j$ is complex and the incoherent estimator considers only the overlap modulus so that the phase offset $\theta_j$ in each segment is zeroed and every segment attains the phase-maximized $\mathcal{T}^{(i)}_\ell$.

\begin{figure}
    \centering
    \includegraphics[width=0.5\columnwidth]{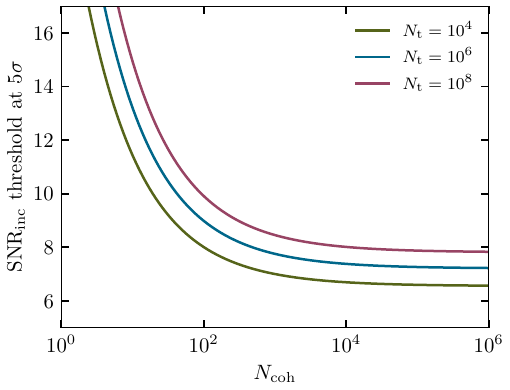}
    \caption{Incoherent detection threshold ${\rm SNR}_{\rm inc}$ required for a global one-sided $5\sigma$ detection, $p_{\rm global}=2.9\times10^{-7}$, as a function of the number of coherent segments $N_{\rm coh}$, for $N_{\rm t}=10^4$, $10^6$, and $10^8$ independent templates. Each template is assigned the local false-alarm probability $p_{\rm local}=1-(1-p_{\rm global})^{1/N_{\rm t}}\simeq p_{\rm global}/N_{\rm t}$. When each segment contains many photons, the two quadratures of $z^{(i)}_j$ are Gaussian distributed with variance $\sigma^2_{(i)}$, so that under the null hypothesis $\sum_j|z^{(i)}_j|^2/\sigma^2_{(i)}$ follows a $\chi^2$ distribution with $2N_{\rm coh}$ degrees of freedom and ${\rm SNR}_{\rm inc}=(\chi^2_{2N_{\rm coh}}-2N_{\rm coh})/\sqrt{4N_{\rm coh}}$.  Because the null-hypothesis distribution is right-skewed, the threshold exceeds its Gaussian limit for finite $N_{\rm coh}$. In accordance with the look-elsewhere effect, the detection threshold increases with the number of templates.}
    \label{fig:inc_threshold}
\end{figure}

In each segment, the two quadratures have equal, uncorrelated noise variance $\sigma_{(i)}^2 \approx \frac{1}{2}A_{\rm eff}\Phi_\ell T_{\rm coh}^{(i)}\left(\Delta_\ell/W_\ell + 1\right)$, so the null variance of $P^{(i)}_j = [{\rm Re}(z^{(i)}_j)]^2 + [{\rm Im}(z^{(i)}_j)]^2$ is ${\rm Var}(P^{(i)}_j) = 4\sigma_{(i)}^4$. Summing over $N_{\rm coh}^{(i)}$ independent segments yields $\langle \widehat{P}^{(i)}_{\rm inc}\rangle = N_{\rm coh}^{(i)}\sigma_{(i)}^2\,\left[{\rm SNR}^{(i)}_{\rm coh}\left(T_{\rm coh}^{(i)}\right)\right]^2$ and $\sqrt{{\rm Var}(\widehat{P}^{(i)}_{\rm inc})} = 2\sigma_{(i)}^2\sqrt{N_{\rm coh}^{(i)}}$, giving a detection significance
\begin{align}
    {\rm SNR}^{(i)}_{\rm inc}(T_{\rm int}) &=\frac{\left\langle \widehat{P}^{(i)}_{\rm inc} \right\rangle}{\sqrt{{\rm Var}\left(\widehat{P}^{(i)}_{\rm inc}\right)}} = \frac{\sqrt{N_{\rm coh}^{(i)}}}{2}\,\left[{\rm SNR}^{(i)}_{\rm coh}\left(T_{\rm coh}^{(i)}\right)\right]^2\,.
\end{align}
Using a single phase per segment instead yields $\sqrt{N_{\rm coh}}\,\big[{\rm SNR}^{(i)}_{\rm coh}(T_{\rm coh})\big]^2/(2\sqrt{2})$. Since the null distribution of $\widehat{P}^{(i)}_{\rm inc}$ is a function of the number of coherence time bins, templates with different coherence times cannot be compared through their raw powers. The search statistic is instead the smallest local false-alarm probability over the bank, each computed from the $\chi^2_{2N^{(i)}_{\rm coh}}$ null distribution of its template, and the detection threshold is set by the number of independent templates (see Fig.~\ref{fig:inc_threshold}).
The factor of $1/2$ relative to the squared coherent SNR at $T_{\rm int}=T^{(i)}_{\rm coh}$ arises because $P^{(i)}_j$ is quadratic in the data: for each Gaussian quadrature $x$, ${\rm Var}(x^2)=2\langle x^2\rangle^2$, so that ${\rm Var}(P^{(i)}_j)=[2\sigma^2_{(i)}]^2$ and the null standard deviation of the excess power is twice the per-quadrature variance. 

\subsection{ Variability}\label{app:variability_SNR}
Source variability, Eq.~\eqref{eqn:variability_psd}, supplements the Poisson covariance and adds to the estimator variance a term
\begin{align}
    \int {\rm d}E\, {\rm d}E' \int_0^{T_{\rm int}}\!\! {\rm d}t\, {\rm d}t'\, w_\ell^{(i)}(E, t)\, w_\ell^{(i)}(E', t') \int {\rm d}f\, P_\delta(E, E'; f)\, {\rm e}^{2\pi {\rm i} f (t - t')} \approx \frac{1}{2}T_{\rm int}\,V^{(i)}_\ell\,,
\end{align}
where, for $T_{\rm int} \gg T^{(i)}_{\rm cld}$ and $P_\delta$ smooth on frequency scales $\sim 1/T_{\rm int}$, the time integrals select the variability at the template frequency $f^{(i)}_{\rm cld} = \omega^{(i)}_{\rm cld}/2\pi$, giving the template-weighted variability power
\begin{align}
    V^{(i)}_\ell \equiv \int {\rm d}E\, {\rm d}E'\, c^{(i)*}_\ell(E)\, P_\delta\big(E, E'; f^{(i)}_{\rm cld}\big)\, c^{(i)}_\ell(E') \geq 0\,.
\end{align}
The signal expectation is unaffected by the zero-mean variability, so the results of the preceding subsections carry over with the replacements
\begin{align}
    {\rm Var}\!\left(\widehat{N}^{(i)}_{\rm sig}\right) &\to {\rm Var}\!\left(\widehat{N}^{(i)}_{\rm sig}\right) + \frac{1}{2}T_{\rm int}V^{(i)}_\ell\,, &
    \mathcal{F}_\ell &\to \frac{\Phi_\ell}{1 + \Delta_\ell/W_\ell + V^{(i)}_\ell/(A_{\rm eff}\Phi_\ell)}\,, \nonumber \\
    \sigma^2_{(i)} &\to \sigma^2_{(i)} + \frac{1}{2}T^{(i)}_{\rm coh}V^{(i)}_\ell\,, &
    P^{(i)}_j &\to P^{(i)}_j - T^{(i)}_{\rm coh}\widehat{V}^{(i)}_\ell\,.
\end{align}
The last replacement is required because $\langle |z^{(i)}_j|^2\rangle$ acquires an additional $T^{(i)}_{\rm coh}V^{(i)}_\ell$ that is not removed by the photon diagonal, since correlated rate fluctuations populate the off-diagonal pairs. We therefore subtract an estimate $\widehat{V}^{(i)}_\ell$, obtained from the same projection evaluated at neighbouring frequencies, where $P_\delta$ varies smoothly but the cloud signal is absent. With these replacements, $\mathcal{F}_\ell$ becomes template dependent through $V^{(i)}_\ell$.

Inserting the factorized cross-spectrum, the template-weighted variability power reduces to a quadratic form in the projections of the template onto each fluctuation shape,
\begin{align}
    V^{(i)}_\ell = \sum_{\alpha\beta} v^{(i)}_\alpha\, P_{\alpha\beta}\big(f^{(i)}_{\rm cld}\big)\, v^{(i)*}_\beta\,, \qquad v^{(i)}_\alpha \equiv \int {\rm d}E\, c^{(i)*}_\ell(E)\, u_\alpha\big(E;f^{(i)}_{\rm cld}\big)\,.
\end{align}
Because $\mathcal{W}^{\rm cld}_\ell$ is a total energy derivative, $\int dE\, c^{(i)}_\ell(E) = 0$, so only spectral structure across the band contributes. That is, a normalization fluctuation of a continuum that is flat in photon counts ($\bar{\Gamma} = 0$) is projected out exactly. Expanding $\langle d\dot{N}_{\rm cont}/dE \rangle_t$ about $\bar{E}_\ell$ to leading order in $\Delta_\ell/\bar{E}_\ell$, both continuum projections are set by the first moment of the template,
\begin{align}
    v^{(i)}_K \simeq -\bar{\Gamma}\, \bar{R}\, m^{(i)}_\ell\,, \qquad v^{(i)}_\Gamma \simeq -\left(1 - \bar{\Gamma} L\right) \bar{R}\, m^{(i)}_\ell\,, \qquad m^{(i)}_\ell \equiv \int {\rm d}E\, c^{(i)*}_\ell(E)\, \frac{E - \bar{E}_\ell}{\bar{E}_\ell}\,,
\end{align}
where $\bar{R} \equiv \langle d\dot{N}_{\rm cont}/dE \rangle_t|_{\bar{E}_\ell} = A_{\rm eff}\Phi_\ell/W_\ell$ and $L \equiv \ln(\bar{E}_\ell/E_p)$. The continuum contribution is therefore
\begin{align}
    V^{(i)}_{\ell,\,{\rm cont}} \simeq \bar{R}^2 \big|m^{(i)}_\ell\big|^2 \left[\bar{\Gamma}^2 P_K\left(f^{(i)}_{\rm cld}\right) + \left(1 - \bar{\Gamma}L\right)^2 P_\Gamma\left(f^{(i)}_{\rm cld}\right) + 2\bar{\Gamma}\left(1 - \bar{\Gamma}L\right) {\rm Re}\, P_{K\Gamma}\left(f^{(i)}_{\rm cld}\right)\right]\,,
\end{align}
the power spectral density of the continuum's local slope fluctuation, $\partial_E\, d\delta\dot{N}_{\rm cont}/dE|_{\bar{E}_\ell} = -(\bar{R}/\bar{E}_\ell)[\bar{\Gamma}\delta_K + (1 - \bar{\Gamma}L)\delta\Gamma]$. Integrating by parts, $m^{(i)}_\ell$ is proportional to the flux-weighted average of the modulation over the disc image, i.e., the centroid shift of the disc-integrated line. It is generically nonzero but can be suppressed by azimuthal cancellation of the modulation pattern, so slope fluctuations at $f^{(i)}_{\rm cld}$ cannot in general be filtered out. If $m^{(i)}_\ell$ vanishes, continuum fluctuations enter first through the second moment of the template, suppressed by a further factor of order $\Delta_\ell/\bar{E}_\ell$. For a template supported on an analysis band of width $B_\ell$ centred on $\bar{E}_\ell$, the Cauchy--Schwarz inequality yields $|m^{(i)}_\ell| \leq (\Delta_\ell B_\ell^3/12)^{1/2}/\bar{E}_\ell$, so that
\begin{align}
    \frac{V^{(i)}_{\ell,\,{\rm cont}}}{A_{\rm eff}\Phi_\ell} \lesssim \frac{A_{\rm eff}\Phi_\ell}{12}\,  \left(\frac{\Delta_\ell}{W_\ell}\right)^2 \left(\frac{\Delta_\ell}{\bar{E}_\ell}\right)^2\left(\frac{B_\ell}{\Delta_\ell}\right)^3 \left[\bar{\Gamma}^2 P_K\left(f^{(i)}_{\rm cld}\right) + \left(1 - \bar{\Gamma}L\right)^2 P_\Gamma\left(f^{(i)}_{\rm cld}\right) + 2\bar{\Gamma}\left(1 - \bar{\Gamma}L\right) {\rm Re}\, P_{K\Gamma}\left(f^{(i)}_{\rm cld}\right)\right]\!.\!
\end{align}
Unlike shot noise, the variability contribution grows with $A_{\rm eff}\Phi_\ell$ and caps the sensitivity for bright sources. It is nonetheless small in practice, since broadband X-ray binary variability falls steeply above its break frequency, far below the kHz template frequencies of interest (see \cref{tab:source_variabilities}). On the other hand, quasi-periodic power at $f^{(i)}_{\rm cld}$ would enter directly, although known QPOs still are negligible in power. The line projection, $v^{(i)}_\ell = \int {\rm d}E\, c^{(i)*}_\ell(E)\, u_\ell\big(E;f^{(i)}_{\rm cld}\big)$, enjoys no such suppression, since reverberation delays give the line fluctuation an energy-dependent phase. Nevertheless, the Cauchy--Schwarz inequality bounds it independently of that phase, $|v^{(i)}_\ell|^2\leq\int{\rm d}E\,|c^{(i)}_\ell|^2\int{\rm d}E\,|u_\ell|^2\lesssim(A_{\rm eff}\Phi_\ell)^2$ as $|u_\ell(E;f)|\leq\langle d\dot{N}_{{\rm line},\,\ell}/dE\rangle_t$ and the peak line count rate per unit energy is $\approx A_{\rm eff}\Phi_\ell/\Delta_\ell$. Hence, relative to the continuum bound $\big[V^{(i)}_{\ell,\,{\rm cont}}\big]_{\rm max}$, given by the right-hand side of the preceding inequality, the unmodulated line contribution satisfies
\begin{align}
        \frac{V^{(i)}_{\ell,\,{\rm line}}}{\left[V^{(i)}_{\ell,\,{\rm cont}}\right]_{\rm max}}\lesssim 12\left(\frac{W_\ell}{\Delta_\ell}\right)^2\left(\frac{\bar E_\ell}{\Delta_\ell}\right)^2\left(\frac{\Delta_\ell}{B_\ell}\right)^3\frac{P_{\ell\ell}\left(f^{(i)}_{\rm cld}\right)}{\bar\Gamma^2P_K\left(f^{(i)}_{\rm cld}\right)}\,,
\end{align}
neglecting the slope fluctuations. Line variability is inherited from similar processes as the continuum, so $P_{\ell\ell}\lesssim P_K$ in practice, and for the sources of \cref{fig:Flux_FOM} the line contribution is at most comparable to the continuum one, e.g., $\approx0.9$ times it for Cyg X-1 for $B = \Delta$. We thus neglect the variability in the main text. 

\begin{table*}[t]
    \centering
    \begin{tabular}{llcccccccc}
        \toprule
        Source & State & $\Phi\, [{\rm cm^{-2}\,s^{-1}}]$ & $W/\Delta$ & $\bar{E}/\Delta$ & $P_K \,[{\rm Hz^{-1}}]$ & $P_\Gamma$ & $V_{\rm cont}/\sigma^2_{\rm shot}$ & $|\epsilon|_{\rm shot}$ & $|\epsilon|_{\rm var}$ \\
        \midrule
        Cyg X-1 & Intermediate & $4.6\times10^{-3}$ & $0.07$ & $6.58$ & $1\times10^{-7}\,^{a}$ & $\lesssim P_K\,^{b}$ & $7\times10^{-8}$ & $0.026$ & $7\times10^{-6}$ \\
        \bottomrule
    \end{tabular}
    \caption{Estimated search parameters for Cyg X-1 projected for NewAthena/WFI ($A_{\rm eff} = 1390\,{\rm cm}^2)$ for $T_{\rm int} = 7\,{\rm days}$ with $T_{\rm coh} = 1\,{\rm ks}$, assuming that $\bar E = 6.4\,{\rm keV}$, and the same line flux $\Phi$, contrast $W/\Delta$, and accretion states as in \cref{fig:Flux_FOM}. We assume that ${\cal S}^{\rm cld} = 0.8$, ${\cal T} = 0.4$ and require ${\rm SNR}_{\rm inc} = 8$ in calculating the modulation thresholds $|\epsilon|_{\rm shot}$ and $|\epsilon|_{\rm var}$. $|\epsilon|_{\rm shot}$ includes Poisson noise alone, following \cref{eqn:money}, while $|\epsilon|_{\rm var}$ includes only continuum variability. The thresholds satisfy $|\epsilon|_{\rm var}=|\epsilon|_{\rm shot}(V_{\rm cont}/\sigma^2_{\rm shot})^{1/2}$ with $\sigma^2_{\rm shot}\equiv A_{\rm eff}\Phi(1+\Delta/W)$ and $V_{\rm cont}$ evaluated from the Cauchy--Schwarz bound on the template's first moment (\cref{app:SNR}) with the pivot energy at $\bar{E}$, $\bar{\Gamma}=1.7$, and an analysis band $B=\Delta$; for a wider band, $V_{\rm cont}/\sigma^2_{\rm shot}$ and $|\epsilon|_{\rm var}$ scale as $(B/\Delta)^3$ and $(B/\Delta)^{3/2}$, respectively. Power spectral densities are two-sided and evaluated at the template frequency $f_{\rm cld}\approx0.47\,{\rm kHz}$ for $M_\bullet=21.2\,M_\odot$ and $r_{\rm cld}=44\,r_g$. $^{a}$Extrapolated as $P\propto f^{-2.35}$ from the hard-state fractional rms of $2$--$3\%$ above $100\,{\rm Hz}$~\cite{Revnivtsev:2000qy}.
    $^{b}$Assumed.}
    \label{tab:source_variabilities}
\end{table*}

\section{Simulation Details}
\label{app:simulation_details}

In this appendix, we quantify the efficacy of applying a naive template search to realistic disc reflection spectra in order to recover a scalar cloud signature. Specifically, we utilize the general-relativistic magnetohydrodynamic (GRMHD) MAD and SANE $a_* = +15/16$ simulations of Ref.~\cite{Dhruv:2024igk} to produce mock reflection spectra and calculate the template-match factor ${\cal T}$ using simple templates from a geometrically minimal disc model. 

The appendix is organized as follows. In \cref{app:simulated_line_emission} we review the numerical procedure for producing spectra. In \cref{app:template_model} we describe the wedge models underlying the thick-disc templates. In \cref{app:mismatch}, we detail the template-match factor calculation using a bank of wedge-disc templates and simulated GRMHD spectra. In \cref{app:disc_variability}, we compute the disc-fluctuation background, ignoring photon counting noise (i.e.\ the noise floor coming from the disc itself). In \cref{app:corona_variability}, we introduce a toy model of corona variability and compute its noise floor within an idealized flat disc model.

\subsection{Simulated Spectra}\label{app:simulated_line_emission}
We produce time-dependent iron-line spectra from the density and velocity fields of the MAD and SANE simulations. We assume a black-hole mass $M_\bullet=10M_\odot$, dimensionless spin $a_*=+15/16$, and observer inclination of $45^\circ$. We express lengths and times in units of the gravitational radius and light crossing time, $r_g=GM_\bullet/c^2$ and $t_g=r_g/c$ respectively. Between simulation snapshots and lattice points, we linearly interpolate the density and velocity components. We place a constant, isotropic point source at $10\,r_g$ above the midplane along the black-hole spin axis, with rays following Kerr null geodesics. The geodesic ray trajectories are implemented using the Blacklight code from Ref.~\cite{White:2022paq}. 

We assume a frequency-independent optical depth
\begin{align}
    {\rm d}\tau=\sigma_T n_e d\ell_{\rm gas}\,,\qquad d\ell_{\rm gas} = (-u^\mu p_\mu)\,{\rm d}\lambda\,,
\end{align}
where $\sigma_T$ is the Thomson scattering cross-section, $n_e\approx 10^{18}\rho_{\rm code}\,{\rm cm}^{-3}$ the fiducial electron density, $p_\mu$ the ray four-momentum, and $\lambda$ the affine parameter along the ray so that $d\ell_{\rm gas}$ is the differential photon path length in the fluid frame. In the absence of the scalar, the atomic rest-frame emission from the disc is assumed to be monochromatic at $E_0 = 6.4\keV$.

\begin{figure}
    \centering
    \includegraphics[width=0.75\linewidth]{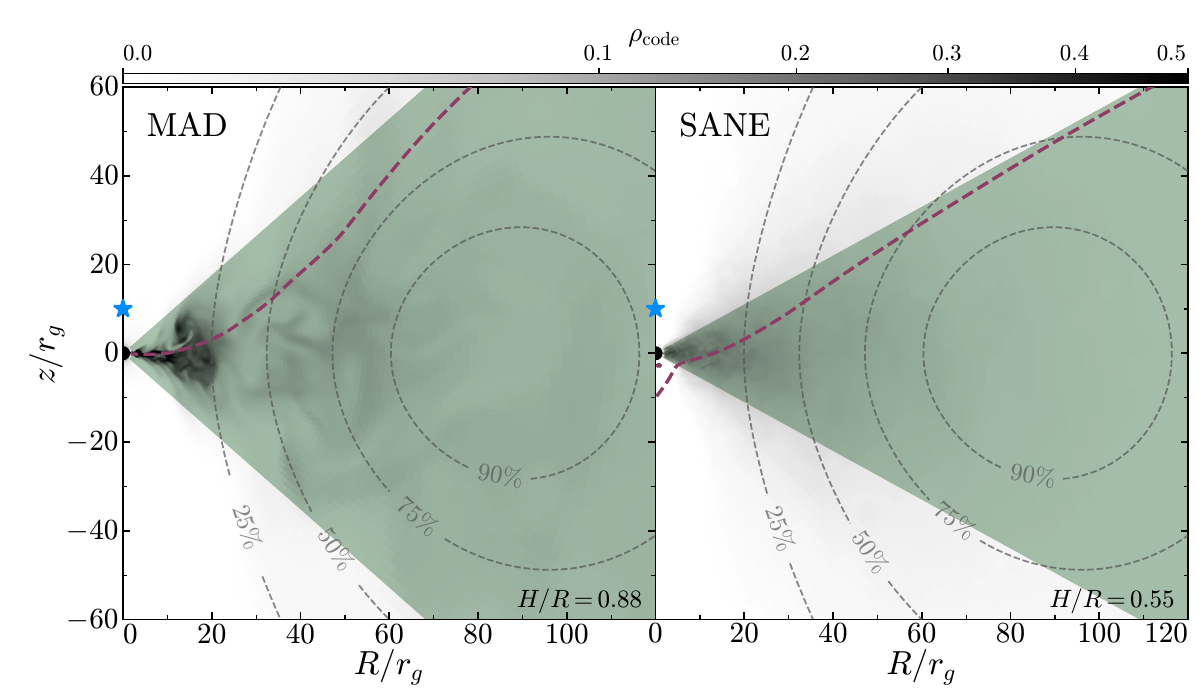}
    \caption{Slices of the MAD (left) and SANE (right) discs. The greyscale shows the instantaneous gas density at $t = 27000 t_g$. The simulated gas uses $n_e=10^{18}\rho_{\rm code}\,\mathrm{cm}^{-3}$ with $M_\bullet=10M_\odot$. Purple dashed curves mark $\langle\tau_{\rm in}\rangle_t=1$, indicating the characteristic penetration depth of coronal photons, with the optical depth averaged over the available simulated duration $21100\leq t/t_g\leq29400$. Blue stars mark the point corona at $z=10r_g$. Grey dashed contours show the time-averaged squared field of the $211$ scalar cloud with $\alpha=0.15$, at the labelled percentages of its global maximum. The green wedges show the best-matching simple templates of the disc geometry, scanned over height and density as well as the scalar mass and phase, selected by maximizing the average $\mathcal{T}$ over the full simulated duration at an inclination of $i=45^\circ$. The best match is an optically thick wedge with $H/R=0.88$ (MAD) and $0.55$ (SANE), whose reflection comes from a thin surface layer. The corresponding overlaps are $\mathcal{T}=0.223$ (MAD) and $0.535$ (SANE).}    
    \label{fig:disc_slice}
\end{figure}

We note that the fiducial electron density in this appendix is substantially below the standard fiducial values quoted when estimating backreaction onto the scalar cloud in Eq.~\eqref{eq:disc_frequency_shift}. This difference is a consequence of the thick-disc simulations: for the standard fiducial electron number densities, the vertical extent of the reflecting surface either forms a narrow cone encircling the corona (SANE) or completely smothers it (MAD). We show a vertical half-plane slice of each simulation in Fig.~\ref{fig:disc_slice}. We emphasize that neither case is representative of a thin accretion disc search, where most of the reflection takes place in the mid-plane. Hence, to standardize our reflections to a thin disc,  we take the fiducial value quoted above. 

Along a ray that has traversed an optical depth $\tau_{\rm in}$, the local photon number density $n_\gamma$ is 
\begin{align}
    n_\gamma=\frac{g_{\rm c}Q_{\rm c}}{4\pi c|\mathcal J|}(-u^\mu p_{{\rm in},\mu}){\rm e}^{-\tau_{\rm in}}\,,
\end{align}
where $Q_{\rm c}$ is the photon emission rate in the corona frame (expressed per unit proper time), $g_{\rm c} = \sqrt{-g_{tt}}$ the gravitational time-dilation factor at the corona, and $p_{\rm in}$ the incoming photon momenta. The ray-bundle Jacobian $\mathcal J=\det(\mathbf p_{\rm in},\partial_{\cos\theta_c}\mathbf x,\partial_{\varphi_c}\mathbf x)$ is in Cartesian Kerr–Schild coordinates, with $(\theta_c,\,\varphi_c)$ the emission zenith and azimuth angles, accounting for the spreading or focusing of neighboring rays through Liouville's theorem. In Minkowski spacetime, the local photon number density is $n_\gamma = [Q_{\rm c}/(4\pi r_{\rm c}^2 c)]{\rm e}^{-\tau_{\rm in}}$, with $r_{\rm c}$ the corona spherical radial coordinate.

To form the image, rays are also emitted from the observer. The number of observer- and corona-emitted rays that meet then determine the flux that reaches the camera. Each observer-emitted ray is broken down into a number of segments, labelled by the index $j$. Each segment of the ray intersects some portion of the emitting volume, and the total fluorescent emission produced by the illuminated gas along that segment is then accumulated, including retarded time delays. For ray segment $j$, the received photon number flux per unit camera area is
\begin{align}
    \frac{dW_j}{dA}= \frac{c}{4\pi} g_j^3Yn_{\gamma,j}{\rm e}^{-\tau_{{\rm fore},j}}\left(1 - {\rm e}^{-\Delta\tau_j}\right)\,,
\end{align}
where $Y = 0.34$ is the fluorescence yield of iron K$\alpha$ (with the remaining $0.66$ lost to radiationless Auger electron emission). Here, $\tau_{{\rm fore},j}$ is the accumulated optical depth between the camera and segment $j$'s near boundary, and $\Delta\tau_j$ is the optical depth across segment $j$ along the observer ray from $j$'s near boundary to the emission point. The energy of the observed photon is 
\begin{align}
    E_{\rm obs} = g_j \bar E\left[1 + \frac{\phi^2(\bm x_j,t_j)}{\Lambda^2}\right],\quad g_j = \frac{p_{{\rm out},t}}{p_{{\rm out},\mu}u_j^\mu}\,,
\end{align}
with $g_j$ the Doppler and GR energy redshifts of segment $j$.

\begin{figure}
    \centering
    \includegraphics[width=0.75\linewidth]{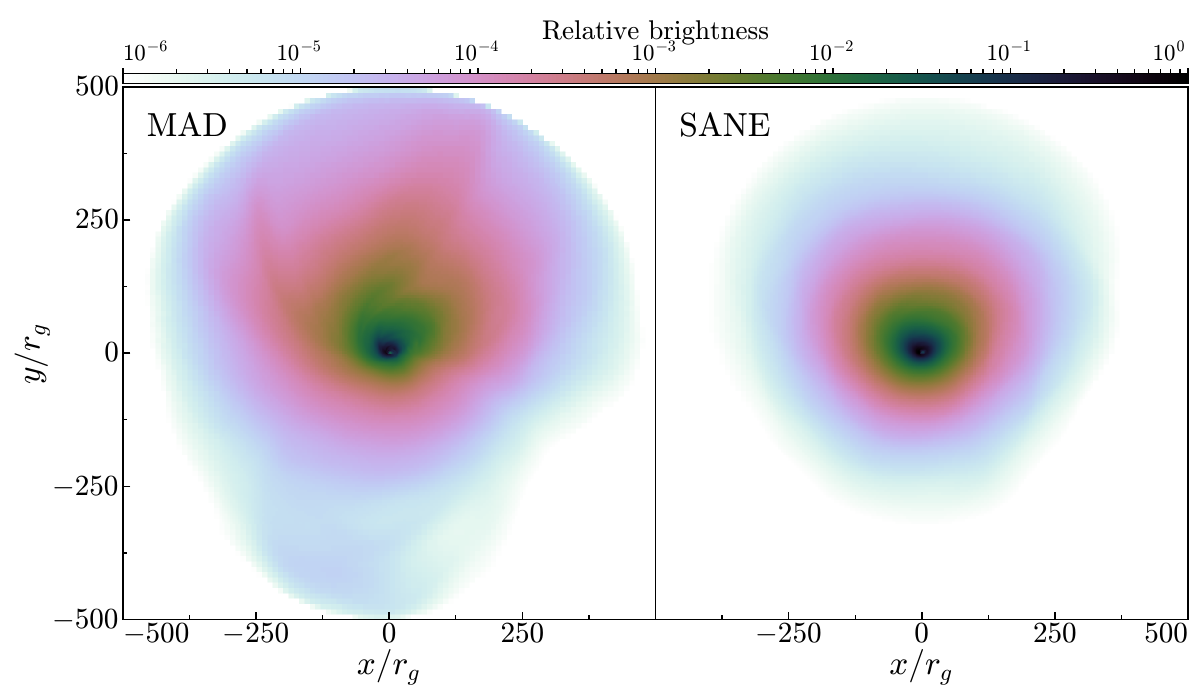}
    \caption{Iron-line images of MAD (left) and SANE (right) at $t_{\rm obs}=27000t_g$, with inclination $i=45^\circ$ and corona height $10r_g$, produced via the procedure described in \cref{app:simulated_line_emission}. Colors show the energy-integrated line-photon brightness normalized to the brightest pixel across both images. MAD's larger apparent extent reflects brighter fluorescence from denser extended gas relative to SANE. The lower MAD lobe is from illuminated outflowing gas below the disc. Both calculations truncate emission at $r=500r_g$.}
    \label{fig:disc_image}
\end{figure}

We sum $dW_j/dA$ over all observer-emitted ray segments to obtain the total flux within a given pixel, and convolve the observed energy spectrum with a Gaussian of standard deviation $65\,\mathrm{eV}$ to simulate the finite resolution of New Athena (see Table~\ref{tab:xray_detector_capabilities}). Spectra are stored in $25$ eV bins over $[0.3, 16]$  keV and computed every $5t_g$ within the interval $[21100, 29400]t_g$. We note that the duration of the simulations is short compared to the cloud coherence time; that is, the cloud signal is coherent. We illustrate the resulting images in \cref{fig:disc_image}.

To construct the templates for both GRMHD disc spectra, we shift the local iron-line energy by $E_0[\phi^2-\langle\phi^2\rangle_t]/\Lambda^2$, and propagate this emission to the observer. We then compare the resulting photon count spectrum $d\dot{N}_{\rm obs}/dE$ with the scalar-free spectrum of the same disc. Subtracting the scalar-free spectrum and dividing by $\epsilon = (\phi_{\max}/\Lambda)^2/2$ yields the oscillatory response per unit coupling in the limit $\epsilon\to 0$. This procedure determines the mock signal template $w^{\rm cld}$.

\begin{figure*}
    \centering
    \includegraphics[width=\linewidth]{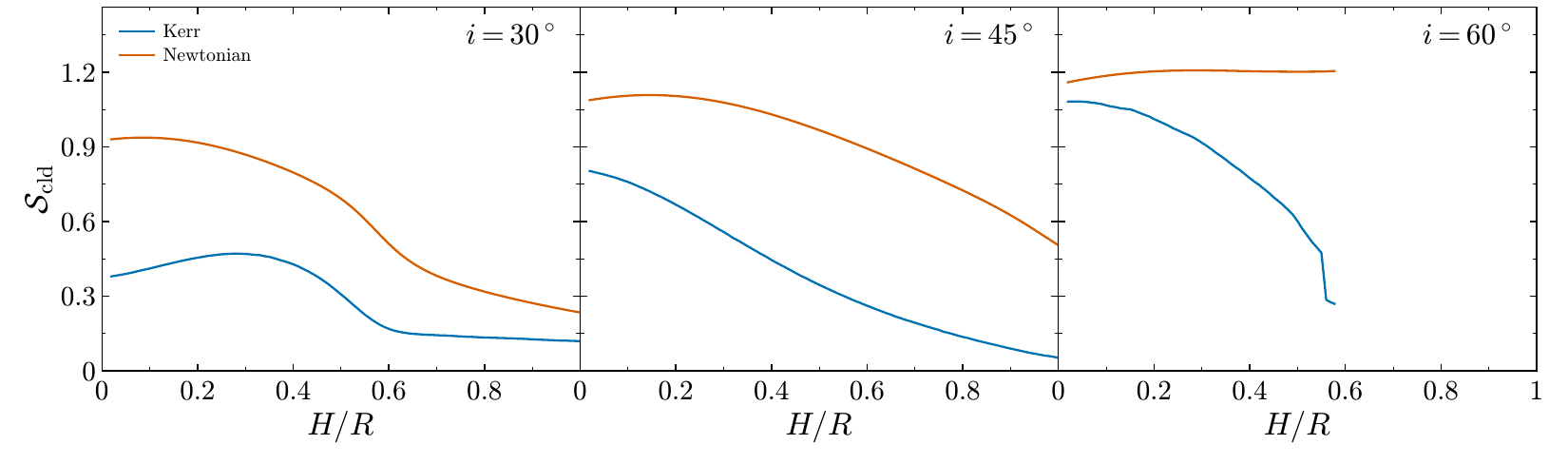}
    \caption{The geometric factor $\mathcal{S}_{\rm cld}$ 
    for opaque discs of constant $H/R$, viewed at $i=30^\circ,45^\circ,60^\circ$. Blue curves use Kerr geodesics and orbital motion with disc material satisfying $\Omega t_g=[(r/r_g)^{3/2}+a_*]^{-1}$. Orange curves use straight photon paths and Newtonian orbital motion, $\Omega t_g=(r/r_g)^{-3/2}$. Both calculations otherwise fully incorporate special relativistic effects, i.e. Doppler shifts and beaming, aberration, and light-travel delays. In each case, the scalar cloud is $211$ with $\alpha=0.15$, the corona is a fixed point source at $10r_g$, and disc inner boundary is the prograde ISCO for $a_*=+15/16$. In calculating ${\cal S}_{\rm cld}$,  each point on each curve takes its own line flux and FWHM. The $30^\circ$ turnover reflects interference between the signal emitted from different parts of the disc. Both $60^\circ$ curves stop at $H/R=\cot60^\circ\simeq0.58$, where the disc itself begins to block the signal.}
    \label{fig:height_interference}
\end{figure*}

\subsection{Template Model Bank}
\label{app:template_model}

We now assemble a set of bank templates from a coherent cloud signal. Specifically, we produce reflection spectra from a minimal geometrically-thick disc model consisting of a volume of constant proper electron density occupying $|z|\leq hR$, where the aspect ratio $h\equiv H/R$ is constant, $R = \sqrt{r^2-z^2}$, and $r$ is the Kerr radial coordinate. The disc extends from the prograde innermost stable circular orbit (ISCO). We test two models of disc material motion; in the Kerr-inspired case, the disc material moves circularly around the black hole spin axis with $\Omega(a_*) t_g=[(r/r_g)^{3/2}+a_*]^{-1}$ while in the Newtonian case the black hole does not spin, $\Omega(a_* = 0)$. We impose this rotation also away from the equator. The templates use the same corona and opacity model as the GRMHD disc spectra above.

Note that in the optically-thick disc limit, reflection comes from a geometrically thin surface layer, but photons are still attenuated while traversing the gas. Assuming equal incoming and outgoing gray opacities, integrating through this layer gives the angular weight $\cos\theta_{\rm in}/(\cos\theta_{\rm in}+\cos\theta_{\rm out})$, where the incidence and escape angles are measured relative to the local surface normal in the gas frame.

\subsection{Template Mismatch}
\label{app:mismatch}

Given the mock signal $w^{\rm cld}$ from App.~\ref{app:simulated_line_emission} and the template bank from App.~\ref{app:template_model}, the coherent template-match factor ${\cal T}$ from App.~\ref{app:coherent_SNR} is
\begin{align}
    \mathcal T&= \max_i\frac{|\langle w^{\rm cld},w^{(i)}\rangle|}{||w^{\rm cld}||\,||w^{(i)}||}\,.
\end{align}
The inner product is defined by $\langle a,b\rangle\equiv\int dE\,\langle a(E,t)b(E,t)\rangle_t$, with $\langle\cdot\rangle_t$ denoting a time average over one cloud rotation period. For profiles with multiple peaks, we use the outermost crossings of half the peaks' global maximum. With this procedure, we find ${\cal T} \approx 0.22$ and $0.54$ for MAD and SANE respectively, after maximizing the overlap with the Kerr-wedge template bank parameters, including the aspect ratio, electron density, scalar phase, and $\alpha$.

We recall from App.~\ref{app:simulated_line_emission} that the GRMHD-simulation discs do not capture thin-disc phenomenology. Hence, we also estimate the geometric factor ${\cal S}^{\rm cld}$ using the disc bank templates
\begin{align}
    \mathcal S^{\rm cld}&= \frac{\sqrt{2}\Delta^{3/2}}{\Phi E_0 ||w||}\left|\left\langle w,\frac{d^2\dot N_{\rm obs}}{d\epsilon\,dE}\right\rangle\right|\,,
\end{align}
where $w$ here represents one of the disc templates. Here $d\dot{N}_{\rm obs}/dE$ denotes the photon count rate spectrum constructed with the local mean scalar shift removed as described above, and the $\epsilon$-derivative is evaluated at $\epsilon=0$. 
We illustrate ${\cal S}^{\rm cld}$ scanned over inclination and aspect ratio in \cref{fig:height_interference}. Taking $45^\circ$ and the thin disc Kerr limit, we find that ${\cal S}^{\rm cld} \sim 0.8$ is a reasonable benchmark. Nevertheless, thin-disc GRMHD simulations are required to determine this numerical factor with greater precision.

\subsection{Disc Variability}
\label{app:disc_variability}

We now examine the contribution of disc variability in the mock simulations to our search pipeline. In particular, we integrate the GRMHD-simulated iron line time series (with no cloud) against the scalar templates defined in App.~\ref{app:template_model}. The simulation duration is approximately $0.5$ seconds for a $M_\bullet = 10M_{\odot}$ black hole and the ray tracing lasts only $0.4$ seconds to allow for ray initialization; both timescales are much shorter than the coherence time of the scalar field. The total number of scalar oscillations within the simulated duration is $395$ cycles of the observable (or about half as many scalar periods, owing to the quadratic coupling) so this inferred noise floor is larger than is realistic. 

Integrating against the toy disc template bank and maximizing the inferred signal amplitude over the bank parameters (e.g. the aspect ratio, electron density, scalar phase, and $\alpha$) we nevertheless find that the intrinsic disc variability corresponds to inferred scalar fluctuation on the order of $|\epsilon|\sim 2.11\times10^{-4}$ and $6.62\times 10^{-5}$ for MAD and SANE respectively, much below the estimated photon counting statistics noise floor of \cref{eqn:money}. This result is also consistent with estimations from direct observations of Cygnus X-1 shown in Table.~\ref{tab:source_variabilities}.

In order to test the recovery of the scalar signal from the noisy disc environment, we introduce a scalar signal to the GRMHD disc spectra. We scan the scalar's peak amplitude, and find that, for $\epsilon$ larger than $5.2\times 10^{-3}$ (MAD) and $5.8\times 10^{-4}$ (SANE), maximizing over the template bank correctly picks out the true scalar frequency within the resolution of the scan (about $0.25\%$). At these thresholds, the phase of the signal is recovered to $36\%$ (MAD) and $6.3\%$ (SANE). 

To test whether a longer observation reduces the disc's ability to mimic a scalar signal, we compare the RMS fitted amplitude from eight separate $1000t_g$ intervals with a single fit to the full $8300t_g$ observation. Each short interval has its own fitted phase, while the full fit has one coherent phase. We find a factor on the order of 3 or 4 reduction in the inferred amplitude, consistent with the anticipated $\sqrt{N_{\rm coh}}$ scaling.

\subsection{Corona Variability}
\label{app:corona_variability}

Finally, we isolate the impact of corona variability on our search. We illuminate an idealized optically-thick and perfectly-thin disc, as in the template $H/R\to 0$ limit of the models above, with a point corona whose position and luminosity can vary. We evolve the rays emitted by the corona in the Kerr background. 

We take the luminosity fluctuations to have order-unity fractional RMS and an approximately flat power spectral density, with a high-frequency cutoff at $f_{\rm cut}=t_g^{-1}$, set by the black hole's light-crossing time. We also allow the corona position to fluctuate independently of the luminosity about a mean of $10r_g$ above the plane of the disc, with an RMS amplitude along the cardinal directions of approximately $3r_g$ and values confined to $[5,15]r_g$ in the vertical and $[-5,5]r_g$ in the horizontal directions. Its power spectral density is also approximately flat, with the same high-frequency cutoff at $f_{\rm cut}=t_g^{-1}$.

We perform three tests: luminosity variability, position variability, and simultaneous variability of both. In each case, we generate iron-line spectra with and without a coherent $211$ scalar cloud at $\alpha=0.15$, working to first order in $\epsilon$. We search for these spectra using thin, optically-thick disc templates with a steady corona whose height is part of the template bank. The template bank also includes $\alpha\in[0.14,0.16]$ and the scalar phase. 

Integrating for $8300 t_g$ for comparison with the disc fluctuations in the previous section, the scalar-free spectra produce apparent template amplitudes up to approximately $(2.6,2.6,5.2)\times10^{-4}$ when varying luminosity, position, or both simultaneously. Injected amplitudes $\epsilon\gtrsim(2.6,2.2,4.0)\times10^{-4}$ suffice to recover the true frequency within one Fourier bin ($\simeq0.25\%$) across all tested histories and injected phases. At the amplitude $\epsilon = 5\times 10^{-4}$, the phase errors are approximately $(4.0\%,1.8\%,5.7\%)$. As with the disc fluctuations, the noise from corona variability is suppressed by $1/\sqrt{N_{\rm coh}}$.

\section{Superradiant Cloud Dynamics}\label{app:level_changing}
In this appendix, we solve for the dynamics of a self-interacting scalar boson that quadratically couples to an accretion disc in a Kerr background. In the absence of the accretion disc, and for $\alpha\lesssim 0.15$~\cite{Baryakhtar:2020gao,Witte:2024drg,Cannizzaro:2026qgf}, a self-interacting superradiant scalar cloud can enter a quasi-equilibrium dominated by the $211$ and $322$ levels, as in Ref.~\cite{Baryakhtar:2020gao}. We first briefly review this result, and then go beyond it to include the astrophysical disc.

To this end, we expand the scalar into its dominant harmonic modes, $\phi({\bm x}, t) = \left[\Phi({\bm x}, t) {\rm e}^{-{\rm i}m_\phi t} + \Phi^*({\bm x}, t) {\rm e}^{{\rm i}m_\phi t}\right]/\sqrt{2m_\phi}$. At leading nonrelativistic order, the relativistic Klein-Gordon wave equation in a Kerr background is reduced to a Schrödinger-like equation for the scalar boson cloud amplitude
\begin{align}\label{eqn:non-relativistic_EOM}
    {\rm i}\partial_t\Phi(\bm x,t) = \left[-\frac{\nabla^2}{2 m_\phi} - \frac{\alpha}{r} + \frac{m_e n_e(\bm x,t)}{m_\phi \Lambda^2} + \frac{\lambda_\phi}{8m_\phi^2}|\Phi(\bm x,t)|^2\right]\Phi(\bm x,t)\,,
\end{align}
where $\nabla^2$ is the Laplacian in the Kerr metric.

We factor the bound component of the nonrelativistic amplitude, $\Phi = \Phi_{\rm bound} + \Phi_{\rm unbound}$, in time and space, 
\begin{align}
    \Phi_{\rm bound}(\bm x,t) = A_i(t)\psi_i(\bm x)\,,
\end{align}
with $\psi_i$ the hydrogenic eigenfunctions and the subscript $i$ compactly denotes the standard eigenfunction labels $\{n, \ell, m\}$. We implicitly sum over repeated indices that appear only on one side of an equation unless otherwise specified. The hydrogenic eigenfunctions are orthonormal, 
\begin{align}
    \int{\rm d}^3x\,\psi_i^*\psi_j = \delta_{ij}\,.
\end{align}
We retain hydrogenic wavefunctions while including Kerr corrections to the real bound-state energies, $E_{i,\rm kerr}\equiv{\rm Re}\,\omega_i^{\rm Kerr} - m_\phi$, where the subtraction by $m_\phi$ is performed as $\omega_i^{\rm Kerr}$ are the energy eigenvalues of the free relativistic Klein-Gordon equation in a Kerr background. The signed occupation growth rates, $\Gamma_{{\rm SR},i}\equiv 2\,{\rm Im}\,\omega_i^{\rm Kerr}$, enter the rate equations, \cref{eqn:rates}, directly, and set the widths of the omitted levels in \cref{sec:mode_loss}. The mode equations for the bound component, neglecting the unbound component, are obtained by projecting \cref{eqn:non-relativistic_EOM} onto the hydrogenic basis,
\begin{align}\label{eqn:mode_equations}
    {\rm i}\dot A_{i}(t) = E_{i,\rm kerr} A_i(t) +  [V_{ij}^{(0)} + \delta V_{ij}(t)]A_j(t) + \frac{\lambda_\phi}{8 m_\phi^2}\left[\int{\rm d}^3 x\,\psi_i^*({\bm x})\psi_j^*({\bm x})\psi_k({\bm x})\psi_l({\bm x})\right]A_j^*(t) A_k(t) A_l(t)\,,
\end{align}
where we have decomposed the electron density into a constant component and a piece with zero temporal mean, $n_e(\bm x,t) = n_e^{(0)}(\bm x) + \delta n_e(\bm x,t)\,,$
and correspondingly defined
\begin{align}
    V_{ij}^{(0)} = \frac{m_e}{m_\phi\Lambda^2}\int{\rm d}^3 x\,\psi_i^*(\bm x)\psi_j(\bm x) n_e^{(0)}(\bm x)\,,\qquad\delta V_{ij}(t) = \frac{m_e}{m_\phi\Lambda^2}\int{\rm d}^3 x\,\psi_i^*(\bm x)\psi_j(\bm x) \delta n_e(\bm x,t)\,.
\end{align}
We treat the unbound amplitudes, together with the bound levels we do not evolve explicitly, in \cref{sec:mode_loss}. We now define the complex occupation matrix
\begin{align}
    N_{ij}(t) \equiv \langle A_i(t) A_j^*(t)\rangle\,,\qquad N_{i}(t)\equiv N_{ii}(t)\,,
\end{align}
where angle brackets here indicate an ensemble average relevant for the electron density fluctuations. Note that often the off-diagonal elements $\langle A_i A_j^*\rangle$ may be dropped when phase coherence does not play a significant role in the dynamics of the relevant modes, as we assume below.

The rate equations that we derive in this section assume the following form:
\begin{align}\label{eqn:rates}
    \dot N_{i} &= \left\{\Gamma_{{\rm SR},i} - \Gamma_{i\times{\rm disc}}^{\rm BH}-\Gamma_{i\times{\rm disc}}^\infty\right\}N_{i}+\sum_{p\leq q,r}(\delta_{ir} - \delta_{iq} - \delta_{ip})(\Gamma_{p\times q}^{r\times{\rm BH}} + \Gamma_{p\times q}^{r\times\infty})N_p N_q N_r+\sum_{j\neq i}\Gamma_{i\times{\rm disc}}^{j}(N_j - N_i)\,.
\end{align}
We summarize the self-interaction rates in \cref{app:self_interactions}, disc-mediated bound-bound mixing in \cref{sec:mode_mix}, and bound-unbound losses in \cref{sec:mode_loss}. We evaluate all disc-mediated rates with Fermi's golden rule (\cref{sec:golden_rule}), so that they take the form $\Gamma\sim|v|^2P$, parameterized by the matrix element $v$ and the disc spectral density $P$. For horizon absorption the rate also has a flux form, the horizon area times the number flux of the ingoing waves (\cref{para:mode_absorption}). In practice, the GRMHD simulations we have access to do not run long enough to resolve the fluctuations on timescales relevant to the most dangerous processes that might disrupt the cloud. In \cref{app:parametric}, we perform a parametric estimate under minimal assumptions about the statistics of the disc fluctuations on longer timescales.

\subsection{Self-Interactions}\label{app:self_interactions}

The self-interactions of the cloud are described by the coupled set of equations,
\begin{align}\label{eqn:mode_equations_SI}
    {\rm i}\dot A_{i} = E_{i,\rm kerr} A_i + \frac{\lambda_\phi}{8 m_\phi^2}\left[\int{\rm d}^3 x\,\psi_i^*\psi_j^*\psi_k\psi_l\right]A_j^* A_k A_l\,.
\end{align}
Two bound states generically combine to produce a third bound state and either a free mode that propagates away from the black hole, or a mode that falls into the horizon. These contribute terms to the rate equations of the form
\begin{align}
    \dot N_i \supset  \sum_{p\leq q,r}(\delta_{ir} - \delta_{iq} - \delta_{ip})(\Gamma_{p\times q}^{r\times{\rm BH}} + \Gamma_{p\times q}^{r\times\infty})N_p N_q N_r\,.
\end{align}
The sum counts each incoming pair $p,q$ once; the factors in parentheses count the particles created or destroyed in each level. Absorption and radiation rates are contained in the GitHub Ref.~\cite{Witte:2026AxionSR,Cannizzaro:2026qgf}. We integrate out modes whose populations remain small, which typically consists of the non-superradiant modes. In principle, a superradiant mode may resonantly transfer quanta to a non-superradiant mode, thus building up its population and requiring us to keep it explicitly in the set of rate equations, though we typically expect depletion processes, either by vacuum absorption from the black hole or interactions with the disc, to win out against the influx from the superradiant modes, as is indeed the case for the $211\leftrightarrow21{-}1$ resonance we explore below.

\begin{table}
\centering
\setlength{\tabcolsep}{12pt}
\begin{tabular}{ccccccc}
\toprule
& & \multicolumn{5}{c}{$\Gamma_{{\rm SR},n\ell m}{\rm Hz}^{-1}$} \\
\cmidrule(lr){3-7}
$n$ & $\ell$ & \multicolumn{1}{c}{$m=-2$} & \multicolumn{1}{c}{$m=-1$} & \multicolumn{1}{c}{$m=0$} & \multicolumn{1}{c}{$m=1$} & \multicolumn{1}{c}{$m=2$} \\
\midrule
$1$ & $0$ & \multicolumn{1}{c}{} & \multicolumn{1}{c}{} & $-11.3$ & \multicolumn{1}{c}{} & \multicolumn{1}{c}{} \\
\addlinespace[4pt]
\multirow{2}{*}{$2$} & $0$ & \multicolumn{1}{c}{} & \multicolumn{1}{c}{} & $-1.37$ & \multicolumn{1}{c}{} & \multicolumn{1}{c}{} \\
 & $1$ & \multicolumn{1}{c}{} & $-3.09\times10^{-4}$ & $-4.39\times10^{-6}$ & $+7.47\times10^{-6}$ & \multicolumn{1}{c}{} \\
\addlinespace[4pt]
\multirow{3}{*}{$3$} & $0$ & \multicolumn{1}{c}{} & \multicolumn{1}{c}{} & $-0.388$ & \multicolumn{1}{c}{} & \multicolumn{1}{c}{} \\
 & $1$ & \multicolumn{1}{c}{} & $-1.10\times10^{-4}$ & $-1.57\times10^{-6}$ & $+2.65\times10^{-6}$ & \multicolumn{1}{c}{} \\
 & $2$ & $-8.34\times10^{-10}$ & $-4.98\times10^{-11}$ & $-4.25\times10^{-14}$ & $+3.60\times10^{-13}$ & $+2.79\times10^{-11}$ \\
\bottomrule
\end{tabular}
\caption{Vacuum Kerr occupation growth and absorption rates for $\alpha=0.15$, $a_*=0.998$, and $M_\bullet=10M_\odot$ (see e.g. Ref.~\cite{Dolan:2007mj}). Positive entries denote superradiant growth and negative entries absorption. At fixed $\alpha,a_*$, the rates scale as $M_\bullet^{-1}$.}
\label{tbl:SR-rates}
\end{table}

\subsection{Disc Noise}
Consider the disc-only equation,
\begin{align}\label{eqn:mode_equations_DF}
    {\rm i}\dot A_{i}(t) = E_{i,\rm kerr} A_i(t) +  [V_{ij}^{(0)} + \delta V_{ij}(t)]A_j(t)\,.
\end{align}
When the static disc perturbation is weak, its principal effect is to shift the frequency of the bound states
\begin{align}
    E_i = E_{i,\rm kerr} + V_{ii}^{(0)}\,.
\end{align}
By weak, we mean that the static energy matrix $E_{i, {\rm kerr}} \delta_{ij} + V_{ij}^{(0)}$ is nearly diagonal. Hence, the unperturbed level splittings are larger than the corresponding off-diagonal shift,
\begin{align}\label{eqn:splitting}
    |V_{ij}^{(0)}|\ll |E_{i,\rm kerr} - E_{j,\rm kerr}|\,,\qquad\text{for all }i\neq j\,.
\end{align}

In principle, the static disc perturbation $V_{ij}^{(0)}$ mixes superradiant and non-superradiant modes, potentially shutting off superradiant growth and even destroying the cloud. Moreover, since the superradiant growth rate is itself small, even weak mixing suffices. We now determine when this situation is avoided.

\begin{table*}
\centering
\setlength{\tabcolsep}{15pt}
\begin{tabular}{lrrr}
\toprule
Pair $i,j$& \eqref{eqn:splitting}/Hz&\eqref{eqn:damping}/Hz& $V_{ij}^{(0)}$\\
\midrule
$211,311$ & $4.88\times 10^{+0}$ & --- &$1.49\times 10^{-4}$\\
$211,100$ & $3.34\times 10^{+1}$ & $2.75\times 10^{-2}$ &$0$\\
$211,200$ & $1.01\times 10^{+0}$ & $2.85\times10^{-3}$ &$0$\\
$211,210$ & $2.09\times 10^{-2}$ & $1.66\times 10^{-2}$ &$0$\\
$211,21{-}1$ & $4.45\times 10^{-2}$ & $6.83\times10^{-3}$ &$0$\\
$322,300$ & $3.42\times 10^{-1}$ & $3.33\times10^{-6}$ &$0$\\
$322,31{-}1$ & $5.87\times 10^{-2}$ & $2.96\times10^{-5}$ &$0$\\
$322,320$ & $2.32\times 10^{-3}$ & $2.32\times10^{-3}$ &$0$\\
$322,32{-}2$ & $4.75\times 10^{-3}$ & $8.55\times10^{-4}$ &$0$\\
\bottomrule
\end{tabular}
\caption{Bounds from \cref{eqn:splitting,eqn:damping} in Hz for $\alpha=0.15$, $a_*=0.998$, and $M_\bullet=10M_\odot$ and $V_{ij}^{(0)}$ for $\Lambda = 2.4\times 10^{11}\,{\rm GeV}$. The quantity $|V^{(0)}_{ij}|$ should be much smaller than both entries. The \cref{eqn:damping} column uses the full finite-width expression underlying that equation (see the footnote referenced above \cref{eqn:damping}), since its two limiting forms do not apply to every listed pair (e.g.\ 322,320). The dash indicates that \cref{eqn:damping} does not apply to $211,311$ because both modes are superradiant. The final column is $V_{ij}^{(0)}$ for the Shakura-Sunyaev disc described in \cref{app:parametric}---all rows with different azimuthal quantum numbers vanish by symmetry. The entries use the vacuum Kerr eigenvalues of the Klein Gordan equation. All entries in the \cref{eqn:splitting,eqn:damping} columns scale as $M_\bullet^{-1}$ at fixed $\alpha,a_*$.}
\label{tbl:mixing_limit}
\end{table*}

If the disc is axisymmetric on average, only equal-$m$ modes can mix. Axisymmetry then forbids coupling to $m\leq0$ from a positive-$m$ cloud, though it does not forbid coupling to absorbed modes with the same $m$. Hence, for a superradiant level $i$ mixing with an absorbed level $j$ in the regime $|\Gamma_{{\rm SR},j}|\gg\Gamma_{{\rm SR},i}$, the induced damping is negligible provided.\footnote{For weak mixing, the two-level eigenfrequency shift is $\delta\omega_i=|V_{ij}^{(0)}|^2/[E_i-E_j+{\rm i}(\Gamma_{{\rm SR},i}-\Gamma_{{\rm SR},j})/2]$. Requiring $|2\,{\rm Im}\,\delta\omega_i|\ll\Gamma_{{\rm SR},i}$ gives these limits.}
\begin{align}\label{eqn:damping}
    |V_{ij}^{(0)}|\ll\begin{cases}
    \frac{1}{2}\sqrt{\Gamma_{{\rm SR},i}|\Gamma_{{\rm SR},j}|}& |E_i-E_j|\ll|\Gamma_{{\rm SR},j}|/2\,,\\
    |E_i - E_j|\sqrt{\frac{\Gamma_{{\rm SR},i}}{|\Gamma_{{\rm SR},j}|}}& |E_i-E_j|\gg|\Gamma_{{\rm SR},j}|/2\,.
    \end{cases}
\end{align}
The well-separated limit also follows from Eq.~(I4) of Ref.~\cite{Baryakhtar:2020gao}.
We provide a table of the signed, vacuum superradiance rates \cref{tbl:SR-rates} for all states with principle number $n \leq 3$ for ease of reference.
In practice, \cref{eqn:damping} is always more constraining than \cref{eqn:splitting}, as illustrated by \cref{tbl:mixing_limit}. 

Having accounted for the static shifts, we now turn to the dynamic fluctuations, which drive every disc-mediated transition. We project the disc fluctuations onto a spatial basis. Specifically, we use a complete basis of real radial functions $D_p(r)$ and spherical harmonics $Y_{LM}(\theta,\varphi)$. We reserve uppercase angular wavenumbers $L,M$ for the disc and lowercase angular wavenumbers $l,m$ for the cloud response. The radial basis functions are left unspecified, except that they vanish outside the disc's radial domain. Together, they obey the orthonormality conditions
\begin{align}
    \int{\rm d}r\,r^2D_p(r)D_q(r)=\delta_{pq}\,,\qquad
    \int{\rm d}\Omega\,Y_{LM}^*Y_{L'M'}=\delta_{LL'}\delta_{MM'}\,.
\end{align}
We use $A = (p, L, M)$ to label a disc mode and write
\begin{align}
    \delta n_e(\bm x,t)&\equiv\sum_A D_p(r)Y_{LM}(\theta,\varphi)\xi_A(t)\,,\qquad\xi_A(t)=\int{\rm d}r\,r^2D_p(r)\int{\rm d}\Omega\,Y_{LM}^*(\theta, \varphi)\delta n_e(\bm x,t)\,.
\end{align}
We use Fourier conventions \( \tilde\xi_A(f) \equiv \int {\rm d} t\,{\rm e}^{2\pi{\rm i}ft} \xi_A(t)\,,\ \xi_A(t) \equiv \int {\rm d} f {\rm e}^{-2\pi{\rm i} f t}\tilde \xi_A(f)\), and define the power spectra of the stationary fluctuations
\begin{align}
    C_{AB}(f)&\equiv\int_{-\infty}^\infty{\rm d}t' \, {\rm e}^{2\pi {\rm i}ft'}\langle\xi_A(t + t')\xi_B^*(t)\rangle\,,\quad \langle\tilde\xi_A(f)\tilde\xi_B^*(f')\rangle = \delta(f-f') C_{AB}(f)\,.
\end{align}
Spatial orthogonality does not require the cross-spectra $C_{AB}(f)$ to be diagonal, and so we retain their full complex values. The spectra are two-sided in $f$.  With the fluctuation projections in hand, we now move to evaluate the transition rates with Fermi's golden rule in \cref{sec:golden_rule}, and apply it to transitions among bound states in \cref{sec:mode_mix} and to losses to unbound states in \cref{sec:mode_loss}.

\subsubsection{Fermi's Golden Rule}\label{sec:golden_rule}
We evaluate all disc-mediated transition rates with Fermi's golden rule. The disc fluctuations transfer quanta out of each active level, either into another active level or into states we do not evolve explicitly. 

The cloud basis consists of the active levels ${\cal A}$, whose populations we evolve directly, the omitted bound levels ${\cal A}^c$, and the Coulomb continuum
\begin{align}
    \psi_{Elm}(\bm x)&=\sqrt{\frac{2 m_\phi}{\pi k_E}}\frac{F_l(\eta_E,k_E r)}{r}Y_{lm}(\theta,\varphi)\,,\quad
    k_E = \sqrt{2 m_\phi E}\,,\qquad \eta_E\equiv -\frac{m_\phi\alpha}{k_E}\,,
\end{align}
where $F_l$ is the regular Coulomb wave function, given explicitly in \cref{para:radiation}. Due to energy normalization, the continuum wavefunctions differ from the hydrogenic bound states by half a mass dimension,
\begin{align}
    \int {\rm d}^3x\, \psi_{Elm}^*\psi_{E'l'm'} = \delta(E - E')\delta_{mm'}\delta_{ll'}\,.
\end{align}
Together, the bound and continuum states form a complete basis, in which
\begin{align}
    \Phi(\bm x,t) &= \sum_{i\in{\cal A}}A_i(t)\psi_i(\bm x) + \sum_{i\in{\cal A}^c}a_i(t)\psi_i(\bm x) + \sum_{lm}\int_0^\infty{\rm d}E\,a_{Elm}(t)\psi_{Elm}(\bm x)\,,
\end{align}
where we have written the amplitudes of active states with capitals and those of all other states with lowercase.
The fluctuating potential between any two states $i,j$ of this basis is then
\begin{align}\label{eqn:matrix_element}
    \delta V_{ij}(t) &= v_{ij}^{A}\xi_A(t)\,,\quad v_{ij}^{A}\equiv \frac{m_e}{m_\phi\Lambda^2}\int {\rm d}^3 x\,\psi_i^*({\bm x}) \psi_j({\bm x})D_p(r)Y_{LM}(\theta, \varphi)\,,
\end{align}
which reduces to the $\delta V_{ij}(t)$ defined below \cref{eqn:mode_equations} when both states are bound. For a continuum state, $i$ stands for $(E,l,m)$. The coefficient $v^A_{ij}$ is the transition matrix element: the amplitude for disc mode $A$ to transfer a quantum from state $j$ to state $i$, set by the overlap of the two cloud wavefunctions with the spatial profile of that mode.

Consider an active level $j$ feeding a state $i\notin{\cal A}$ with energy $E_i$. Projecting \cref{eqn:non-relativistic_EOM} onto $\psi_i$ and keeping only the source from level $j$,
\begin{align}\label{eqn:final_state}
    {\rm i}\dot a_i(t) = E_i a_i(t) + v^A_{ij}\xi_A(t)A_j(t)\,.
\end{align}
The same result holds for $i\in{\cal A}$ with $a_i\to A_i$, as used in \cref{sec:mode_mix}. We now make three approximations:
\begin{enumerate}
    \item[(i)] Born: the disc changes the amplitudes little over a disc correlation time, so $a_i$ is first order in $\delta V$, its further scattering by $\delta V$ enters the rates only beyond ${\cal O}(\delta V^2)$, and the disc average factorizes from the cloud amplitudes, $\langle\xi_A\xi_B^*A_jA_j^*\rangle=\langle\xi_A\xi_B^*\rangle N_j$. At this order, the bound-bound and bound-unbound channels therefore decouple.
    \item[(ii)] Markov: we average over a time window of duration $T$ long compared with the disc correlation time and short compared with the evolution of the populations, so that $A_j(t)=A_j(0){\rm e}^{-{\rm i}E_jt}$ within the window and $C_{AB}(f)$ is smooth on frequency scales $T^{-1}$.
    \item[(iii)] Random phase: the coherences $N_{ij}$ with $i\neq j$ vanish, as assumed above, so the contributions of different active levels add incoherently.
\end{enumerate}
The condition $\langle\tilde\xi_A\tilde\xi_B^*\rangle\propto\delta(f-f')$ follows from stationarity of the disc. With an initially unpopulated $i$th level, $a_i(0) = 0$, the population transferred over the window is
\begin{align}
    \langle|a_i(T)|^2\rangle &= N_j\,v^A_{ij}(v^B_{ij})^*\int_0^T{\rm d}t\int_0^T{\rm d}t'\,\langle\xi_A(t')\xi_B^*(t)\rangle\,{\rm e}^{{\rm i}(E_i-E_j)(t'-t)}\nonumber\\
    &= N_j\,v^A_{ij}(v^B_{ij})^*\int_0^T{\rm d}t\int_{-t}^{T-t}{\rm d}\tau\,\langle\xi_A(t+\tau)\xi_B^*(t)\rangle\,{\rm e}^{{\rm i}(E_i-E_j)\tau}\,,
\end{align}
where we set $t'=t+\tau$. By stationarity the integrand is independent of $t$, and since $T$ is long compared with the disc correlation time, the $\tau$ integral extends over the full real line except within a correlation time of the window edges. Hence the rate of population transfer per quantum in level $j$ is
\begin{align}\label{eqn:golden_rule}
    \lim_{T\to\infty}\frac{\langle|a_i(T)|^2\rangle}{N_jT} = v^A_{ij}(v^B_{ij})^*\,C_{AB}\!\left[(2\pi)^{-1}(E_i - E_j)\right]\,,
\end{align}
where the limit is understood within the Markov window. This expression is the golden rule form $\Gamma\sim|v|^2P$: the factor $v^A_{ij}(v^B_{ij})^*$ is the squared transition matrix element, summed coherently over disc modes, and $C_{AB}$ is the disc power at the frequency $(E_i-E_j)/2\pi$ whose energy matches the level splitting.
Equivalently, solving \cref{eqn:final_state} with the retarded prescription for each Fourier component of the disc,
\begin{align}\label{eqn:retarded_amplitude}
    a_i(t) = v^A_{ij}A_j(t)\int{\rm d}f\,\frac{\tilde\xi_A(f)\,{\rm e}^{-2\pi{\rm i}ft}}{E_j + 2\pi f - E_i + {\rm i}\epsilon}\,,
\end{align}
the transfer rate per quantum in level $j$ is
\begin{align}\label{eqn:golden_rule_density}
    \lim_{T\to\infty}\frac{\langle|a_i(T)|^2\rangle}{N_jT} = \int{\rm d}f\,v^A_{ij}(v^B_{ij})^*C_{AB}(f)\left[-2\,{\rm Im}\frac{1}{E_j+2\pi f-E_i+{\rm i}\epsilon}\right],
\end{align}
since $-2\,{\rm Im}(x+{\rm i}\epsilon)^{-1}=2\pi\delta(x)$. The bracket is the density of final states at the energy $E_j+2\pi f$ supplied by the disc. For a continuum of final states, \cref{eqn:golden_rule_density} is integrated over the band with the measure fixed by its normalization. A final state with a physical width $\Gamma_{{\rm SR},i}<0$ replaces ${\rm i}\epsilon\to-{\rm i}\Gamma_{{\rm SR},i}/2$, which turns the delta function into a Lorentzian. When quanta leave the final states through the horizon, the density of final states is instead set by the horizon flux of the retarded response (\cref{para:mode_absorption}). The loss from level $j$ follows from conservation of the number of quanta, $\dot N_j\supset-N_j\times$\cref{eqn:golden_rule_density} summed over final states, without computing the second-order back-reaction on $A_j$.

\subsubsection{Bound-Bound Mixing}\label{sec:mode_mix}
For transitions among the active levels, the mode equation is
\begin{align}
    {\rm i}\dot A_i(t) = E_{i}A_i(t) + \delta V_{ij}(t) A_j(t)\,,\qquad i,j\in{\cal A}\,,
\end{align}
which has the form of \cref{eqn:final_state} with $a_i\to A_i$. Applying \cref{eqn:golden_rule_density} to the transfer $j\to i$, together with the reverse transfer $i\to j$ since both levels are populated, gives
\begin{align}
    \dot N_i &\supset \sum_{j\neq i} \Gamma_{i\times \rm disc}^{j}(N_j - N_i)\,,\quad \label{eqn:disc-disc}
    \Gamma_{i\times\rm disc}^{j}\equiv v_{ij}^{A}(v_{ij}^{B})^*C_{AB}\left[(2\pi)^{-1}(E_i - E_j)\right]\,,\qquad i,j\in{\cal A}\,.
\end{align}
For a stationary classical density, $\delta V_{ji}(t)=\delta V_{ij}^*(t)$ implies $\Gamma_{i\times\rm disc}^{j}=\Gamma_{j\times\rm disc}^{i}$, so the gain from $j$ and the loss to $j$ combine into the difference $N_j-N_i$ above.
The $\Gamma_{i\times\rm disc}^{j}$ thus characterize the effect of the disc on the states $A_i$ whose occupations $N_i$ we are tracking.

Since the simulation cross-spectrum in \cref{eqn:disc-disc} is strongly red, transitions at small level splittings dominate disc-mediated mixing. This property makes the set of $n = 2$ and $n = 3$ orbitals particularly dangerous for upsetting the vacuum $211\leftrightarrow322$ equilibrium. However, because the GRMHD simulation durations are much shorter than the inverse level splitting, we cannot directly estimate these rates. Nevertheless, we estimate the rate under a number of simplifying assumptions in \cref{app:parametric}.

\subsubsection{Bound-Unbound Mixing}\label{sec:mode_loss}
The remaining transitions take quanta out of ${\cal A}$, into the omitted bound levels or the continuum. Projecting \cref{eqn:non-relativistic_EOM} onto ${\cal A}^c$ at first order in $\delta V$ yields
\begin{align}\label{eqn:complement_equations}
    {\rm i}\dot a_j &= \left(E_j + {\rm i}\Gamma_{{\rm SR},j}/2\right)a_j + v^A_{ji}\xi_A(t)A_i\,,\qquad j\in{\cal A}^c\,,\quad {\rm i}\dot a_{Elm} = E\,a_{Elm} + v^A_{Elm,i}\xi_A(t)A_i\,,
\end{align}
where $E_j=E_{j,\rm kerr}+V^{(0)}_{jj}$ as for the active levels, and we have included the vacuum width $\Gamma_{{\rm SR},j}$ of each omitted level. We neglect the static off-diagonal couplings, which are small by \cref{eqn:splitting}, the couplings among the ${\cal A}^c$ amplitudes through $\delta V$, which are higher order in the Born approximation, and the self-interactions, which are treated in \cref{app:self_interactions}. Since the superradiant levels are kept in ${\cal A}$, the omitted levels are damped, $\Gamma_{{\rm SR},j}<0$, and their populations remain small provided their absorption by the black hole outpaces their feeding by the disc. Two kinds of modes are sourced by \cref{eqn:complement_equations}: the omitted bound modes and unbound (i.e. continuum) modes. Their combined response can carry flux through the horizon, while the outgoing continuum component also carries flux to infinity. The nonrelativistic treatment assumes that the disc power contributing appreciably to these rates has $|E_i+2\pi f|\ll m_\phi$.

\paragraph{Disc Ejection}\label{para:radiation}
Interactions with the disc eject quanta to the continuum. The continuum states are built from the regular Coulomb wave function
\begin{align}
    F_l(\eta,\rho) &= \frac{2^l {\rm e}^{-\pi\eta/2}|\Gamma(l + 1 + {\rm i}\eta)|}{(2l + 1)!}\rho^{l + 1}{\rm e}^{-{\rm i}\rho} {}_1F_1(l + 1 - {\rm i}\eta;2l + 2;2{\rm i}\rho)\,,
\end{align}
and the continuum matrix element in \cref{eqn:complement_equations} is
\begin{align}
    &v_{Elm,i}^{A} = \sqrt{\frac{2 m_\phi}{\pi k_E}}\int{\rm d}r\, r F_l(\eta_E,k_E r) s_{i,lm}^{A}(r)\,,\, s_{i,lm}^{A}(r)\equiv \frac{m_e}{m_\phi\Lambda^2}R_i(r)D_p(r)\mathcal{G}_{lm}^{iA}\,,\,\mathcal{G}_{lm}^{iA} \equiv \int{\rm d}\Omega\, Y_{lm}^* Y_{\ell_i m_i} Y_{LM}\,.&
\end{align}
The angular coefficients are the usual Gaunt integrals, which vanish unless $|\ell_i-L|\leq l\leq\ell_i+L$, $l+\ell_i+L$ is even, and $m=m_i+M$. The ejected occupation is
\begin{align}
    N_{i\times{\rm disc}}^\infty = \sum_{lm}\int_0^\infty{\rm d}E\,|a_{Elm}|^2\,,
\end{align}
and \cref{eqn:golden_rule_density}, integrated over the continuum, gives the ejection rate\footnote{The horizon boundary condition modifies the outgoing continuum flux only at relative order of the near-horizon transmission factor of \cref{para:mode_absorption}, which we neglect here.}
\begin{align}
    \Gamma_{i\times{\rm disc}}^{\infty} \equiv \lim_{T\to\infty}\frac{\langle N_{i\times{\rm disc}}^\infty(T)\rangle}{N_iT} = \sum_{lm}\int_0^\infty{\rm d}E \,v_{Elm,i}^{A}(v_{Elm,i}^{B})^* C_{AB}[(2\pi)^{-1}(E - E_i)]\,.
\end{align}
In practice, the disc power is suppressed at frequencies high enough to ionize the cloud, so ionization is vastly subdominant to the disc-mediated level mixing in \cref{sec:mode_mix}.

\paragraph{Black Hole Absorption}\label{para:mode_absorption}
Quanta transferred to ${\cal A}^c$ are also absorbed by the black hole: the omitted levels decay through the horizon at their vacuum widths, and the continuum response carries a small ingoing flux. Since these final states are not stationary, we evaluate the density of final states in \cref{eqn:golden_rule_density} from the horizon flux of the retarded response. Solving \cref{eqn:complement_equations} for each Fourier component of the disc as in \cref{eqn:retarded_amplitude}, the part of the field in ${\cal A}^c$ is
\begin{align}
    \sum_{j\in{\cal A}^c}a_j\psi_j + \sum_{lm}\int_0^\infty{\rm d}E\,a_{Elm}\psi_{Elm} = A_i(t)\sum_{lm}Y_{lm}\int{\rm d}f\,\tilde\xi_A(f)\chi_{i,lm}^{A}(r,E_i + 2\pi f){\rm e}^{-2\pi{\rm i}ft}\,,
\end{align}
with the radial response
\begin{align}\label{eqn:chi_response}
    \chi_{i,lm}^{A}(r,E) \equiv \sum_{\substack{n\geq l+1\\(n,l,m)\in{\cal A}^c}}\frac{R_{nl}(r)v_{nlm,i}^{A}}{E - E_{nlm} - {\rm i}\Gamma_{{\rm SR},nlm}/2} + \int_0^\infty{\rm d}E'\,\frac{R_{E'l}(r)v_{E'lm,i}^{A}}{E - E' + {\rm i}\epsilon}\,.
\end{align}
Since $\Gamma_{{\rm SR},nlm}<0$, each bound pole lies below the real axis, with the same retarded prescription as the continuum. The pole widths and residues are evaluated at the same leading order in $\alpha$ as the matching to the ingoing horizon solution below. Because the active levels are projected out, transitions into ${\cal A}$ are counted only in \cref{eqn:disc-disc}.

The radial functions are
\begin{align}
    R_{nl}(r) &= \frac{2}{n^2 a_0^{3/2}}\sqrt{\frac{(n - l - 1)!}{(n + l)!}}{\rm e}^{-r/(na_0)}\left(\frac{2r}{n a_0}\right)^{l}L_{n - l - 1}^{2l + 1}\left(\frac{2r}{n a_0}\right)\,,\qquad a_0 = \frac{1}{m_\phi\alpha} = \frac{r_g}{\alpha^2}\,,\\
    R_{El}(r) &= \sqrt{\frac{2 m_\phi}{\pi k_E}} \frac{F_l(\eta_E,k_Er)}{r}\,,
\end{align}
where \(L_{n-l-1}^{2l+1}(x)\) are the generalized Laguerre polynomials, normalized such that \(\int_0^\infty {\rm d}r\, r^2 [R_{nl}(r)]^2 = 1\).
The regular inner coefficient of the outer Coulomb solution, used to match onto the near-horizon solution, is
\begin{align}\label{eqn:B_coefficient}
    B_{i,lm}^{A}(E)\equiv\lim_{r\to 0}r^{-l}\chi_{i,lm}^{A}(r,E)\,.
\end{align}
The ingoing horizon amplitude, obtained by matching the nonrelativistic solution onto the Kerr solution at leading order in small $\alpha$, is then~\cite{Detweiler:1980uk,Furuhashi:2004jk}
\begin{align}
    Z_{i,lm}^{\rm BH,A}(\omega) = (r_+ - r_-)^l \frac{\Gamma(l + 1)\Gamma[l + 1 + 2{\rm i}P_m(\omega)]}{\Gamma(2l + 1)\Gamma[1 + 2{\rm i}P_m(\omega)]}B_{i,lm}^A(\omega - m_\phi)\,,
\end{align}
where
\begin{align}
    P_m(\omega)\equiv -\frac{2 r_g r_+(\omega - m\Omega_H)}{r_+-r_-}\,,\quad \omega = m_\phi + E_i + 2\pi f\,,\qquad r_\pm = r_g\big(1 \pm\sqrt{1 - a_*^2}\big)\,,\qquad\Omega_H = \frac{a_*}{2 r_+}\,.
\end{align}
Averaging over disc realizations, the number of quanta crossing the horizon per unit time is~\cite{Dolan:2007mj,Foster:2026nuz}
\begin{align}
    \langle{\cal F}_{i\times{\rm disc}}^{\rm BH}\rangle = N_i\times A_H \times \frac{1}{4\pi}\sum_{lm}\int{\rm d}f\,\frac{\omega - m\Omega_H}{m_\phi}\,Z_{i,lm}^{{\rm BH},A}(\omega)[Z_{i,lm}^{{\rm BH},B}(\omega)]^*C_{AB}(f)\,,
\end{align}
where $A_H=8\pi r_gr_+$ is the horizon area. This expression is simply the horizon area times the number flux per unit area of the ingoing waves. Since the horizon absorbs every partial wave that reaches it, the same area $A_H$ appears for all $(l,m)$, and the centrifugal suppression of higher partial waves resides in the amplitudes $Z^{{\rm BH},A}_{i,lm}$. The factor $(\omega - m\Omega_H)/m_\phi$ reflects a change of reference frame. The amplitudes carry the nonrelativistic normalization $|\Phi|^2=2m_\phi|\phi|^2$, whereas the flux across the horizon is the scalar boson current $2(\omega-m\Omega_H)|\phi|^2$, which moves at the speed of light and is normalized by the frequency $\omega-m\Omega_H$ measured by observers co-rotating with the horizon.

Writing the horizon amplitudes in terms of the matching coefficients, the absorption rate per quantum in level $i$ is
\begin{align}\label{eqn:BH_rate}
    \Gamma_{i\times\rm disc}^{{\rm BH}}\equiv \frac{\langle {\cal F}_{i\times\rm disc}^{\rm BH}\rangle}{N_i}
    &= \sum_{lm}\int{\rm d}f\,{\cal H}_{lm}(m_\phi + E_i + 2\pi f)B_{i,lm}^{A}(E_i + 2\pi f)[B_{i,lm}^{B}(E_i + 2\pi f)]^* C_{AB}(f)\,,
\end{align}
with the horizon kernel
\begin{align}\label{eqn:H_kernel}
    {\cal H}_{lm}(\omega) &= \frac{A_H}{4\pi}\,\frac{\omega - m\Omega_H}{m_\phi}\,(r_+-r_-)^{2l}\left|\frac{\Gamma(l + 1)\Gamma[l + 1 + 2{\rm i}P_m(\omega)]}{\Gamma(2l + 1)\Gamma[1 + 2{\rm i}P_m(\omega)]}\right|^2.
\end{align}
The first two factors of ${\cal H}_{lm}$ are those of the horizon flux. The last two equal $|Z^{{\rm BH},A}_{i,lm}/B^A_{i,lm}|^2$, the transmission of partial wave $l$ through the near-horizon region. Near an omitted pole, the horizon flux of the normalized level reproduces its width at leading order in $\alpha$, ${\cal H}_{lm}(m_\phi+E_j)\,|\lim_{r\to0}r^{-l}R_{nl}|^2=-\Gamma_{{\rm SR},j}$~\cite{Detweiler:1980uk}. The pole contribution to \cref{eqn:BH_rate} therefore reduces to \cref{eqn:golden_rule_density} with a Lorentzian density of final states, i.e., the transfer rate into level $j$. Away from the poles, \cref{eqn:BH_rate} also retains the interference between levels and the continuum, which a level-by-level golden rule omits. The rate is signed. For $\omega<m\Omega_H$ the co-rotating frequency is negative, so quanta emerge from the horizon on net, and these channels describe disc-induced superradiant amplification rather than absorption.

In this form, \cref{eqn:BH_rate} has the Fermi golden rule structure $\Gamma\sim|v|^2P$. The coefficient $B^A_{i,lm}$ is the matrix element connecting level $i$ to partial wave $(l,m)$ at the inner boundary, $C_{AB}(f)$ supplies the disc power at energy transfer $2\pi f$, and ${\cal H}_{lm}$ plays the role of the density of final states, fixed by the ingoing boundary condition at the horizon.

\begin{table*}
\centering
\setlength{\tabcolsep}{8pt}
\begin{tabular}{cccccc}
\toprule
& & \multicolumn{2}{c}{MAD} & \multicolumn{2}{c}{SANE} \\
\cmidrule(lr){3-4}\cmidrule(lr){5-6}
$i$ & $\Gamma_{{\rm SR},i}$
& $\Gamma^{\rm BH}_{i\times{\rm disc}}$ & $\Gamma^\infty_{i\times{\rm disc}}$
& $\Gamma^{\rm BH}_{i\times{\rm disc}}$ & $\Gamma^\infty_{i\times{\rm disc}}$ \\
\midrule
$211$ & $7.24\times10^{-6}$  & $1.11\times10^{-11}$ & $1.01\times10^{-10}$ & $7.76\times10^{-15}$ & $2.30\times10^{-13}$ \\
$311$ & $2.57\times10^{-6}$  & $1.81\times10^{-12}$ & $2.26\times10^{-11}$ & $1.21\times10^{-15}$ & $6.66\times10^{-14}$ \\
$321$ & $6.11\times10^{-13}$ & $2.28\times10^{-15}$ & $4.91\times10^{-12}$ & $1.99\times10^{-17}$ & $9.69\times10^{-16}$ \\
$322$ & $2.40\times10^{-11}$ & $7.63\times10^{-14}$ & $1.01\times10^{-11}$ & $1.43\times10^{-17}$ & $1.21\times10^{-15}$ \\
\bottomrule
\end{tabular}
\caption{Superradiant growth, horizon absorption, and ejection rates in ${\rm Hz}$ for $\alpha=0.15$, $a_*=+15/16$, $M_\bullet=10M_\odot$, $\Lambda=2.4\times10^{11}\,{\rm GeV}$ and $n_e=3\times10^{20}\rho_{\rm code}\,{\rm cm}^{-3}$. The disc rates included here are those resolved by the simulations ($|f|\geq 2.03\,{\rm Hz}$); the simulations do not resolve transitions among the growing states.}
\label{tbl:disc-rates}
\end{table*}

\subsection{Parametric Estimates}
\label{app:parametric}

The rate equations \cref{eqn:rates} present a simple picture; we present the rates which can be calculated within the available GRMHD simulation data in \cref{tbl:disc-rates}. Consider the $211\leftrightarrow322$ equilibrium of Ref.~\cite{Baryakhtar:2020gao}, as we have assumed in the main body of the text. Because the disc fluctuations are very red, we can read off from \cref{eqn:disc-disc} that transitions between $211$ and $322$ and the most-quickly-absorbed nearly-degenerate levels $21{-}1$ and $32{-2}$ are most dangerous to the equilibrium. Of these, $21{-1}$ is most dangerous because it absorbed faster than the superradiant growth rate of $211$. This is in contrast to ionization, which is sensitive to only the weak high-frequency disc fluctuations, and off-shell processes which are relatively suppressed by the small resonant splitting.
Since $21{-}1$ is absorbed faster than $211$ is produced, if the $\Gamma_{211,\rm disc}^{21{-1}}$ interaction achieves equilibrium then it will disrupt the equilibrium configuration. 

\begin{figure}
    \centering
    \includegraphics[width=0.5\linewidth]{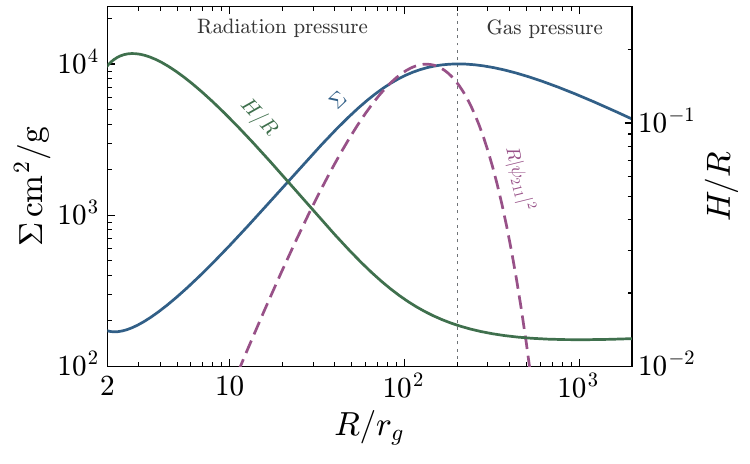}
    \caption{The surface density $\Sigma$ (blue) and aspect ratio $H/R$ (green) as a function of radius of a disc with the fiducial parameters listed in \cref{eqn:fiducial_disc}, for a black hole with mass $10 M_\odot$. For the radii to the left of the dotted line, the disc is radiation pressure dominated, while for radii to the right of the dotted line it is gas pressure dominated. We illustrate the (rescaled) profile $R|\psi_{211}|^2$ for $\alpha = 0.15$ in dashed pink to show which parts of the disc contribute to the dangerous level changing processes; these radii are remarkably close to the radius where gas and radiation pressure are codominant.}
    \label{fig:surface_density_SS}
\end{figure}

To estimate the resonant conversion rate, we model the accretion flow as a steady, optically thick Shakura-Sunyaev (SS) disc~\cite{Shakura:1972te} aligned with the black hole spin axis. For $\alpha = 0.15$, the cloud's interaction with the disc receives comparable contributions from both the inner radiation-pressure supported parts of the disc and the middle gas-pressure supported parts. The (one zone, Gaussian profile) SS equations and solutions in these regimes are provided by Eqs.~182 to 190 and 203 and 204 in section III D and G of the lecture notes~\cite{Armitage:2022six}. We solve the equations simultaneously with the benchmark parameters
\begin{align}\label{eqn:fiducial_disc}
    &\alpha_{\rm SS} = 0.1\,,&&\dot M_\bullet =0.1 \dot M_{\rm Edd}\approx 2.6\times 10^{-8}\left(\frac{M_\bullet}{10M_\odot}\right)M_{\odot}\,{\rm yr}^{-1}\,,&&\kappa_{\rm es} = 0.34{\rm cm}^{2}{\rm g}^{-1}\,,&&\mu = 0.62\,,
\end{align}
where $\alpha_{\rm SS}$ is the disc viscosity parameter, $\dot M_\bullet$ is the accretion rate and $\dot M_{\rm Edd} = 4\pi G_N M_\bullet/\eta\kappa_{\rm es}$ is the Eddington rate (we take $\eta = 0.1$), $\kappa_{\rm es}$ is the Thomson scattering opacity, and $\mu m_p$ is the mean particle mass in the plasma. This opacity assumes full ionization, and because of the contribution of neutrons to the total mass density, implies $Y_e \approx 0.85$. We illustrate the resulting surface density as a function of radius in \cref{fig:surface_density_SS}. Because we take a Gaussian vertical density profile, the surface density is normalized as $\Sigma = \sqrt{2\pi}\rho(z = 0) H$, where $H$ is the local disc thickness.

\begin{figure}
    \centering
    \includegraphics[width=0.5\linewidth]{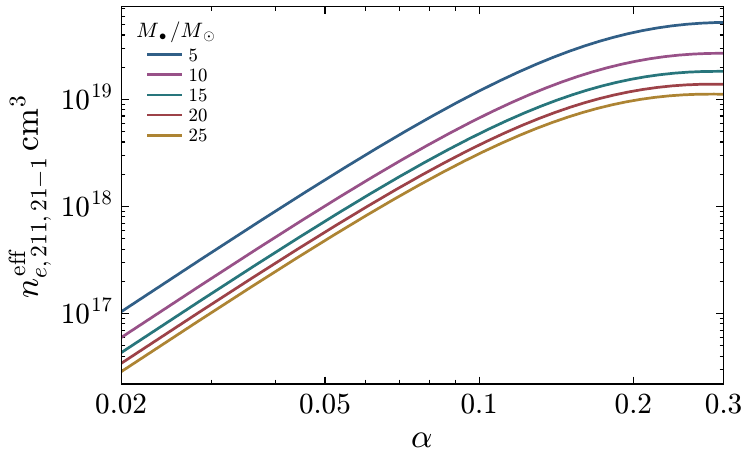}
    \caption{The weighted electron number density $n_{e,211,21{-}1}^{\rm eff}$ for accretion discs with the fiducial parameters of \cref{eqn:fiducial_disc}, illustrated as a function of $\alpha$ for a number of black hole masses. For $\alpha$ in the vicinity of $0.15$, the weighted number density tends to be $10^{19}/{\rm cm}^3$. Note that the middle expression of \cref{eqn:neff_expression} is used to evaluate the effective number density.}
    \label{fig:neff}
\end{figure}

A perfectly axisymmetric disc does not drive transitions between growing and depleting modes, so we assume a fiducial spectrum of disc fluctuations, with order $10\%$ power in the disc modes relevant to driving the ${211}\leftrightarrow{21{-}1}$ transition, which we describe by the dimensionless power spectrum ${\cal P}(f)$: 
\begin{align}
    &{\cal P}(f) = \frac{f}{ n_e^2}\frac{d\langle n_e^2\rangle}{d f}\,,&&\sqrt{{\cal P}(f)}\sim 10\%\,.
\end{align}
We then define the disc overlap
\begin{align}\label{eqn:neff_expression}
    n_{e,ij}^{\rm eff} \equiv\int{\rm d}^3 x\, n_e(\bm x)|\psi_i(\bm x)\psi_j(\bm x)|\sim \frac{Y_e}{m_p}\int R{\rm d} R\,\Sigma(R)\int_0^{2\pi}{\rm d}\varphi |\psi_i\psi_j|_{\theta = \pi/2}\sim Y_e{\cal N}_{ij}\frac{\alpha m_\phi}{m_p}\Sigma\,,
\end{align}
where in the final expression $\Sigma$ is to be evaluated at the maximum of $R|\psi_i\psi_j|_{\theta = \pi/2}$, and the spatial overlap of the modes within the disc is characterized by
\begin{align}
    {\cal N}_{ij} \equiv \frac{1}{\alpha m_\phi}\int r{\rm d}r\,{\rm d}\varphi|\psi_i\psi_j|_{\theta = \pi/2}\,,
\end{align}
which for $211$ and $21{-}1$ is $3/16$. We illustrate $n_{e,211,21{-}1}^{\rm eff}$ in \cref{fig:neff} as a function of $\alpha$ for several choices of black hole mass, assuming the SS disc model and fiducial parameters above.

The resonant transition rate can then be characterized parametrically as
\begin{align}
    &\Gamma_{i\times\rm disc}^{j}\sim \left(\frac{m_e n_{e,ij}^{\rm eff}}{m_\phi\Lambda^2}\right)^2 \frac{{\cal P}(f_{ij})}{2f_{ij}}\,,&& f_{ij}\equiv \frac{|E_i - E_j|}{2\pi}\,,
\end{align}
where the factor of 2 in the denominator comes from phrasing the rate in terms of a one-sided PSD as opposed to the two-sided PSD of the earlier section.\footnote{The choice of a one-sided versus two-sided PSD is a matter of convenience for the parametric estimates.} Note that the perturbative splitting of $211$ and $21{-}1$ is~\cite{Baumann:2019eav}
\begin{align}
    f_{{211},{21{-}1}} = \frac{a_* m_\phi\alpha^5}{12\pi}\,.
\end{align}

We compare this resonant conversion rate to the rate of absorbed black hole modes off-resonance, which scales roughly as
\begin{align}
    \Gamma_{i\times{\rm disc}}^{\rm BH}\sim |\Gamma_{{\rm SR},100}|\left(\frac{m_e n_{e,i{100}}^{\rm eff}}{m_\phi\Lambda^2}\right)^2\frac{1}{\alpha^4 m_\phi^2}\int{\rm d}\log f\,{\cal P}(f)\,,
\end{align}
where we have treated $\alpha^2 m_\phi$ as the off-resonance frequency gap, and $|\Gamma_{{\rm SR},100}|\sim \alpha^5 m_\phi$ is approximately the rate at which off-shell $s$-waves are absorbed. Note that this scaling assumes that the relevant frequencies in ${\cal P}$ are far below the gap.

From Ref.~\cite{Baryakhtar:2020gao}, we can write down the effective set of rate equations in the absence of a disc that govern the usual $211\leftrightarrow322$ equilibrium, with the addition of $21{-}1$,
\begin{subequations}\label{eqn:simplified_equilibrium}
\begin{align}
    \dot N_{211}&\approx \Gamma_{{\rm SR},211} N_{211} - 2\Gamma_{211\times211}^{322\times{\rm BH}}N_{211}^2N_{322} + \Gamma_{322\times322}^{211\times\infty}N_{211}N_{322}^2-\Gamma_{211\times\rm disc}^{21{-}1} (N_{211} - N_{21{-}1})\,,\\
    \dot N_{322}&\approx \Gamma_{211\times211}^{322\times{\rm BH}}N_{211}^2 N_{322} - 2\Gamma_{322\times322}^{211\times\infty}N_{211}N_{322}^2\,,\\
    \dot N_{21{-}1}&\approx -|\Gamma_{{\rm SR},21{-}1}|N_{21{-}1}+\Gamma_{211\times\rm disc}^{21{-}1} (N_{211} - N_{21{-}1})\,.
\end{align}
\end{subequations}
Since the superradiant absorption rate of $21{-}1$ is fast, detailed balance is achieved and the effective absorption term in the $211$ equation is
\begin{align}
    \Gamma_{\rm 211\to{\rm BH}}\approx \frac{|\Gamma_{{\rm SR},21{-}1}|\Gamma_{211\times\rm disc}^{21{-}1}}{|\Gamma_{{\rm SR},21{-}1}|+\Gamma_{211\times\rm disc}^{21{-}1}}\,.
\end{align}
Thus, to avoid appreciably modifying the $211\leftrightarrow322$ equilibrium, we must have $\Gamma_{{\rm SR},211}\gg \Gamma_{\rm 211\to{\rm BH}}$. Assuming that $\Gamma_{211\times\rm disc}^{21{-}1}\ll|\Gamma_{{\rm SR},21{-}1}|$, and applying the approximate scalings derived earlier, we have
\begin{align}\label{eqn:disk_transitions_inequality}
    \left(\frac{m_e n_{e,ij}^{\rm eff}}{m_\phi\Lambda^2}\right)^2 \frac{6\pi}{a_* m_\phi\alpha^5}{\cal P}({f_{211,21{-}1}})\lesssim \frac{a_* \alpha^8m_\phi}{24}\,.
\end{align}
Phrasing this constraint as a bound on the coupling $\Lambda$ and inserting fiducial values, we obtain
\begin{align}
    \Lambda\gtrsim 2.2\times 10^{11}\,{\rm GeV}\left(\frac{n_e^{\rm eff}}{10^{19}/{\rm cm}^3}\right)^{1/2}\left(\frac{\alpha}{0.15}\right)^{-17/4}\left(\frac{M_\bullet}{10 M_\odot}\right){\cal P}(6\,\rm mHz)^{1/4}\,.
\end{align}

On the other hand, the self-interactions also induce a splitting between $211$ and $21{-}1$, scaling as
\begin{align}\label{eqn:SI-splitting}
    \frac{|E_{211} - E_{21{-}1}|}{m_\phi} = \frac{3{\rm e}^2}{1024}\frac{|\lambda_\phi|\phi_{\rm max}^2}{m_\phi^2}\,.
\end{align}
This correction to the splitting is negative, so as the cloud grows, the total splitting may pass through zero, causing rapid absorption of $211$, and possibly cutting off the growth near
\begin{align}
    \frac{\phi^2}{2\Lambda^2}\sim \frac{128a_*\alpha^5}{27{\rm e}^2}\xi\,.
\end{align}
This possibility may be of interest on its own. Nevertheless, for the purposes of our search, we assume that this does not occur; attractive self-interactions prevent this resonance from diverging. 

Inserting the expression for the equilibrium amplitude \cref{eq:cloud_amplitude}, we obtain
\begin{align}\label{eqn:equilibrium_undisturbed}
    \Lambda\gtrsim 1.3\times 10^{11}\,{\rm GeV}\left(\frac{n_e^{\rm eff}}{10^{19}/{\rm cm}^3}\right)^{1/2}\left(\frac{\alpha}{0.15}\right)^{-7/2}\left(\frac{M_\bullet}{10 M_\odot}\right){\cal P}(50\,\rm mHz)^{1/4}\,.
\end{align}
Satisfying the simultaneous constraints that the $211-322$ quasi-equilibrium is undisturbed \cref{eqn:equilibrium_undisturbed} and that the quasi-equilibrium lifetime exceed $10^7$ years \cref{eq:equilibrium_duration,eq:model_cloud_mass_benchmark} leads to the prospective reach illustrated in \cref{fig:parameter_space}.

\section{Other Environmental Dissipation}\label{app:dissipation}
Other forms of dissipation may also deplete the cloud, though they are generally subdominant to the mode mixing discussed above. There are two effects that we identify: off-shell damping and dissipation via forced motion of the neutral plasma. We find that these effects are subdominant to the disc-mediated level changing processes discussed above.

\subsection{Off-shell Damping}
\label{app:off-shell}
Off-shell damping is the process by which a field can damp energy into a plasma without directly changing the number of the species it couples to. The basic principle is that if a background field modulates the fundamental parameters of particles in a bath, then those modulations cause an irreversible dissipation of energy into the bath as the thermal distribution relaxes to its new equilibrium. This process has been studied in a number of contexts~\cite{Bodeker:2022ihg,Banerjee:2025qyg,Cyncynates:2026sqm}.

In the accretion disc, electron number is conserved, so off-shell damping works to relax the electron kinetic energy. The kinetic energy density of the electrons in a plasma is
\begin{align}
    {\rho}_{\rm KE} = \frac{3}{2}n_eT_e\,,
\end{align}
where $n_e$ is the electron number density and $T_e$ is their temperature. A nonrelativistic free electron whose mass changes conserves its momentum but changes its kinetic energy as
\begin{align}
    {\rm KE} = \frac{p^2}{2m_e}\to \frac{d\log T_e}{d\log m_e} = -1\,.
\end{align}
where we have used the fact that number density is conserved. In the hot plasma of the accretion disc, the temperature relaxes towards the equilibrium value $T$ of the plasma. Denoting the electron temperature perturbation $\delta T_e$,
\begin{align}\label{eqn:delta-T_e}
    \delta\dot T_e + \gamma_e\delta T_e = -\frac{T_e}{m_e}\delta\dot m_e\,,
\end{align}
where we have introduced the thermal relaxation rate $\gamma_e$ of the electrons. 

The work done per unit volume on the plasma by the electron mass variation contains two contributions, one from the electron rest mass energy density $n_e m_e$, and the other from the kinetic energy density. The contribution of the rest mass averages to zero over a full period of the scalar field, while the instantaneous work done on the kinetic energy density $p_{\rm off}$ is
\begin{align}
    p_{\rm off}  = \frac{d}{dt}\left[\frac32 n_e T_e\right] = \frac{3}{2}n_e \frac{T + \delta T_e}{m_e + \delta m_e}\frac{d\log T_e}{d\log m_e}\delta\dot m_e = -\frac{3}{2}n_e \frac{T + \delta T_e}{m_e + \delta m_e}\delta\dot m_e\,.
\end{align}
The average over a full cycle at leading order  in $\delta$ quantities is then
\begin{align}
    \langle p_{\rm off}\rangle = -\frac{3}{2}\frac{n_e }{m_e}\langle\delta T_e\delta\dot m_e\rangle\,.
\end{align}
Setting $\delta m_e = \epsilon m_e\sin\Omega t$ we solve \cref{eqn:delta-T_e} to find
\begin{align}
    p_{\rm off} = \frac{3}{2}n_e T\frac{\gamma_e}{\gamma_e^2 + \Omega^2}\Omega^2\frac{\langle \delta m_e^2\rangle}{m_e^2}\leq\frac{3}{4}n_e T \Omega\frac{\langle \delta m_e^2\rangle}{m_e^2}\,,
\end{align}
where in the last expression we have maximized the work by taking $\gamma_e\to\Omega$.

Expressing $\phi = \sqrt{N_{211}/2m_\phi}\psi_{211}{\rm e}^{-{\rm i} m_\phi t} + {\rm c.c.}$, we can express
\begin{align}
    \frac{\langle \delta m_e^2\rangle}{m_e^2} = \frac{\langle\phi^4\rangle_t - \langle\phi^2\rangle_t^2}{\Lambda^4} = \frac{N_{211}^2}{2m_\phi^2\Lambda^4}|\psi_{211}|^4\,,
\end{align}
while the total mass in the cloud is $m_\phi N_{211}$. We can then express the fractional loss rate
\begin{align}
    \Gamma_{\rm off} = \frac{\int {\rm d^3} x\, p_{\rm off}}{E_{\rm cloud}} \leq \frac{3 N_{211}}{4 m_\phi^2\Lambda^4}\int{\rm d}^3 x\, n_e T|\psi_{211}|^4 \approx \frac{3 N_{211}}{4 m_\phi^2\Lambda^4}\frac{Y_e}{m_p}\int {\rm d}^2A\, \Sigma T|\psi_{211}|_{\theta = \pi/2}^4 \approx \frac{45 {\rm e}^2}{4096}\frac{Y_e\Sigma T \epsilon\alpha}{m_p\Lambda^2}\,.
\end{align}
where we have taken $\Omega \approx 2 m_\phi$, and in the last step we have approximated the surface density and temperature as constants and inserted the equilibrium occupation for $N_{211}$. In terms of the fiducial parameters, we find
\begin{align}
    \Gamma_{\rm off}\lesssim 37\,{\rm nHz}\left(\frac{\epsilon}{0.01}\right)\left(\frac{\alpha}{0.15}\right)\left(\frac{\Lambda}{10^{11}\GeV}\right)^{-2}\left(\frac{Y_e}{0.85}\right)\left(\frac{\Sigma}{10^4\,{\rm g\,\rm cm}^{-2}}\right)\left(\frac{T}{\rm keV}\right)\,,
\end{align}
orders of magnitude below the superradiance rate.

\subsection{Forced-plasma Oscillations}
\label{app:forced}
Because the electron mass depends on the value of the scalar field, which itself varies throughout the cloud, a fluid of electrons experiences a force density $-n_e\bm\nabla\delta m_e$. Because the plasma screens large-scale electric fields to a good approximation, the ions and electrons must move together, meaning that this force acts on the total mass density of the plasma $\rho \sim m_p n_e/Y_e$. 
The effective acceleration of the total fluid is then
\begin{align}
    \bm a = -\frac{n_e\bm \nabla m_e}{\rho}\sim-\frac{Y_e}{m_p}\bm \nabla\delta m_e\,,
\end{align}
from which we can write down the equation of motion for the plasma velocity
\begin{align}\label{eqn:velocity_neutral_plasma}
    \dot {\bm v} + \gamma_{\bm v}\bm v = -\frac{Y_e}{m_p}\bm\nabla\delta m_e\,.
\end{align}
The cycle-averaged work per unit time on the plasma $p_{\rm plasma}$ is then, after solving \cref{eqn:velocity_neutral_plasma} analogously to \cref{eqn:delta-T_e} assuming $\bm\nabla\delta m_e\propto \sin \Omega t$
\begin{align}
    p_{\rm plasma} = \rho\langle \bm v\cdot\bm a\rangle = \frac12\rho\left(\frac{Y_e}{m_p}\right)^2\frac{\gamma_v }{\gamma_v^2+\Omega^2}|\bm\nabla\delta m_e|^2\leq \frac14 \frac{m_e}{m_p}\left(\frac{Y_e n_e m_e}{ \Omega}\right)\frac{|\bm\nabla\delta m_e|^2}{m_e^2}\,,
\end{align}
where again the last expression is maximized over $\gamma_v$.
Taking $|\bm\nabla \delta m_e|/m_e\sim\epsilon\alpha \Omega$ and comparing $p_{\rm plasma}$ to $p_{\rm off}$, we find
\begin{align}
    \frac{p_{\rm plasma}}{p_{\rm off}}\sim 
    \frac23 \alpha^2 Y_e\frac{m_e}{m_p} \frac{ m_e }{T}  = 3.5\times 10^{-3}\left(\frac{\alpha}{0.15}\right)^2\left(\frac{Y_e}{0.85}\right)\left(\frac{T}{{\rm keV}}\right)^{-1}\,.
\end{align}
Thus, we may neglect the forced-plasma damping relative to the off-shell damping.

\subsection{Disc resonances}
The plasma forcing of the previous discussion may also allow the scalar to excite resonances in the disc. While the fundamental frequency of the scalar oscillation is far too fast to drive disc modes at the large radii they occupy, the difference between the frequencies of the occupied $211$ and $322$ modes creates a beating at a frequency
\begin{align}\label{eqn:beat}
    \Delta\omega\equiv 2\pi |f_{211,322}| \approx \frac{5}{72}\alpha^2 m_\phi\,,
\end{align}
that is low enough frequency to excite disc modes. 

The relevant formalism was developed in Ref.~\cite{Goldreich:1979zz}, which solves for the response of a thin, linear, barotropic disc to a periodic external potential. Our system maps straightforwardly onto this formalism via the substitution
\begin{align}
    \varphi_1 \leftrightarrow \frac{Y_e}{m_p}\delta m_{e,\rm beat}\,,&&{\rm where}&&\frac{\delta m_{e,\rm beat}}{m_e} = \frac{2}{\Lambda^2}\sqrt{\frac{N_{211}N_{322}}{\omega_{211}\omega_{322}}}\Re\{\psi_{211}\psi_{322}^* {\rm e}^{{\rm i} \Delta\omega t}\}\,.
\end{align}
We write all perturbations as the real part of an amplitude multiplying ${\rm e}^{{\rm i}(\varphi-\Delta\omega t)}$ and use the perturbation symbols below to denote these amplitudes. In the thin-disc approximation, the beat amplitude is
\begin{align}
    \frac{\delta m_{e,\rm beat}(r)}{m_e}=\frac{2}{\Lambda^2}\sqrt{\frac{N_{211}N_{322}}{\omega_{211}\omega_{322}}}\psi_{211}^{*}(r,\pi/2,0)\psi_{322}(r,\pi/2,0).
\end{align}
For constant $Y_e$, the external potential amplitude in Ref.~\cite{Goldreich:1979zz} is therefore identified as $\varphi_1=(Y_e/m_p)\delta m_{e,\rm beat}$.

Setting the azimuthal number to $m = 1$, the equation of motion for the disc surface density perturbation is given in Eq.~13 of Ref.~\cite{Goldreich:1979zz}:
\begin{align}\label{eqn:GT-disc-EOM}
    \left\{\frac{d^2}{d r^2} + \left[\frac{d}{dr}\log\left(\frac{\Sigma r}{D}\right)\right]\frac{d}{dr} +  \frac{2\Omega_{\rm orb}}{r(\Omega_{\rm orb} - \Delta\omega)}\left[\frac{d}{dr}\log\left(\frac{\Sigma\Omega_{\rm orb}}{D}\right)\right] - \frac{1}{r^2}\right\}\left(\frac{Y_e}{m_p}\delta m_{e,\rm beat} + c_s^2\frac{\delta\Sigma}{\Sigma} + \delta\varphi^D\right) = D\frac{\delta\Sigma}{\Sigma}
\end{align}
where
\begin{align}
    D = \kappa^2 - (\Omega_{\rm orb} - \Delta\omega)^2\,.
\end{align}
Here $\Omega_{\rm orb}(r)$ is the orbital angular frequency of the disc material as a function of $r$, $\kappa^2 = 4\Omega_{\rm orb}^2(r) + rd\Omega_{\rm orb}^2/dr$ is the epicyclic frequency, where $\delta\Sigma$ is the linear perturbation to the surface density, $c_s$ is the barotropic speed of sound, and where $\delta\varphi^D$ is the gravitational potential owing to the disc surface density perturbation
\begin{align}
    \nabla^2\delta\varphi^D = 4\pi G_N\delta\Sigma\,\delta(z)\,.
\end{align}

From \cref{eqn:GT-disc-EOM}, one can read off two resonances corresponding to the conditions $D = 0$ and $\Omega_{\rm orb} = \Delta\omega$, respectively the Lindblad and corotation resonances.

The external torque exerted on a gas disk in the neighborhood of the Lindblad resonance is given in Eqs.~100 and A10 of Ref.~\cite{Goldreich:1979zz}, which we reproduce here in our notation
\begin{align}\label{eqn:HL}
    \left.\dot H_L = -\frac{\pi^2Y_e^2}{m_p^2}\frac{\Sigma}{r D'}\left|r\delta m_{e,\rm beat}' + \frac{2\Omega_{\rm orb}}{\Omega_{\rm orb} - \Delta\omega}\delta m_{e,\rm beat}\right|^2\right|_{r = r_L}\,,
\end{align}
where $r_L$ is the radius at which the Lindblad condition $D = 0$ is satisfied.

Similarly, the expression for the external torque exerted on the corotating portion of the disc is given by Eq.~56 of Ref.~\cite{Goldreich:1979zz},
\begin{align}\label{eqn:HC}
    \left.\dot H_C = \frac{2\pi^2Y_e^2}{m_p^2}\frac{|\delta m_{e,\rm beat}|^2}{\Omega_{\rm orb}'}\frac{d}{dr}\left(\frac{\Sigma\Omega_{\rm orb}}{\kappa^2}\right)\right|_{r = r_C}\,,
\end{align}
where $r_C$ is the radius at which the corotation condition $\Omega_{\rm orb} = \Delta\omega$ is satisfied.

The power transferred from the scalar to the disc is then $\Delta\omega(\dot H_L + \dot H_C)$. Because the source converts a $\Delta\omega$ into disc energy, the microscopic process corresponds to a single $322$ mode converting into a $211$ mode and a disc mode. These processes can therefore be incorporated into the rate equations as 
\begin{align}
    \dot N_{211}\supset+(\Gamma_{322 \times L}^{211}+\Gamma_{322 \times C}^{211})N_{211}N_{322}&&\dot N_{322}\supset-(\Gamma_{322 \times L}^{211}+\Gamma_{322 \times C}^{211})N_{211}N_{322}\,,
\end{align}
where $\Gamma_{322 \times L}^{211}$ and $\Gamma_{322 \times C}^{211}$ are obtained from \cref{eqn:HC,eqn:HL} with $N_{211},N_{322}\to 1$.

Assuming that the disc material follows Keplerian orbits, we can estimate the Lindblad and corotation radii of the beating \cref{eqn:beat}:
\begin{align}
    r_L = \frac{12^{4/3}}{5^{2/3}\alpha^2}r_g  \,,&& r_C= \frac{12^{4/3}}{10^{2/3}\alpha^2}r_g\,.
\end{align}
where we have used that $\kappa = \Omega_{\rm orb} = \sqrt{G M_{\rm BH}/r^3}$. We therefore find the following Keplerian values for $\dot H_{L,C}$:
\begin{align}
    \dot H_L\approx \frac{\pi^2 Y_e^2}{m_p^2}\frac{2\Sigma}{3\Delta\omega^2}\left|r_L\delta m_{e,\rm beat}' -2 \delta m_{e,\rm beat}\right|_{r = r_L}^2\,,&&\dot H_C\approx -\frac{2\pi^2 Y_e^2}{m_p^2}\frac{2\Sigma}{3\Delta\omega^2}|\delta m_{e,\rm beat}|_{r = r_C}^2\left[\frac{3}{2} - \beta(r_C)\right]\,,
\end{align}
where 
\begin{align}
    \beta(r) = -\frac{d\log\Sigma}{d\log r}\,.
\end{align}
Writing
\begin{align}
    \delta m_{e,\rm beat} \approx \frac{2 m_e}{\Lambda^2 m_\phi^2}M_{\rm cld}\sqrt{\frac{N_{322}}{N_{211}}}\frac{\alpha^{12} r^3}{1296\pi r_g^6}{\rm e}^{-5\alpha^2 r/6r_g}\,,
\end{align}
and taking $N_{211}$ and $N_{322}$ at their unperturbed quasi-equilibrium values~\cite{Baryakhtar:2020gao}, 
\begin{align}
    \frac{N_{322}}{N_{211}} \approx \frac{\Gamma_{211\times211}^{322\times{\rm BH}}}{2\Gamma_{322\times322}^{211\times\infty}}\approx 0.07\left(\frac{\alpha}{0.15}\right)^3\,,&&N_{211} \approx \frac{M_{\rm cld}}{m_\phi}\,,
\end{align}
we may check the extent to which this process is relevant by computing the ratio
\begin{align}
    \frac{\dot H_L}{\Gamma_{{\rm SR},211}N_{211}}&\sim 4.6\times 10^{-3}\times {\rm parameters}\,,\\
    \frac{\dot H_C}{\Gamma_{{\rm SR},211}N_{211}}&\sim -5.6\times 10^{-3}\times \left[1 - \frac{2}{3}\beta(r_C)\right]\times {\rm parameters}\,,\\
    {\rm parameters}&=\left(\frac{Y_e}{0.85}\right)^2\left(\frac{\Sigma}{10^4\,{\rm g\,cm}^{-2}}\right)\left(\frac{M_\bullet}{10 M_\odot}\right)\left(\frac{a_*}{0.998}\right)^{-1/2}\left(\frac{\alpha}{0.15}\right)^{-5}\left(\frac{\xi}{24}\right)\left(\frac{\Lambda}{2.4\times 10^{11}\,{\rm GeV}}\right)^{-2}\,.
\end{align}
Remarkably the net effect of the disc is to torque the cloud, moving particles from $211$ to $322$, though the sign of the interaction depends on the particular choice of parameters through the slope of the surface density $\beta$ at the location of the corotation resonance. Nevertheless, the order of magnitude of this effect is small enough that it may be neglected.

\begin{figure}
    \centering
    \includegraphics[width=0.5\linewidth]{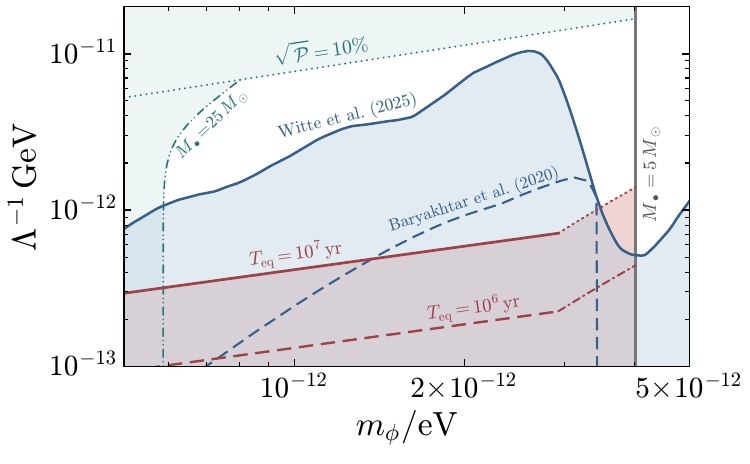}
    \caption{The parameter space of the electron-coupled scalar model that might be probed via superradiant reverberation mapping at $\xi = 48$, corresponding to a maximum equilibrium amplitude $\epsilon \approx 0.013$ in the absence of disc-induced depletion, using the all-orders-in-$\alpha$ Kerr superradiance rate. We require $\epsilon\gtrsim 0.008$, corresponding to the fiducial sensitivity reported in the main text (\cref{eqn:money}). At larger coupling (smaller $\Lambda$), the cloud equilibrium amplitude is suppressed by level-changing processes mediated by interactions with the disc. This region is indicated in green, where the precise boundary depends on the power ${\cal P}$ in non-axisymmetric disc fluctuations at the ${\sim}6$--$53\, {\rm mHz}$ frequencies relevant to the dangerous $211\leftrightarrow 21{-}1$ process. We include the additional level splitting from attractive self-interactions (\cref{eqn:SI-splitting,eqn:Lambda_Bound_Corrected}). At weak coupling, the quasi-equilibrium of Ref.~\cite{Baryakhtar:2020gao} lasts for less than the typical lifetime of a high-mass X-ray binary ($10^6$--$10^7\,{\rm yr}$~\cite{Gilfanov:2003th,fabbiano2006populations}), limiting the reach to $\Lambda^{-1}$ above the red region. The reach towards larger and smaller scalar masses depends on the masses of observationally available black holes. We assume black holes spanning $5$ to $25M_\odot$ and take $\sqrt{{\cal P}}=10\%$. The green curves indicate where the suppression of the $211$ occupation reduces the signal below the detection threshold. The dotted segment is determined by the upper cutoff on $\alpha$, while the dot-dot-dashed segment is determined by the heaviest available black hole. The solid and dashed red curves correspond to required quasi-equilibrium durations of $10^7\,{\rm yr}$ and $10^6\,{\rm yr}$, respectively, with their dotted and dot-dashed continuations corresponding to the lightest available black hole. The black holes in this plot are assumed to have $a_*=0.998$, and we cut off $\alpha$ at $0.15$, above which self-interactions can populate a tower of additional modes~\cite{Cannizzaro:2026qgf}. For $M_\bullet=5M_\odot$, this cuts off the parameter space at $m_\phi\simeq4\times10^{-12}\,{\rm eV}$, indicated by the vertical gray line. The solid and dashed blue curves represent conventional spindown constraints reported by Refs.~\cite{Witte:2024drg} and~\cite{Baryakhtar:2020gao}, respectively, converted using $\Lambda=\sqrt{6/\xi}f$ and neglecting disc-induced depletion.}
    \label{fig:parameter_space}
\end{figure}

\section{Parameter Space}
The scalings illustrated in the previous sections utilized small-$\alpha$ expressions for the superradiance rate and neglected the change in the effective superradiance rate due to disk-mediated transitions. In this section, we include these effects to determine the viable parameter space, which is illustrated in \cref{fig:parameter_space}.

Solving \cref{eqn:simplified_equilibrium}, the equilibrium abundance is
\begin{align}
    N_{211}^2 = \frac{4\Gamma_{322\times322}^{211\times\infty}}{3(\Gamma_{211\times211}^{322\times\rm BH})^2}\left(\Gamma_{{\rm SR},211}-\Gamma_{211\to{\rm BH}}\right)\,.
\end{align}
Note that the absorption rate $\Gamma_{211\to{\rm BH}}$ itself depends on the level splitting induced by self-interactions, and therefore depends on $N_{211}$. As $\Lambda$ is taken smaller towards the edge of the allowed parameter space, the difference $\Gamma_{{\rm SR},211}-\Gamma_{211\to{\rm BH}}$ is reduced, cutting off the available parameter space before the estimates \cref{eqn:equilibrium_undisturbed}.

Further, the estimates above have so far utilized the small-$\alpha$ asymptotic expressions for the bare superradiance rate. However, for $\alpha = 0.15$, the vacuum superradiance rate (tabulated in \cref{tbl:SR-rates,tbl:disc-rates} is a factor $4.3$ smaller than the estimate $\alpha^8 a_* m_\phi/24$.

To summarize, we evaluate the parameter space with the following set of equations. First, the equilibrium amplitude and cloud mass are
\begin{equation}\label{eq:model_epsilon_corrected}
\begin{aligned}
    \epsilon&=\frac{\alpha^3 }{16\pi {\rm e^2}}\frac{m_\phi^2}{\Lambda^2}N_{211}\,,&&M_{\rm cld} = m_\phi N_{211}\,.
\end{aligned}
\end{equation}
On the other hand, the cloud mass is decreased by the reduction in $N_{211}$, while the depletion of the black hole spin is enhanced because of the absorption of the counterrotating $21{-}1$ state, leading to
\begin{align}
\label{eq:equilibrium_duration_corrected}
    \frac{T_{\rm eq}}{T_{\rm U}}&\approx 10^{-2}\left(\frac{r_{\rm cld}}{44\, r_g}\right)^{4}\left(\frac{M_\bullet}{10 M_\odot}\right)^2\left(\frac{M_{\rm cld}}{ 10^{-11}M_\odot}\right)^{-1}\left(\frac{a_*\alpha^8 m_\phi/24}{\Gamma_{{\rm SR},211}+\Gamma_{211\to{\rm BH}}}\right)\,,
\end{align}
We evaluate \cref{eqn:disk_transitions_inequality} where the right hand side is replaced with the true Kerr superradiance rate, assuming attractive self-interactions and that they dominate the splitting frequency,
\begin{align}\label{eqn:Lambda_Bound_Corrected}
    \Lambda\gtrsim 1.3\times 10^{11}{\rm GeV}\left(\frac{n_e^{\rm eff}}{10^{19}/{\rm cm}^3}\right)^{1/2}\left(\frac{\alpha}{0.15}\right)^{-7/2}\left(\frac{M_\bullet}{10 M_\odot}\right){\cal P}^{1/4}(f)\left(\frac{\Gamma_{{\rm SR},211}}{a_*\alpha^8m_\phi/24}\right)^{-1/4}\left(\frac{\Gamma_{{\rm SR},211}-\Gamma_{211\to{\rm BH}}}{a_*\alpha^8 m_\phi/24}\right)^{-1/8}\,.
\end{align}
The reduction in the $N_{211}$ population necessitates a larger $\xi\sim 48$ to bring the signal above the detection threshold \cref{eqn:money}. The parameter space that may be within reach of this method is illustrated in \cref{fig:parameter_space}.

\twocolumngrid

\bibliography{bibliography}

\end{document}